\documentclass[twocolumn]{revtex4-2}

\usepackage{graphicx}
\usepackage[utf8]{inputenc}
\usepackage{physics}
\usepackage{mathtools}
\usepackage{dsfont}
\usepackage{amsmath}
\usepackage{amssymb}
\usepackage{amsthm}
\usepackage{upgreek}
\usepackage{xcolor}
\usepackage{bbold}
\usepackage{ragged2e}
\usepackage{caption}
\usepackage{subcaption}
\usepackage[T1]{fontenc}
\usepackage{newfloat}
\usepackage{float}
\usepackage{mathrsfs}
\usepackage{transparent}
\usepackage[colorlinks=true, citecolor=blue, linkcolor=blue, urlcolor=blue]{hyperref}
\usepackage{orcidlink}

\setcitestyle{super,open={},close={}}

\DeclareFloatingEnvironment[
  fileext=loe,
  listname={List of Extended Data Figures},
  name={Extended Data Fig.},
  placement=tbp
]{extendedfigure}

\DeclareFloatingEnvironment[
  fileext=los,
  listname={List of Supplementary Figures},
  name={Fig.},
  placement=tbp
]{suppfigure}

\DeclareCaptionLabelSeparator{pipe}{~\textbar~}
\DeclareCaptionSubType{extendedfigure}
\DeclareCaptionSubType{suppfigure}

\DeclareFloatingEnvironment[
  fileext=loet,
  listname={List of Extended Data Tables},
  name={Extended Data Table},
  placement=tbp
]{extendedtable}

\DeclareFloatingEnvironment[
  fileext=lost,
  listname={List of Supplementary Tables},
  name={Table},
  placement=tbp
]{supptable}

\DeclareCaptionSubType{extendedtable}
\DeclareCaptionSubType{supptable}

\newcommand{\bbC}{\mathbb{C}}
\newcommand{\bbN}{\mathbb{N}}
\newcommand{\bbR}{\mathbb{R}}

\newcommand{\id}{\mathds{1}}

\newcommand{\calA}{\mathcal{A}}
\newcommand{\calB}{\mathcal{B}}
\newcommand{\calF}{\mathcal{F}}
\newcommand{\calH}{\mathcal{H}}
\newcommand{\calI}{\mathcal{I}}
\newcommand{\calK}{\mathcal{K}}
\newcommand{\calM}{\mathcal{M}}

\newcommand{\calP}{\mathcal{P}}
\newcommand{\calT}{\mathcal{T}}

\newcommand{\rmU}{\mathrm{U}}
\newcommand{\rme}{\mathrm{\mathbf{e}}}
\newcommand{\rmc}{\mathrm{\mathbf{c}}}

\newcommand{\rmn}{\mathrm{\mathbf{n}}}
\newcommand{\rmx}{\mathrm{x}}
\newcommand{\ii}{\mathrm{i}}
\newcommand{\Cl}{\mathrm{Cl}}
\newcommand{\SO}{\mathrm{SO}}
\newcommand{\Spin}{\mathrm{Spin}}
\DeclareMathOperator{\vspan}{span}

\DeclareMathOperator{\Hom}{Hom}
\newcommand{\rb}{\rbrace}
\newcommand{\lb}{\lbrace}
\newcommand{\pd}{{\phantom{\dagger}}}
\newtheorem{claim}{Claim}

\makeatletter
\providecommand \@ifxundefined [1]{%
 \@ifx{#1\undefined}
}%
\providecommand \@ifnum [1]{%
 \ifnum #1\expandafter \@firstoftwo
 \else \expandafter \@secondoftwo
 \fi
}%
\providecommand \@ifx [1]{%
 \ifx #1\expandafter \@firstoftwo
 \else \expandafter \@secondoftwo
 \fi
}%
\providecommand \bibnamefont  [1]{#1}%
\providecommand \bibfnamefont [1]{#1}%
\providecommand \citenamefont [1]{#1}%
\providecommand \href@noop [0]{\@secondoftwo}%
\providecommand \href [0]{\begingroup \@sanitize@url \@href}%
\providecommand \@href[1]{\@@startlink{#1}\@@href}%
\providecommand \@@href[1]{\endgroup#1\@@endlink}%
\providecommand \@sanitize@url [0]{\catcode `\\12\catcode `\$12\catcode `\&12\catcode `\#12\catcode `\^12\catcode `\_12\catcode `\%12\relax}%
\providecommand \@@startlink[1]{}%
\providecommand \@@endlink[0]{}%
\providecommand \url  [0]{\begingroup\@sanitize@url \@url }%
\providecommand \@url [1]{\endgroup\@href {#1}{\urlprefix }}%
\providecommand \urlprefix  [0]{URL }%
\providecommand \selectlanguage [0]{\@gobble}%
\providecommand \bibinfo  [0]{\@secondoftwo}%
\providecommand \bibfield  [0]{\@secondoftwo}%
\providecommand \BibitemOpen [0]{}%
\providecommand \BibitemShut  [1]{\csname bibitem#1\endcsname}%
\let\auto@bib@innerbib\@empty
\makeatother

\begin{document}

\title{
Gate-based Majorana braiding: Quantum simulation and top-transmon proposal
}

\author{Stefan~Schmitz\orcidlink{0009-0000-3560-0856}$^{1,2}$}\email[]{stef.schmitz@fz-juelich.de}
\author{Kevin~Lively\orcidlink{0000-0003-2098-1494}$^3$}
\author{Maike~Drieb-Schön\orcidlink{0009-0000-6849-3145}$^4$}
\author{Tim~Bode\orcidlink{0000-0001-8280-3891}$^1$}
\author{Benedikt~Fauseweh\orcidlink{0000-0002-4861-7101}$^{3,5}$}
\author{Dmitry~Bagrets\orcidlink{0000-0002-3985-4834}$^{1,2}$}\email[]{d.bagrets@fz-juelich.de}

\affiliation{$^1$Institute for Quantum Computing Analytics (PGI-12), Forschungszentrum Jülich, 52425 Jülich, Germany}
\affiliation{$^2$Institute for Theoretical Physics, University of Cologne, 50937 Cologne, Germany}
\affiliation{$^3$Institute of Software Technology, German Aerospace Center (DLR), 51147 Cologne, Germany}
\affiliation{$^4$Institute for Theoretical Physics, University of Innsbruck, 6020 Innsbruck, Austria}
\affiliation{$^5$Department of Physics, TU Dortmund University, 44227 Dortmund, Germany}

\begin{abstract}
The search for elusive Majorana zero modes in solid-state devices has occupied the scientific community for more than a decade. 
Their unambiguous detection is expected to rely on a braiding protocol that can verify their non-Abelian statistics. 
We use Trotterization to emulate a variant of a T-junction coupling-based protocol in quantum digital simulations on the \texttt{ibm\_fez} quantum processor. 
Remarkably, only a few Trotter steps suffice to reproduce a Majorana braid in the absence of decoherence and noise. 
In experiments on \texttt{ibm\_fez}, this ideal limit cannot be reached because virtual Majorana states lack topological protection.
However, we show that error-mitigation techniques can restore the experimental fidelity to values close to the theoretical prediction.
Our gate-based braiding protocol provides a new non-adiabatic alternative to existing adiabatic or measurement-based frameworks.
We further discuss how our findings can be realized on topological Majorana-transmon architectures that use flux-controlled couplings between Majorana zero modes.
To this end, we adapt the architecture's layout to recent advances in candidate topological nanowires and in operational transmons in strong magnetic fields.
Our estimates indicate that observing Majorana braiding statistics with this protocol is feasible under realistic conditions.
\end{abstract}

\maketitle


Topological quantum systems~\cite{nayak_2008,stern_2013} are candidate platforms for noise-robust qubits.
Here, information is stored and processed in long-range entangled quantum states that are insensitive to local perturbations.
Such states can be realized with particle-like quantum states with non-Abelian statistics, the so-called \textit{anyons}~\cite{kitaev_2003}.
Isolated anyons in a system give rise to a degenerate space of ground states that can serve as a computational basis.
Quantum gate operations are then performed by permutation of particles, referred to as \textit{braiding}.
Different types of anyons are predicted in various condensed-matter models~\cite{simon_2023}.
We focus on the physics of \textit{Majorana Zero Modes} (MZMs)~\cite{sarma_2015,beenakker_2020}.

MZMs are theoretically well understood in one-dimensional $p$-wave superconducting nanowires~\cite{kitaev_2001,lutchyn_2010,oreg_2010} and two-dimensional $p+ip$ superconductors~\cite{ivanov_2001,fu_kane_2008,fu_kane_2009}. 
Several designs for Majorana-based quantum hardware have been proposed~\cite{hyart_2013,karzig_2017}. 
These designs have not yet been realized experimentally, but ongoing efforts aim at their practical implementation~\cite{microsoft_2025, MicrosoftQuantum:2025}.

Different approaches to implementing braiding operations also exist.
Bonderson, Freedman, and Nayak~\cite{bonderson_2008} introduced a measurement-only approach that creates effective braid gates through projective parity measurements on Majorana modes with different pairings.
Alternatively, adiabatic braiding was first proposed by Alicea et al.~\cite{alicea_2011} and subsequently generalized to various theoretical models and architectures~\cite{sau_2011,van_heck_2012,burrello_2013,backens_2017}. 
Continuous improvements in conventional (non-topological) quantum hardware have enabled experimental verification of topological order and braiding statistics of anyons through quantum simulation~\cite{stenger_2021,harle_2023,google_2023,iqbal_2024,Xu_2024, Minev2025}.

In this work, we implement the adiabatic braiding protocol of Burrello, van Heck, and Akhmerov~\cite{burrello_2013} within a Majorana T-junction toy model.
We analyze this protocol in a gate-based quantum simulation, which approximates the continuous adiabatic evolution through Trotterization, equivalent to applying a sequence of non-overlapping pulses to the system.
Most notably, our simulations demonstrate that this non-adiabatic approach can produce a high-fidelity braid gate, outside the known framework of non-adiabatic corrections at finite time~\cite{karzig_2015}.

We provide an experimental proof of concept by testing the protocol on the \texttt{ibm\_fez} quantum computer, using error-mitigation techniques and circuits transpiled to the native gate set of the device, without any analog pulse shaping.
Our experiments demonstrate the braiding statistics of virtual Majorana states and confirm the viability of quantum simulations on gate-based NISQ processors.

Based on our findings, we discuss a possible application of the protocol through flux-controlled MZM couplings, as proposed in ref.~\citenum{hyart_2013}, adapted to recent technological advances in the realization of Majorana quantum wires~\cite{microsoft_2025, MicrosoftQuantum:2025} and transmon qubit architectures.
We estimate that our protocol could be performed in such a device on a time scale well below the parity-switching time of Majorana quantum wires observed in recent experiments~\cite{microsoft_2025, MicrosoftQuantum:2025}, providing a route toward unambiguous experimental verification of the non-Abelian statistics of MZMs.

\subsection*{Model Hamiltonian}\label{subsec:model}
\begin{figure*}[t!]
    \Centering
    \begin{subfigure}[t]{0.4\linewidth}
        \caption{}
        \Centering
        \includegraphics[width=0.9\linewidth]{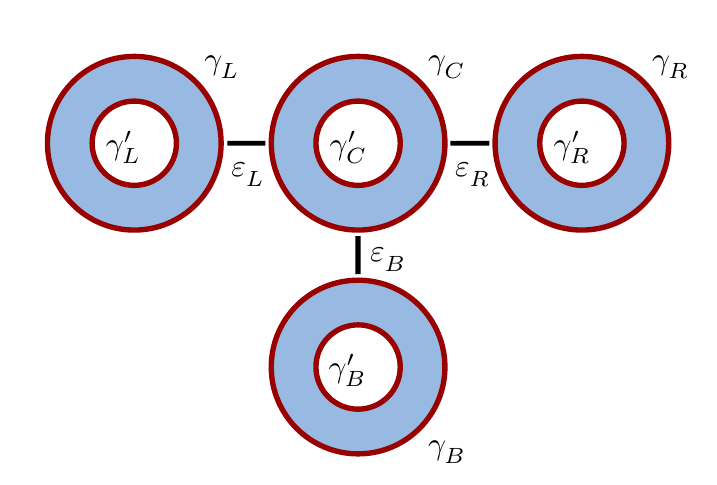}
        \label{fig:Tjunction}
    \end{subfigure}
    \hspace{0.05\linewidth}
    \begin{subfigure}[t]{0.35\linewidth}
        \caption{}
        \Centering
        \includegraphics[width=1\linewidth]{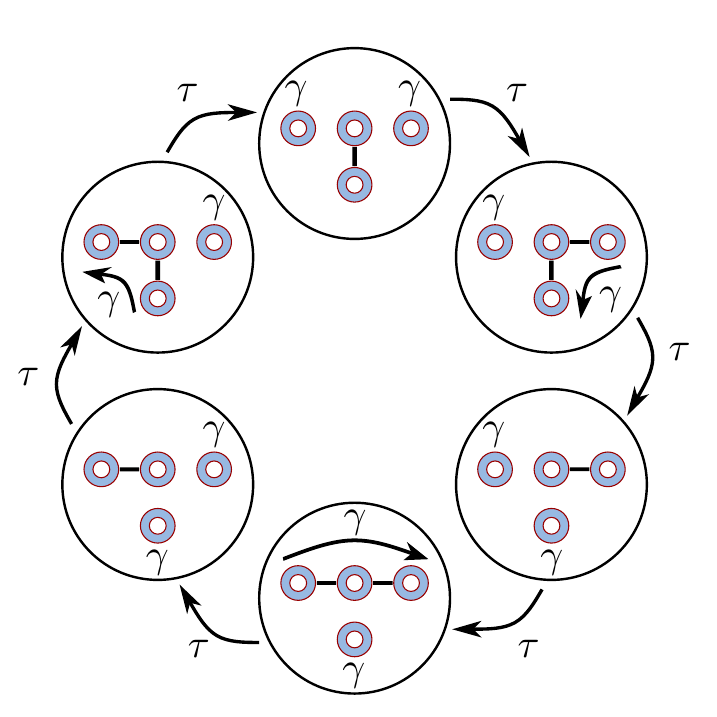}
        \label{fig:cycle}
    \end{subfigure}
\caption{\justifying \textbf{Motivation for the toy-model Hamiltonian.} \textbf{a}, T-junction arrangement of two-dimensional topological superconductors. 
Each ring hosts two Majorana zero modes, $\gamma_{K}^\pd,\gamma_{K}'$, located on its boundary (red)~\cite{alicea_2012}. The outer boundary modes $\gamma_{K}^\pd$ are coupled via electronic gates $\varepsilon_R^\pd$, $\varepsilon_L^\pd$, $\varepsilon_B^\pd$.
\textbf{b}, Illustration of braiding in a parametric cycle corresponding to Eq.~\eqref{eq:protocol}. 
The cycle starts and ends in the configuration shown at the top. A straight line (no line) between two rings symbolizes an open (closed) gate $\varepsilon_k$.}
\label{fig:TjunctionBraidingProtocol}
\end{figure*}

Our model is motivated by the pairwise creation of Majorana edge modes in effective two-dimensional superconducting systems in a topological phase~\cite{fu_kane_2008,fu_kane_2009}.
Figure~\ref{fig:Tjunction} shows the physical setup of our model.
Four ring-shaped topological superconductors are arranged in a T-shaped junction.
We label the rings by their positions ${K=L,C,R,B}$.
Each site $K$ hosts two Majorana edge modes~\cite{alicea_2012}, $\gamma_{K}^\pd$ (outside) and $\gamma_{K}'$ (inside).
Each pair of Majorana modes defines a single complex fermionic degree of freedom with annihilation and creation operators ${c_K^\pd=\frac{1}{2}(\gamma_{K}^\pd + \ii\gamma_{K}')}$ and ${c_K^\dagger=\frac{1}{2}(\gamma_{K}^\pd - \ii\gamma_{K}')}$, which generate a fermionic Fock space $\calF$ in their occupation-number basis.
A short review of the Majorana algebra is given in Supplementary Sec.~\ref{app:majorana}.
Supplementary Sec.~\ref{app:condmat} explains the components and their functions in detail.

The architecture exhibits three key properties. First, all MZMs are spatially separated, so their wave functions do not hybridize by default. Second, the hybridization between the MZMs $\gamma_L^\pd$, $\gamma_R^\pd$, $\gamma_B^\pd$ and the center mode $\gamma_C^\pd$ is tunable and can be controlled by electronic gates $\varepsilon_L$, $\varepsilon_R$, $\varepsilon_B$.
Third, it provides readouts of the occupation numbers ${n_K^\pd=c^\dagger_Kc_K^\pd}$.

Referring to the last point, we call ${\calM = \lb c_L^\pd,c_C^\pd,c_R^\pd,c_B^\pd,c_L^\dagger,c_C^\dagger,c_R^\dagger,c_B^\dagger \rb}$ the measurement basis.
According to the first two properties of the model, the effective Hamiltonian is then given by
\begin{equation}\label{eq:hamiltonian}
    \calH(t)=\ii\varepsilon_R^\pd(t)\gamma_{C}^\pd\gamma_{R}^\pd+
    \ii\varepsilon_L(t)\gamma_{L}^\pd\gamma_{C}^\pd+
    \ii\varepsilon_B(t)\gamma_{C}^\pd\gamma_{B}^\pd.
\end{equation}
We follow the braiding protocol of ref.~\citenum{burrello_2013} and apply it to the special case of MZMs.
The Majorana mode $\gamma_R^\pd$ can be exchanged with $\gamma_L^\pd$ by driving the coupling parameters $\varepsilon_R$, $\varepsilon_L$, $\varepsilon_B$ along a closed curve in configuration space, illustrated in Fig.~\ref{fig:cycle}. The protocol consists of six steps ${n=1,\dots,6}$ of duration $\tau$ each:
\begin{equation}\label{eq:protocol}
\begin{aligned}
    && &\calH(0)=\ii\gamma_{C}^\pd\gamma_{B}^\pd && \overset\tau\longrightarrow && \calH(\tau)=\ii\gamma_{C}^\pd\gamma_{R}^\pd+\ii\gamma_{C}^\pd\gamma_{B}^\pd\\
    \overset\tau\longrightarrow && &\calH(2\tau)=\ii\gamma_{C}^\pd\gamma_{R}^\pd && \overset\tau\longrightarrow && \calH(3\tau)=\ii\gamma_{L}^\pd\gamma_{C}^\pd+\ii\gamma_{C}^\pd\gamma_{R}^\pd\\
    \overset\tau\longrightarrow && &\calH(4\tau)=\ii\gamma_{L}^\pd\gamma_{C}^\pd && \overset\tau\longrightarrow && \calH(5\tau)=\ii\gamma_{L}^\pd\gamma_{C}^\pd+\ii\gamma_{C}^\pd\gamma_{B}^\pd\\
    \overset\tau\longrightarrow && &\calH(6\tau)=\ii\gamma_{C}^\pd\gamma_{B}^\pd.
\end{aligned}
\end{equation}
Initially, the system is adiabatically prepared in a ground state of $\calH(0)$, where only the bottom gate is open [${\varepsilon_B^\pd(0)=1}$ and ${\varepsilon_R^\pd(0)=0=\varepsilon_L^\pd(0)}$] and $\gamma_R^\pd$ and $\gamma_L^\pd$ are completely decoupled from the other modes, as shown in the top configuration of Fig.~\ref{fig:cycle}.
At each step $n$, the relevant coupling $\varepsilon_{K}^{\pd}$ must be opened and closed adiabatically to transform ${\calH((n-1)\tau)}$ into ${\calH(n\tau)}$, such that the Majorana modes are moved through the T-shaped junction until the final configuration ${\calH(6\tau)=\calH(0)}$ is reached.
For simplicity, we choose a linear tuning of the coupling parameters ${\varepsilon_K(t)\in [0,1] }$ for ${t\in[0,6\tau]}$.
Details of the schedule are given in Extended Data Fig.~\ref{fig:adiabatic_protocol}.


\subsection*{Time Evolution}
The time propagation of a quantum state under a time-dependent Hamiltonian is formally defined via time-ordered integration
\begin{equation}\label{eq:exact_propagator}
    U(T) = \calT \exp(-\ii \int_0^T \dd t\ \calH(t)),
\end{equation}
where $\calT$ is the time-ordering operator which takes into account that Hamiltonians at different times are non-commuting.

For a system initialized in a ground state, the adiabatic theorem~\cite{kato_1950} applies for slow tuning $\tau\gg1$.
Due to degeneracy of the ground state, the final state can be subject to a non-trivial unitary evolution, called a non-Abelian Berry phase~\cite{wilczek_1984}.
The adiabatic limit of $U(6\tau)$ for protocol~\eqref{eq:protocol} is given by the operator
\begin{equation}\label{eq:final_spin}
    S=\exp( \frac{\pi}{4}\gamma_R^\pd\gamma_L^\pd )
\end{equation}
up to a global phase. 
For a proof we refer to Supplementary Sec.~\ref{app:berryphase}.
This spin rotation operator represents a braid of Majoranas $\gamma_L^\pd$ and $\gamma_R^\pd$.

Our goal is to simulate the action of adiabatic and non-adiabatic propagators $U$ on the ground state space $V_0$ and compare them both to the braid matrix based on their minimum gate fidelity
\begin{equation}\label{eq:minimum_gate_fidelity}
    F_{V_0}^{\rm{min}} \equiv \min_{\ket\psi\in V_0} \abs{ \frac{\bra\psi S^\dagger U \ket{\psi}}{\bra{\psi}\ket{\psi}} }^2.
\end{equation}


\subsection*{Outline}

Section~\ref{sec:circuit} explains how to capture the dynamics of our Majorana model in gate-based quantum simulation.
First~(\ref{subsec:jordanwigner}), a Jordan-Wigner transformation maps the model Hamiltonian~\eqref{eq:hamiltonian} and the braid gate~\eqref{eq:final_spin} onto a four-qubit system.
Next~(\ref{subsec:trotterization}), we Trotterize the propagator~\eqref{eq:exact_propagator} of protocol~\eqref{eq:protocol} to obtain a gate-based circuit for time evolution.
Finally~(\ref{subsec:groundstate}), we provide a basis for preparing ground states of the initial Hamiltonian.

Section~\ref{sec:simulation} uses our circuits to evaluate the Trotterized propagation numerically and experimentally.
First~(\ref{subsec:minimumgatefidelity}), we simulate the system noiselessly on a classical computer.
We evaluate the minimum gate fidelity between $S$ and $U$ for different values of the time scale $\tau$ and the number of Trotter steps.
The result verifies that braiding succeeds in the adiabatic limit for approximately continuous time.
Our numerical data additionally reveal sweet-spot regions of short $\tau$ and few Trotter steps, where the minimum gate fidelity exceeds $99.9\%$ and reaches up to $100\%$ at an optimal configuration.
In this non-adiabatic regime, the time evolution may be understood as a protocol of isolated pulses applied to the Majorana T-junction.
Second (\ref{subsec:experiment}), we run the protocol on the \texttt{ibm\_fez} quantum processor.
To this end, we prepare several ground states for which our classical numerics find a minimum of gate fidelity, and test whether experiment reproduces this result.
Simple transpilation of our circuit alone cannot reproduce the classical simulation.
Owing to device noise, the raw gate fidelities are only on the order of $70\%$.
To improve the result systematically, we employ ``inverted-circuit zero-noise extrapolation''~\cite{koenig_2024}.
This yields an error-mitigated gate fidelity of $99.6\%\pm0.4\%$ on average, restoring the theoretical prediction up to a relative deviation of $0.33\%$.

Section~\ref{sec:proposal} proposes an experimental implementation of the non-adiabatic braiding protocol in the top-transmon architecture of Hyart et al.~\cite{hyart_2013}.
Transmons play a dual role: (i) their flux-tunable Josephson junctions enable the tunable couplings required for the T-junction, the minimal model of Majorana braiding, and (ii) the same transmons can perform parity readout of individual Majorana wires.
Realizing long-lived coherent transmons and readout resonators operating at the high magnetic fields required to drive the nanowires into the topological regime remains challenging, although recent experimental advances are encouraging~\cite{Kroll:2019,Kringhoj:2021,Krause:2024}.


\section{Qubit Representation}\label{sec:circuit}


\subsection{Jordan-Wigner Transformation}\label{subsec:jordanwigner}

We utilize a Jordan-Wigner transformation~\cite{jordan_wigner_1928} (cf. Supplementary Sec.~\ref{app:majorana}) to represent Majoranas as Pauli string operators on a qubit system.

While other Majorana-to-qubit mappings are more efficient \cite{bravyi_kitaev_2002,jiang_2020}, the Jordan-Wigner transformation remains closest to the original architecture, providing a direct and transparent correspondence between bit string states and a fermionic occupation number basis.
We choose an ordering such that the bit strings describe the occupation numbers of basis $\calM$ and define

\begin{equation}
\begin{aligned}
    &\begin{matrix}
        \gamma_{L}^\pd \mapsto X_1\\
        \gamma_{L}' \mapsto Y_1
    \end{matrix}
    && &&
    \begin{matrix}
        \gamma_{C}^\pd \mapsto Z_1X_2\\
        \gamma_{C}' \mapsto Z_1Y_2
    \end{matrix}
    \\
    &\begin{matrix}
        \gamma_{R}^\pd \mapsto Z_1Z_2X_3\\
        \gamma_{R}' \mapsto Z_1Z_2Y_3
    \end{matrix}
    && &&
    \begin{matrix}
        \gamma_{B}^\pd \mapsto Z_1Z_2Z_3X_4\\
        \gamma_{B}' \mapsto Z_1Z_2Z_3Y_4.
    \end{matrix}
\end{aligned}
\end{equation}
Then the qubit Hamiltonian reads
\begin{equation}\label{eq:qubit_hamiltonian}
    \calH(t) \mapsto \varepsilon_R^\pd(t) Y_2X_3 + \varepsilon_L^\pd(t) Y_1X_2 + \varepsilon_B^\pd(t) Y_2Z_3X_4.
\end{equation}
In the same way, we map the final non-Abelian Berry phase~\eqref{eq:final_spin} onto a qubit gate:
\begin{equation}\label{eq:braid_gate}
    S\mapsto \exp({\ii \frac{\pi}{4}Y_1Z_2X_3}).
\end{equation}


\subsection{Trotterization}\label{subsec:trotterization}

For the gate-based quantum simulation, the time propagator must be cast in a circuit representation.
To this end, we employ Trotterization \cite{trotter_1959,lloyd_1996}, whereby the time integral in Eq.~\eqref{eq:exact_propagator} is discretized and the evolution is approximated by a product of exponentials.
First, we divide the adiabatic cycle into a collection of $6N$ centered instants of time ${\calK_N = \lbrace \frac{\tau}{N}(m-\frac{1}{2}) \vert m=1,\dots,6N \rbrace}$.
Applying the first-order Trotter approximation, we obtain the time-evolution operator
\begin{eqnarray}\label{eq:trotter_evolution}\nonumber
    U(6\tau) \simeq &\calT \prod_{t \in \calK_N } e^{-\ii\frac{\tau}{N}\varepsilon_R^\pd(t) Y_2X_3}
    e^{-\ii\frac{\tau}{N}\varepsilon_L^\pd(t) Y_1X_2}\times\\
    & \quad \times e^{-\ii\frac{\tau}{N}\varepsilon_B^\pd(t) Y_2Z_3X_4}\ ,
\end{eqnarray}
which comprises the building blocks of our quantum simulation.
Each of these gates can be understood as a single rectangular pulse on one coupling parameter.
Note that each time step comprises three gates, but since one parameter vanishes at each instant, one gate reduces to the identity.
Trotterization therefore yields an overall protocol of $12\times N$ isolated pulses.
An example is shown in Extended Data Fig.~\ref{fig:pulses}.

On common quantum hardware, none of the gates in Eq.~\eqref{eq:trotter_evolution} is usually contained in the basis gate set, so they must be decomposed into basis gates.
Extended Data Fig.~\ref{fig:circuit_decompositions} shows the circuit decomposition of our building blocks into a basis gate set containing CNOT gates, Hadamard gates, and single-qubit rotations.
This scheme also maps the braid gate~\eqref{eq:braid_gate} onto a circuit.


\subsection{Ground State Preparation}\label{subsec:groundstate}

To find the initial ground states of the system, it is useful to transform the subspace basis $\lb c_C^\pd,c_B^\pd,c_C^\dagger,c_B^\dagger \rb$ into a set of operators that diagonalizes the initial Hamiltonian $\calH(0)$ of Eq.~\eqref{eq:protocol}.
To this end, we introduce the complex fermions ${a=\frac{1}{2}(\gamma_{C}^\pd+\ii\gamma_{B}^\pd)}$ and ${b=\frac{1}{2}(\gamma_{C}'+\ii\gamma_{B}')}$, for which the initial Hamiltonian takes the diagonal form ${\calH(0)=2a^\dagger a-\id}$.
Fock space decomposes into a direct sum ${\calF=V_0\oplus V_1}$ of the ground-state space $V_0$ and the excited-state space $V_1$ of $\calH(0)$.
The ground states are annihilated by $a$, while the excited states are annihilated by $a^\dagger$.
Both energy levels are degenerate, with ${\dim(V_0)=\dim(V_1)=8}$.
Returning to the measurement basis yields the following qubit representation of an orthonormal basis of $V_0$:
\begin{align}\label{eq:qubitG_basis}\nonumber
    &\ket{G_{k_L k_R k_b}} =
    \frac{1}{\sqrt2}\times\\
    & \quad \times\begin{cases}
    +\ket{k_L 0 k_R 1}-\ii(-1)^{k_R^\pd}\ket{k_L 1 k_R 0}, & k_b = 0\\
    -\ket{k_L 0 k_R 0}+\ii(-1)^{k_R^\pd}\ket{k_L 1 k_R 1}, & k_b = 1.
    \end{cases}
\end{align}
Here, $k_L,k_R,k_b\in\{0,1\}$ are the occupation numbers of the fermions $c_L^\pd$, $c_R^\pd$, and $b$.
A detailed derivation of Eq.~\eqref{eq:qubitG_basis} is given in Supplementary Sec.~\ref{app:qubitGS}.


\section{Quantum Simulation}\label{sec:simulation}

\subsection{Numerical Results}\label{subsec:minimumgatefidelity}
\begin{figure}[t!]
    \Centering

    \includegraphics[width=0.9\linewidth]{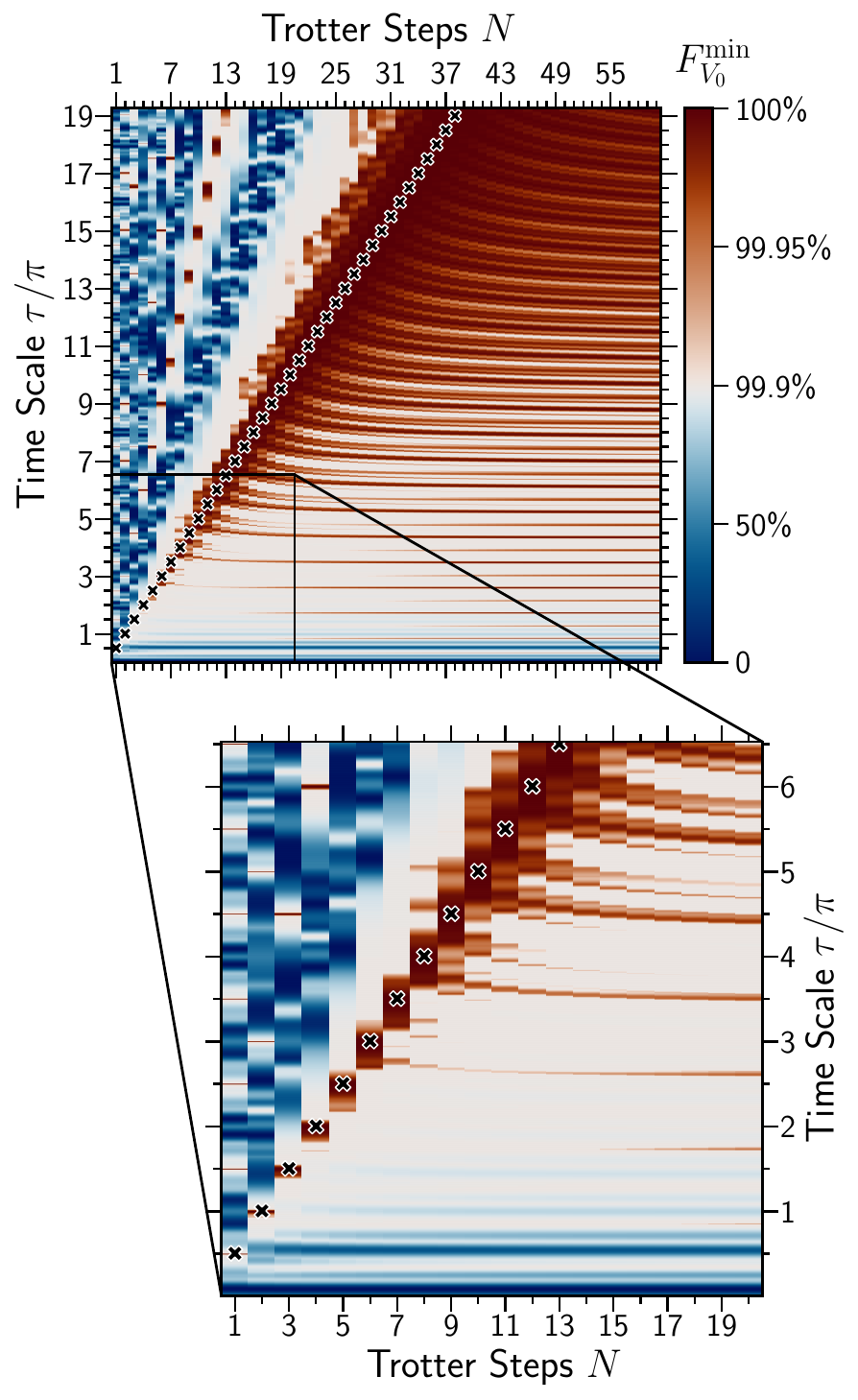}
    \caption{\justifying 
    \textbf{Numerical results of the minimum gate fidelity.} 
    All results are obtained from Eq.~\eqref{eq:minimum_evaluation} by exact matrix multiplication in \texttt{qiskit}. 
    The color bar is linearly distributed over two sections, from $0\%$ (dark blue) to $99.9\%$ (white) and from $99.9\%$ to $100\%$ (dark red). 
    Black crosses mark the points at $\tau^*=N\times\pi/2$ with $100\%$ gate fidelity.
    }
    \label{fig:fidelity_matrix}
\end{figure}

The method of minimum gate fidelity~\eqref{eq:minimum_gate_fidelity} employed here avoids computationally expensive algorithms, such as the Hadamard test.
However, it is not state agnostic, so a non-trivial state must be prepared. In principle, this state can be found by optimization with variational quantum algorithms. 
In the present setting, the problem can even be simplified analytically.

We define a new fermionic operator ${d=\frac{1}{2}(\gamma_L+\ii\gamma_R)}$ and decompose the ground state space into the states where $d$ is not occupied and those where $d$ is occupied:
\begin{equation}\label{eq:d_spaces}
\begin{aligned}
    &V_0^- \equiv \left\lb \ket{\psi}\in V_0 \ \eval \ d\ket{\psi}=0 \right\rb\\
    &V_0^+ \equiv \left\lb \ket{\psi}\in V_0 \ \eval \ d^\dagger\ket{\psi}=0 \right\rb.
\end{aligned}
\end{equation}
One can choose arbitrary non-zero states ${\ket{\psi^-}\in V_0^-}$ and ${\ket{\psi^+}\in V_0^+}$ and parameterize a superposition ${ \ket{\theta}=\sin(\theta)\ket{\psi^-}+\cos(\theta)\ket{\psi^+} }$ to find
\begin{equation}\label{eq:minimum_evaluation}
    F^{\rm{min}}_{V_0}= \min_{\theta\in[0,\pi/2]} \abs{\frac{\bra{\theta}S^\dagger U\ket{\theta}}{\bra{\theta}\ket{\theta}}}^2.
\end{equation}
A detailed proof of this result, and of the statement that ${F_{V_0}^{\min}=1}$ if and only if ${U\eval_{V_0}=S\eval_{V_0}}$ up to a global phase, is provided in Supplementary Sec.~\ref{app:extema}.
We define an orthonormal basis for the spaces $V_0^\pm$ and construct it from the ground states given in Eq.~\eqref{eq:qubitG_basis} as
\begin{equation}\label{eq:extremum_basis}
\begin{aligned}
    \ket{\psi^\pm_1} = \frac{1}{\sqrt{2}} \left( \ket{G_{000}} \pm \ii\ket{G_{110}} \right),\\
    \ket{\psi^\pm_2} = \frac{1}{\sqrt{2}} \left( \ket{G_{010}} \pm \ii\ket{G_{100}} \right),\\
    \ket{\psi^\pm_3} = \frac{1}{\sqrt{2}} \left( \ket{G_{001}} \pm \ii\ket{G_{111}} \right),\\
    \ket{\psi^\pm_4} = \frac{1}{\sqrt{2}} \left( \ket{G_{011}} \pm \ii\ket{G_{101}} \right).
\end{aligned}
\end{equation}

Noiseless state-vector simulations of Eq.~\eqref{eq:minimum_evaluation}, performed in \texttt{qiskit}~\cite{qiskit_2024} for the states $\ket{\psi_1^\pm}$ across varying $\tau$ and $N$, are presented in Fig.~\ref{fig:fidelity_matrix}.
The braiding protocol~\eqref{eq:protocol} is expected to perform optimally at large $\tau$, where the time evolution approaches the adiabatic regime, and increasing the number of Trotter steps $N$ improves the Trotter approximation.
These two conditions overlap in the upper right corner of Fig.~\ref{fig:fidelity_matrix}, confirming that the operators $S$ and $U$ coincide up to a global phase in the adiabatic limit.

However, high-fidelity peaks emerge even for a modest number of Trotter steps, ${N=1,2,3}$, per interval $\tau$.
For instance, at ${N=2}$, the fidelity exceeds $99.9\%$ roughly within ${\tau\in[2.9,3.2]}$.
This demonstrates that, in theory, the gate-based protocol can implement a braid gate at exceptionally high fidelity.
Moreover, for any $N$, there is always a point of $100\%$ gate fidelity at ${\tau^*=N\times\pi/2}$, marked by black crosses in Fig.~\ref{fig:fidelity_matrix}; we call the regions around $\tau^*$ \textit{sweet spots}.

To explain this behavior, we note that the configurations ${\varepsilon_K(t)=1}$ produce parity gates ${e^{-\ii\frac{\tau^*}{N}\calP_K}=-\ii\calP_K}$ with $\calP_K=\pm\ii\gamma^\pd_C\gamma^\pd_K$.
Commuting these with neighboring unitaries reduces Eq.~\eqref{eq:trotter_evolution} to ${U(6\tau^*)=(-1)^N e^{\ii\frac{\pi}{4}Y_1 Z_2 X_3}e^{\ii \frac{\pi}{4}Y_2Z_3X_4}}$.
This corresponds to 
\begin{equation}
    U(6\tau^*) =(-1)^N e^{\frac{\pi}{4} \gamma_R\gamma_L}e^{\frac{\pi}{4} \gamma_B\gamma_C},
\end{equation}
which describes two independent braiding operations on the T-junction: one exchanges the bottom and center Majorana modes and does not change an initial ground state, the other braids the right and left Majorana modes.
The smaller high-fidelity regions in the upper left of Fig.~\ref{fig:fidelity_matrix} occur at ${\tau^* + N \times m \pi}$ with ${m\in \mathbb{N}}$, where Eq.~\eqref{eq:trotter_evolution} again implements a full braid owing to the intrinsic periodicity of the evolution.
Furthermore, the fidelity maxima around $\tau^*$ broaden along the $\tau$ direction with increasing $N$, following directly from the $\tau/N$ and $\tau/N^2$ scaling of the exponents in Eq.~\eqref{eq:trotter_evolution}.
Considering ${N\rightarrow\infty}$ as the time-continuum limit, ${\tau\rightarrow\infty}$ becomes the adiabatic limit.

\subsection{Experiment}\label{subsec:experiment}

\begin{figure}[t!]
    \Centering
    \begin{subfigure}[t]{\linewidth}
        \Centering
        \caption{}
         \includegraphics[width=0.8\linewidth]{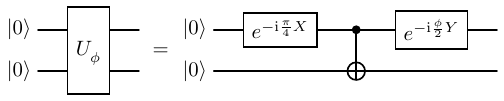}
        \label{fig:minimumprep}
    \end{subfigure}
    \begin{subfigure}[t]{\linewidth}
        \Centering
        \caption{}
        \includegraphics[width=\linewidth]{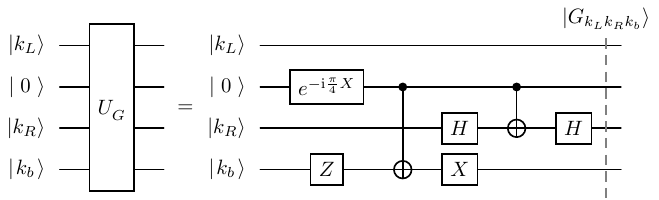}
        \label{fig:groundstateprep}
    \end{subfigure}
    \begin{subfigure}[t]{\linewidth}
        \Centering
        \caption{}
        \includegraphics[width=0.9\linewidth]{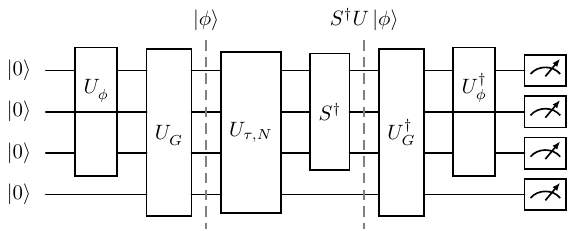}
        \label{fig:experiment_circ}
    \end{subfigure}
    \caption{\justifying 
    \textbf{Circuit representations.} 
    \textbf{a}, Circuit for initializing a bit string superposition, as given in Eq.~\eqref{eq:superpos2s}. 
    \textbf{b}, Circuit for ground state preparation. The input state $\ket{k_L0k_Rk_b}$ is mapped onto the target state $\ket{G_{k_L k_R k_b}}$ according to the measurement basis $\calM$.
    \textbf{c}, Circuit scheme of the experiments. 
    After preparing the state $\ket{\phi}$, $U_{\tau,N}$ applies the Trotterized time evolution from Eq.~\eqref{eq:trotter_evolution}, followed by the inverse braid gate $S^\dagger$ from Eq.~\eqref{eq:braid_gate}. 
    Both are decomposed into the blocks depicted in Extended Data Fig.~\ref{fig:circuit_decompositions}. 
    Inverse state preparation and readout complete the experiment.
    }
    
\end{figure}

In this section, we simulate the fidelity sweet spot of Fig.~\ref{fig:fidelity_matrix} on physical quantum hardware, using only ${N=2}$ Trotter steps over a time scale of ${\tau=3}$. 
Noiseless simulations predict that, under these conditions, the minimum gate fidelity occurs on the subspace $V_0^-$ at approximately 
${F^{\min}_{V_0}\eval_{N=2,\tau=3}\approx 99.926\%}$. 
To reproduce this result experimentally, we prepare a set of states within $V_0^-$ in a one-dimensional parameterization
\begin{equation}\label{eq:state_scan}
    \ket{\phi} = \cos(\phi/2) \ket{\psi_1^-} + \ii \sin(\phi/2) \ket{\psi_2^-}.
\end{equation}

Figure~\ref{fig:minimumprep} shows a circuit that prepares a superposition \begin{equation}
\label{eq:superpos2s}
    \ket{00} \mapsto  \cos(\phi/2) \ket{\varphi_1^-} + \ii\sin(\phi/2) \ket{\varphi_2^-},
\end{equation}
with ${\ket{\varphi_1^-} = \frac{1}{\sqrt{2}}(\ket{00}-\ii\ket{11})}$ and ${\ket{\varphi_2^-} = \frac{1}{\sqrt{2}}(\ket{01}-\ii\ket{10})}$.
We apply this circuit to qubits 1 and 3 and then use the circuit in Fig.~\ref{fig:groundstateprep} to map it onto the state $\ket{\phi}$ of Eq.~\eqref{eq:state_scan}.
After state preparation, we apply the Trotterized time evolution $U_{\tau,N}$ from Eq.~\eqref{eq:trotter_evolution} at ${(N, \tau) =(2,3)}$, followed by the inverse braid gate $S^\dagger$ from Eq.~\eqref{eq:braid_gate}.
Finally, we append the inverse state-preparation circuit and measure all qubits (Fig.~\ref{fig:experiment_circ}).
The gate fidelity ${F(\phi)=\abs{\bra{\phi}S^\dagger U\ket{\phi}}^2}$ for angles ${\phi \in [0,2\pi)}$ is the probability of obtaining the bit string `0000'. 

After assembling Eq.~\eqref{eq:trotter_evolution} from the gate decompositions in Extended Data Fig.~\ref{fig:circuit_decompositions}, we transpile the circuits to the \texttt{ibm\_fez} processor. To mitigate idling, gate, and crosstalk errors, we combine \textit{Dynamical Decoupling} (DD)~\cite{Lidar_2014, Ezzell2023}, \textit{Pauli Twirling} (PT)~\cite{Wallman_2016, Ware_2021}, and \textit{inverted-circuit Zero-Noise Extrapolation} (icZNE)~\cite{koenig_2024}. Additionally, the small qubit number permits direct estimation and inversion of the correlated readout error assignment matrix. Details are given in \hyperref[sec:methods]{Methods} and Supplementary Sec.~\ref{app:mitigation}. 

\begin{figure}[t!]
    \Centering
    \includegraphics[width=1\linewidth]{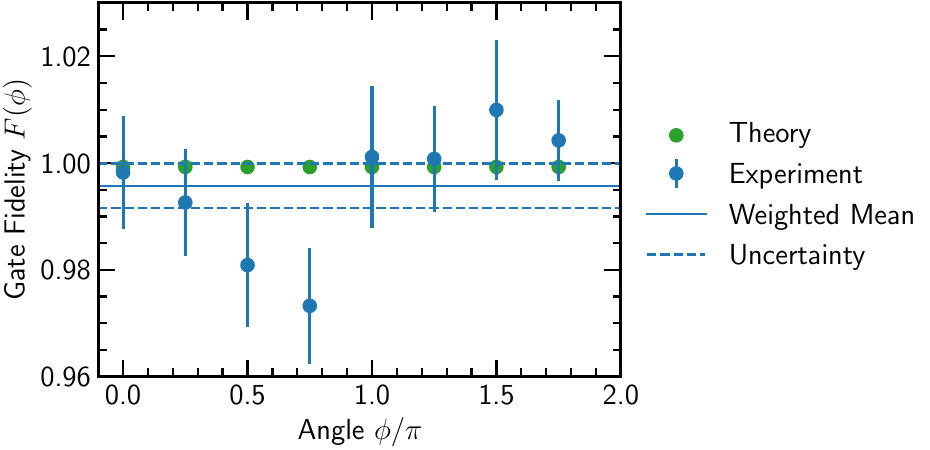}
    \caption{\justifying 
    \textbf{Result of experiments on \texttt{ibm\_fez}.} 
    We scan the gate fidelity over states $\ket{\phi}$. 
    Each data point is obtained from an icZNE extrapolation of the measured fidelities and error strengths. 
    Error bars indicate the $1\sigma$ uncertainty of the fit. 
    The mean, weighted by the respective uncertainties, is ${0.996\pm0.004}$.
    }
    \label{fig:F_scan_4q}
\end{figure}

Figure~\ref{fig:F_scan_4q} shows a scan of the gate fidelity for $\phi\in[0,2\pi)$, measured on \texttt{ibm\_fez}. 
Each data point is the icZNE zero-error extrapolation. 
Without ZNE, the experimental value is around $0.7$. 
With icZNE, we reach an extrapolated gate fidelity of ${0.996\pm0.004}$ on average, reducing the deviation from our numerical data from about $30\%$ to $0.33\%$.

To support the experimental results in Fig.~\ref{fig:F_scan_4q}, we ran a reduced version of our model on hardware.
This reduction removes the subspace of Majoranas $\gamma_B'$ and $\gamma_C'$ from the basis, allowing execution on only three qubits with fewer gates.
The corresponding three-qubit experiments appear in Supplementary Sec.~\ref{app:threequbitsim}. 
The experiments yield an extrapolated gate fidelity of ${0.989\pm0.007}$ on average.


\section{Top-transmon proposal}\label{sec:proposal}

\begin{figure*}[t!]
    \centering
    \includegraphics[width=2.0\columnwidth]{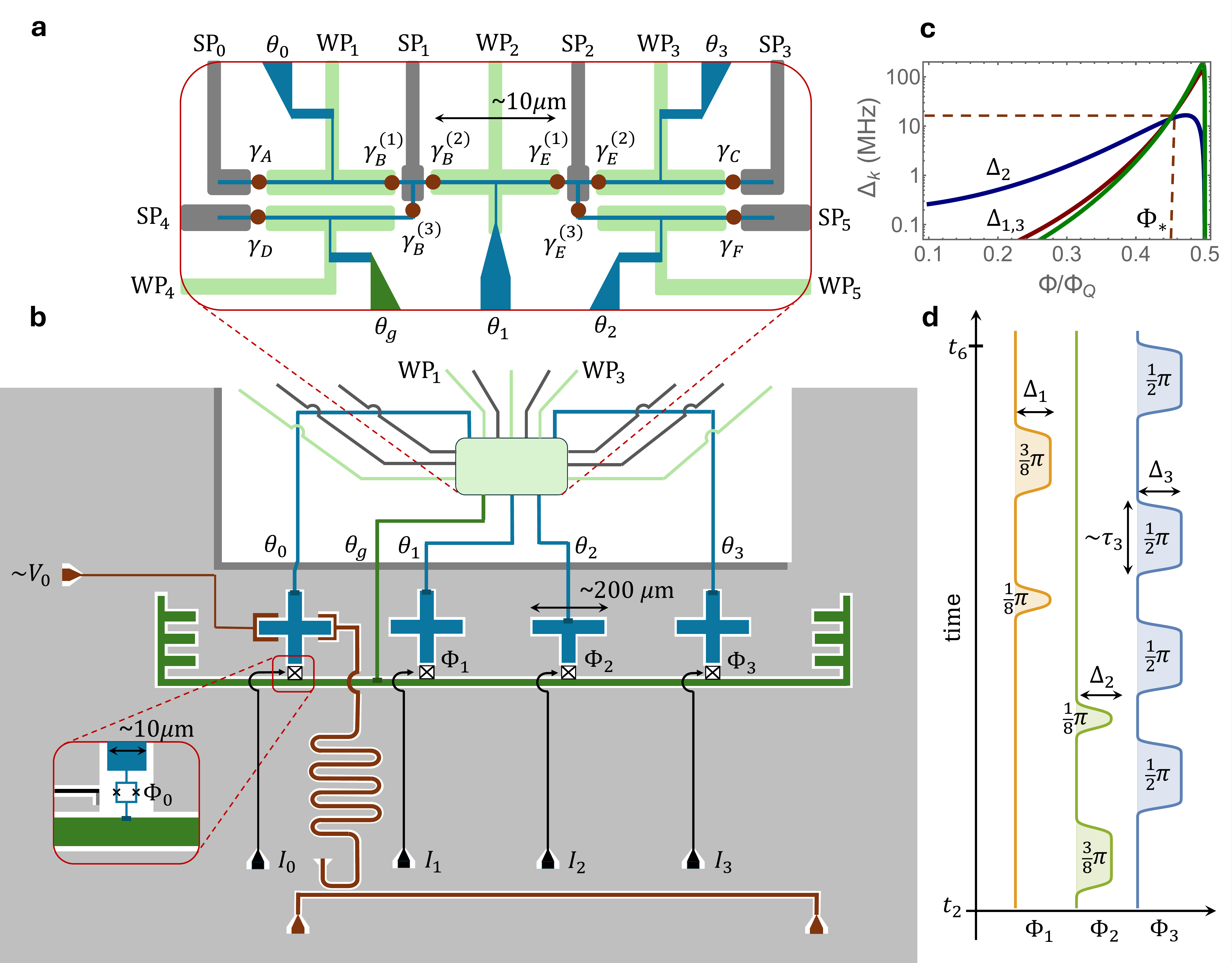}
    \vspace{0.2cm}
    \caption{\justifying 
    \textbf{A layout design.} A sketch of a possible quantum chip for the experimental detection of flux-controlled Majorana braiding. 
    The device comprises two principal components. \textbf{a,} The smaller upper section hosts five one-dimensional proximitized InAs nanowires, which can be tuned by plunger gates ${\rm WP}_i$ into the topological regime hosting boundary MZMs (red dots). 
    Supplementary gates ${\rm SP}_i$ are used to shape the individual nanowires. 
    In particular, gates ${\rm SP}_1$ and ${\rm SP}_2$ control the strengths of the Josephson-junction tunnelling couplings between nanowires. 
    The design of this section is largely inspired by topological-qubit devices developed by Microsoft Quantum~\cite{microsoft_2025, MicrosoftQuantum:2025}. 
    \textbf{b,} The nanowire region is linked to the transmon architecture by five superconducting `whiskers'. The transmon architecture comprises four transmons connected by tunable Josephson junctions (JJs) to a common ground gate (shown in green). 
    Each transmon is controlled by voltage and flux lines, and the parity of its ground state can be measured with a readout resonator (see \hyperref[sec:methods]{Methods}). 
    For clarity, these elements are shown only for the leftmost transmon. 
    Note that not all elements are drawn to the same scale. 
    A parallel magnetic field, $B>B_c\simeq 2~{\rm T}$, should be applied to the chip along the nanowires' direction to drive the nanowires into the topological regime. 
    \textbf{c,} Majorana couplings as functions of magnetic flux. 
    Parameters are: $E_{J,(1,2)}/h = 10~{\rm GHz}$, $E_{J,(3)}/h = 12~{\rm GHz}$,  $E_{C,(1,3)}/h = 0.4~{\rm GHz}$, $E_{C,(2)}/h = 0.6~{\rm GHz}$. 
    For the optimal flux bias $\Phi_* = 0.45\times \Phi_Q$, with the flux quantum $\Phi_Q = h c/2e$, one obtains $\tau_k = \pi \hbar/\Delta_k \simeq 35~{\rm ns}$. 
    \textbf{d,} The pulse sequence corresponding to part of the non-adiabatic braiding protocol for $N=2$,
    matching $t \in [2\tau,6\tau]$ in Extended Data Fig.~\ref{fig:pulses}. 
    Fractions of $\pi$ denote the phases accumulated during each pulse.
    Additional details of the top-transmon architecture are discussed in Supplementary Sec.~\ref{app:top-transmon_details}.}
    \label{fig:top_transmon_design}
\end{figure*}

An important aspect of the proposed non-adiabatic braiding protocol is that, in principle, it can be realized equally well with genuine MZMs.
Here, we illustrate this idea with one possible scheme (Fig.~\ref{fig:top_transmon_design}), based on ref.~\citenum{hyart_2013}, with layout details adapted to recent developments at Microsoft Quantum~\cite{microsoft_2025, MicrosoftQuantum:2025}. 
It consists of five superconducting topological nanowires hosting 10 MZMs ($\gamma_A$, $\gamma_B^{(1)}$, \dots, $\gamma_F$) (Fig.~\hyperref[fig:top_transmon_design]{5a}), linked to a set of four transmons connected to a common ground gate, shown in green (Fig.~\hyperref[fig:top_transmon_design]{5b}). 
Each nanowire shares a joint superconducting phase ($\theta_k$ or $\theta_g$) with either a corresponding transmon or the ground gate, which can be realized by thin `whisker'-like interconnects.
Three energy scales define a microscopic model of such a device: the charging ($E_C$) and Josephson ($E_J$) energies of the transmons, and the Majorana tunnel couplings ($E_T$) of the two T-junctions, the latter being controllable by gates ${\rm SP}_{1,2}$. 
For concreteness, one may tune them to $E_T \sim \omega_q = \sqrt{8 E_C E_J}$, where $\omega_q$ is the transmon frequency, so that the condition $E_C \ll E_T \lesssim E_J$ is met.

As shown in ref.~\citenum{hyart_2013}, the effective low-energy Hamiltonian of such a minimal model can be brought to one of two forms, depending on whether the device operates in the parity-measurement or the braiding-protocol mode. 
In the latter case (flux $\Phi_0=0$), it matches Eq.~\eqref{eq:hamiltonian}:
\begin{equation}
\label{eq:H_B_MZMs}
    H_{\rm braid} = - \ii \Delta_1 \gamma_B \gamma_E - \ii \Delta_2 \gamma_E \gamma_F - \ii \Delta_3 \gamma_E \gamma_C. 
\end{equation}
Here we have used the fact that, at energies below $E_T$, the three Majoranas $\gamma_B^{(1,2,3)}$ fuse into one complex fermion and one true MZM, denoted by $\gamma_B$. 
The same holds for the second T-junction. 
The couplings $\Delta_k$ depend on all three remaining fluxes $\Phi_k$ ($k=1,2,3$). 
Nevertheless, each $\Phi_k$ can be used to control the corresponding hybridization $\Delta_k$, owing to the exponential sensitivity of the transmons' charge dispersion amplitudes to the fluxes (see~\hyperref[sec:methods]{Methods}).

For concreteness, we assume that the chip operates in a magnetic field above a critical value ${B_c \simeq 2~{\rm T}}$ and
take the transmon parameters $E_J/h \sim 10~{\rm GHz}$ and $E_J/E_C \sim 20$. 
As shown in Fig.~\hyperref[fig:top_transmon_design]{5c}, an optimal choice of the flux bias yields time scales ${\tau_k = \pi \hbar / \Delta_k(\Phi_*)}$, all of order $35~{\rm ns}$. 
The gate-based braiding protocol, shown for $N=2$ in Fig.~\hyperref[fig:top_transmon_design]{5d}, then consists of a sequence of short flux pulses of maximal amplitude $\Delta_k$, with varying shapes and durations chosen such that the corresponding phases are quantized as ${\phi_f = f\times \pi/2}$, where $f=1/4$, $3/4$ or $1$.
For more details on the device parameters and a calibration procedure of the braiding protocol, see Supplementary Sec.~\ref{app:top-transmon_details}.

The physical braiding protocol starts with a measurement of the parity operator $\calP_{AB} = -\ii\gamma_A^\pd \gamma_B^\pd$, achieved by dispersive readout of the leftmost transmon in Fig.~\hyperref[fig:top_transmon_design]{5b}, characterized by the phase $\theta_0$. 
During the measurement, the flux $\Phi_0$ is tuned to $\Phi_*$ while $\Phi_{1,2,3} \to 0$. 
In the presence of MZMs, the transmon transition frequencies, and hence the dispersive shift of the readout-resonator frequency, become parity dependent. This enables a QND measurement~\cite{Krantz:2019} of $\calP_{AB}$ (see~\hyperref[sec:methods]{Methods} for details).

After initialization, the flux $\Phi_0$ is switched off and the braiding cycle described above is run $n$ times (${n \in \{1,2,3,4\}}$), with the parity $\calP_{AB}$ measured again at the end. 
Such rounds of measurement are repeated sufficiently many times and the outcomes recorded. 
The expected result is that $\calP_{AB}$ is flipped with probability $50$\% for $n=1,3$ and with probability close to $100$\% for $n=2$. 
For $n=4$ cycles, no change in $\calP_{AB}$ is predicted in almost all runs.
This follows from the unitary evolution operator of the system, $U_n = \exp(\frac{\pi n}{4}\gamma_C \gamma_B)$, where $\gamma_{C/B}$ are the Majoranas being braided. 
With the model parameters given in the caption of Fig.~\ref{fig:top_transmon_design}, four braiding cycles require about 1.3~$\mu$s, which is well below the minimal parity switching time $\tau_X = 14.5~\mu$s reported for Majorana nanowires in ref.~\citenum{MicrosoftQuantum:2025}, indicating the feasibility of our proposal.


\section*{Conclusion}

Majorana zero modes have so far eluded experimental detection: only some signatures of their nature have been observed, and these do not suffice for a clear identification. 
Arguably, only an experimental verification of their non-Abelian statistics will finally prove their existence. 
Most device proposals rely on either adiabatic or measurement-based braiding. Adiabatic protocols are slow by construction, whereas measurement-based protocols accumulate readout errors, which remain a major error source in state-of-the-art quantum hardware.

Our quantum simulation reveals a non-adiabatic alternative, which we call \textit{gate-based braiding}. 
Because it descends from an adiabatic protocol by discretization, it requires no measurements during a braid. 
It needs only discrete control over the couplings between pairs of Majoranas in a T-junction geometry, applied with a minimal number of pulses, which makes the protocol much faster than its adiabatic parent. 
The protocol is short enough that we could emulate it on conventional qubits, which lack topological protection, using the \texttt{ibm\_fez} device with a basic set of error-mitigation techniques.
Encouraged by recent advances in candidate topological nanowires and in operational transmons in strong magnetic fields, we argue that the gate-based protocol is compatible with the capabilities of current hardware platforms.
These results open a realistic path toward testing for non-Abelian braiding statistics in candidate topological superconductors.


\section*{Methods}\label{sec:methods}

\subsection*{Model Background}
The main text is accompanied by additional material in the Supplementary Information.
Supplementary Sec.~\ref{app:majorana} briefly introduces the algebra of Majorana fermions
and summarizes their representation as Pauli string operators via the Jordan-Wigner transformation, together with the basic properties of this mapping.
In Supplementary Sec.~\ref{app:condmat}, we introduce the emergence of MZMs on the edges of $p+\ii p$ superconductors, based on Fu and Kane's composite architecture~\cite{fu_kane_2008,fu_kane_2009}.
Supplementary Sec.~\ref{app:berryphase} provides a proof of the adiabatic protocol~\cite{burrello_2013} on the T-junction in the Majorana setting.

\subsection*{Trotter Step Decomposition}

The Trotterized time evolution in Eq.~\eqref{eq:trotter_evolution} approximates the time-ordered propagator~\eqref{eq:exact_propagator} by a set of discrete gates.
This corresponds to replacing the continuous parameter tuning shown in Extended Data Fig.~\ref{fig:adiabatic_protocol} with a collection of isolated pulses shown in Extended Data Fig.~\ref{fig:pulses}.
However, for most common quantum hardware, these pulses cannot be applied directly and require a suitable decomposition for experimental implementation.
Extended Data Fig.~\ref{fig:circuit_decompositions} shows circuit representations of these building blocks in a standard gate set.
We use these decompositions to assemble the full Trotterized propagator $U_{\tau,N}$ and the inverse braid gate $S^\dagger$ in the experimental circuits shown in Fig.~\ref{fig:experiment_circ}.
All circuits for experiments and numerics were implemented in \texttt{qiskit}~\cite{qiskit_2024}.

\subsection*{Minimum Gate Fidelity}

Evaluating the minimum gate fidelity~\eqref{eq:minimum_gate_fidelity} requires two key ingredients: the preparation of arbitrary ground states and minimization through an appropriate algorithm.

In Supplementary Sec.~\ref{app:qubitGS}, we derive a formula for a ground state basis in the framework of second quantization.
This basis is equivalent to the qubit-space basis written in Eq.~\eqref{eq:qubitG_basis} and can be prepared by the circuit in Fig.~\ref{fig:groundstateprep}.

In Supplementary Sec.~\ref{app:extema}, we treat the problem of minimizing the gate fidelity analytically.
First, we show that the minimum gate fidelity on the ground state space is a suitable quantity to certify braiding.
To this end, we decompose $S^\dagger$ and $U$ into the two energy sectors and show that
\begin{claim}
    The minimum gate fidelity defined in Eq.~\eqref{eq:minimum_gate_fidelity} attains the value ${F^{\rm min}_{V_0}=1}$ if and only if ${U\eval_{V_0}\sim S\eval_{V_0}}$.
\end{claim}

Second, we decompose the low-energy sector into the blocks $V_0^+$ and $V_0^-$ and exploit the fact that both operators preserve fermionic occupation parity to show that
\begin{claim}
    $F^{\mathrm{min}}_{V_0}$ can be evaluated by scanning the gate fidelities through a superposition of the subspaces $V_0^+$ and $V_0^-$ according to Eq.~\eqref{eq:minimum_evaluation}.
\end{claim}

This reduces the minimization problem to a one-dimensional scan in the ground-state space.
The numerical results depicted in Fig.~\ref{fig:fidelity_matrix} were obtained by evaluating the expression on a sufficiently fine grid for ${\theta\in[0,\pi/2]}$.
To this end, we implemented a two-qubit version of the circuit via the Jordan-Wigner mapping ${(\gamma_L^\pd,\gamma_R^\pd,\gamma_B^\pd,\gamma_C^\pd)\mapsto(X_1,Y_1,Z_1X_2,Z_1Y_2)}$, such that the initial Hamiltonian corresponds to $\calH(0)\mapsto Z_2$ and the matrix elements in Eq.~\eqref{eq:minimum_evaluation} can be computed from the two diagonal entries of $S^\dagger U$ that correspond to $V_0^+$ and $V_0^-$.

\subsection*{The \texttt{ibm\_fez} Processor}

The \texttt{ibm\_fez} device is a QPU of IBM's Heron r2 architecture, which is based on superconducting transmon qubits with tunable couplers.
It has 156 qubits in a heavy-hexagon topology and is accessible via the IBM Quantum Platform and the \texttt{qiskit\_ibm\_runtime} module.
Our experiments run circuits on qubits \texttt{q123}, \texttt{q124}, \texttt{q125}, and \texttt{q136}.
The relevant calibration data at the time of the experiments are summarized in Extended Data Table~\ref{tab:calibration}.

The single-qubit gate set consists of $\{RZ, RX, \sqrt{X}, X, I\}$, where $RZ,RX$ denote arbitrary rotations around the z- and x-axis, respectively.
While $RX,\sqrt{X},X$ are implemented using calibrated pulses, the $RZ$ gate is implemented via phase tracking of the transmon's natural rotation at its transition frequency.
Our transpiled circuits do not contain the $RX$ rotation, so the relevant calibration data are the errors of $\sqrt{X}$ and $X$.

The two-qubit gate set is given by $\{CZ,RZZ\}$, where $RZZ$ denotes a two-qubit rotation generated by $Z\otimes Z$ and $CZ$ is the controlled-$Z$ operation.
Since our error-mitigation relies on PT and ZNE, we do not use the native $RZZ$ rotation.

\subsection*{Error Mitigation}
With \texttt{optimization\_level=3} in the \texttt{qiskit transpiler}, the resulting circuits contain $67$ rounds of  $CZ$-gates and $290$ - $295$ single-qubit operations with a combined depth of $232$ - $235$, necessitating error-mitigation to yield meaningful results. 
We use a fairly standard set of error mitigation approaches: Pauli Twirling (PT) (also known as frame randomization or randomized compiling), Dynamical Decoupling (DD), readout assignment matrix inversion, and Zero-Noise Extrapolation (ZNE).

PT consists of randomly generating a set of four single-qubit Pauli gates around each two-qubit gate such that its logical expression remains unchanged up to a global phase. 
Randomly sampling all possible conjugations decreases the worst-case error rate and makes the noise easier to model~\cite{Wallman_2016, Ware_2021, Kim_2023}. 
DD consists of running idle qubits in the scheduled circuit and applying a sequence of single-qubit gates followed by their inverses after some delay. This protects against environmentally induced dephasing and decoherence, and has been found to reduce crosstalk between gates~\cite{Lidar_2014, Ezzell2023, Kim_2023}. 
We use the \texttt{PadDynamicalDecoupling} qiskit transpiler pass with a balanced sequence of two $X$ gates.

Owing to the small number of qubits, we handle readout errors by directly estimating the assignment matrix $A$, whose entries $\langle x|\mathcal{A}|y\rangle$ represent the probability of measuring result $x$ when the true result is $y$, due to noise channel $\mathcal{A}$. 
To this end, we run each of the $2^{q}$ circuits ($q$ is the number of qubits) that together generate the full space of possible bit strings, fill in an expectation value for $A$ from their measurement results, and apply its inverse to the measurement results to be mitigated.

Finally, we use a recent variant of digital ZNE: inverted-circuit ZNE (icZNE)~\cite{koenig_2024}. 
This method starts with the typical digital ZNE approach, generating expectation values for circuits in which each two-qubit gate is executed in place $\lambda$ times for ${\lambda=1,3,5}$. 
For each $\lambda$ level, a number of PT circuits are generated. Finally, the inverse of each of these circuits is run, and an estimate of the noise strength $\epsilon$ is extracted from the measured probability $P_0$ of detecting all qubits in state $\ket{0}$; see Supplementary Sec.~\ref{app:mitigation} for details and a comparison to standard ZNE.

For each $\lambda$ level, we used 16 PT circuits, which has been found sufficient for many applications~\cite{vanDenBerg_2023, Kim_2023}, and 1,600 shots per twirled circuit as well as 1,600 shots for each $A$ matrix circuit. 
We implemented these tools by hand in \texttt{qiskit} using the \texttt{qiskit\_ibm\_runtime sampler} primitive~\cite{qiskit_2024}.

\subsection*{Circuit Transpiling}

As a first step, we transpile the raw circuits from Sec.~\ref{subsec:experiment} for the \texttt{ibm\_fez} backend using the function \texttt{generate\_preset\_pass\_manager} at \texttt{optimization\_level=3}.
The algorithm chose the qubit layout mapping $(\texttt{q1},\texttt{q2},\texttt{q3},\texttt{q4})\mapsto(\texttt{q125},\texttt{q123},\texttt{q124},\texttt{q136})$ and optimized the circuits to the depth given in the previous section.

As a second step, we modify the pass manager to implement error-mitigation.
We ensure that the \texttt{layout} and \texttt{routing} stages apply the same layout mapping as in the first transpilation.
We then add PT and insert additional $CZ$ gates for ZNE at the \texttt{post\_optimization} stage.
Since PT of individual $CZ$ gates may produce redundant sequences of single-qubit gates, we apply the functions \texttt{Optimize1qGatesDecomposition} and \texttt{Optimize1qGatesSimpleCommutation} to remove them.
To set the circuit timings at the \texttt{scheduling} stage, we use the function \texttt{ALAPScheduleAnalysis}.
Subsequently, \texttt{PadDynamicalDecoupling} identifies the idle times of the qubits and inserts a suitable number of $X$-$X$ sequences for DD.
This procedure was performed for ZNE levels $1,3,5$ with 16 random realizations of PT.

Finally, we also assemble the inverse circuits of each experiment to estimate the error strength as defined for icZNE~\cite{koenig_2024}.

\subsection*{Flux-controlled Coupling and Parity Readout}\label{sec:flux_control_and_redout}

The couplings $\Delta_k$ depend on all three remaining fluxes $\Phi_k$ ($k=1,2,3$). The transmons' charge dispersion amplitudes are
\begin{equation}
\label{eq:U_k}
    \epsilon^{(k)}_0(\Phi_k) = {\cal N}\,{E^{1/4}_{C,k}\, E^{3/4}_{J,k}(\Phi_k)} \, e^{- \sqrt{8 E_{J,k}(\Phi_k)/E_{C,k}}},
\end{equation}
where $E_{J,k}(\Phi_k) = E_{J,k} |\cos(\pi \Phi_k/\Phi_Q)|$ is the (tunable) Josephson energy and ${\cal N} = 16/(2\pi^2)^{1/4}$ is a normalization constant. 
For the Majorana couplings, one generally finds~\cite{hyart_2013} that $\Delta_k({\bf \Phi}) = \epsilon^{(k)}_0 (\Phi_k) \lambda_k({\bf \Phi})$, where the functions $\lambda_k$ are smooth and $\Phi_Q$-periodic in each flux, and $\Phi_Q = h c/2e$ is the magnetic flux quantum.
The amplitudes~\eqref{eq:U_k}, in contrast, are exponentially sensitive to the fluxes $\Phi_k$ owing to the large ratio $E_J/E_C \gg 1$. 
Thus, tuning a single flux $\Phi_k$ close to $\Phi_Q/2$ (with the others set to zero) `switches on' the corresponding amplitude $\Delta_k$. 
To good accuracy, the explicit flux dependence of all three amplitudes is given by
\begin{eqnarray}
    \Delta_1(\Phi_1) &=& \epsilon^{(1)}_0(\Phi_1)/2, \qquad \Delta_3(\Phi_3) = \epsilon^{(3)}_0(\Phi_3)/\sqrt{2} \nonumber \\
    \Delta_2(\Phi_2) &=& \epsilon^{(2)}_0(\Phi_2) \,\cos({\pi}\, \Phi_2/\Phi_Q).
\end{eqnarray}

To analyze the parity measurement, one can use the standard circuit-QED framework~\cite{Blais:2021}, in which the coupling of a transmon to a readout resonator is well described by a Rabi-like Hamiltonian. 
In the presence of MZMs, the transmon transition frequencies become parity dependent. 
In particular, $f_{01}^\pm = \omega_{q}  \pm (\epsilon_0 + \epsilon_1)/\sqrt{2}$, where $\epsilon_1 = 2^{7/2} (E_{J}/E_{C})^{1/2} \epsilon_0 $ and the two signs refer to the even/odd parity sectors. 
The `dispersive shift' of the resonator frequency, $\omega_R \to \omega_R - \chi$, is then given by
\begin{equation}
    \chi^\pm =\frac{g^2 E_C}{\Delta^\pm(E_C - \Delta^\pm)}, \qquad \Delta^\pm = f_{01}^\pm - \omega_R,
\end{equation}
where the transmon is assumed to be in its (parity-dependent) ground state and $g$ is the transmon–resonator coupling strength. 
As a result, the even/odd dependence of $\chi$ enables a QND measurement~\cite{Krantz:2019} of the parity operator~$\calP_{AB}$.


\section*{Data availability}
All numerical and experimental data are available via Zenodo at DOI: \href{https://doi.org/10.5281/zenodo.24934788}{10.5281/zenodo.24934788}.

\section*{Code availability}
Code for generating and evaluating numerical and experimental data is available via Zenodo at DOI: \href{https://doi.org/10.5281/zenodo.24934788}{10.5281/zenodo.24934788}.


\section*{Acknowledgements}
We thank Yoichi Ando for suggesting the Majorana T-junction toy model in the $p+ip$ ring architecture.
We acknowledge the use of IBM Quantum services for this work. 
The views expressed are those of the authors, and do not reflect the official policy or position of IBM or the IBM Quantum team.

\section*{Author contributions}
D.B. conceived the project.
S.S. and M.D.-S. developed the theoretical background.
S.S. and T.B. implemented the Trotterization circuits and code for numerical evaluation.
K.L. provided the code for error-mitigation. 
K.L. and S.S. performed the experiments.
D.B. designed the top-transmon proposal.
B.F. and D.B. supervised the project.
All authors discussed the results and contributed to writing and editing the manuscript.

\section*{Funding}

This work was funded by the European Union (Project OpenSuperQPlus, Grant No. 101113946), the Deutsche Forschungsgemeinschaft (DFG, German Research Foundation) under Germany's Excellence Strategy – EXC 2004/2 – 390534769 and – Project No. FA 1884/5-1, and by the Q-Neko project, which has received funding from the European Union's Horizon Europe research and innovation programme under Grant Agreement No. 101241875.

\section*{Competing interests}
The authors declare no competing interests.


\begin{extendedfigure*}[t!]
    \Centering
    \begin{subfigure}[b]{0.45\linewidth}
        \Centering
        \caption{}
        \includegraphics[width=\linewidth]{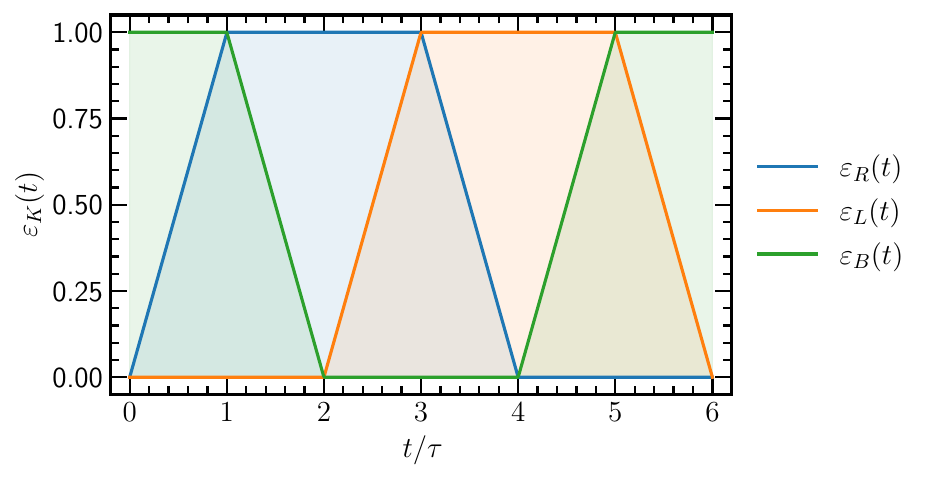}
        \label{fig:adiabatic_protocol}
    \end{subfigure}\hspace{0.09\linewidth}
    \begin{subfigure}[b]{0.45\linewidth}
        \Centering
        \caption{}
        \includegraphics[width=\linewidth]{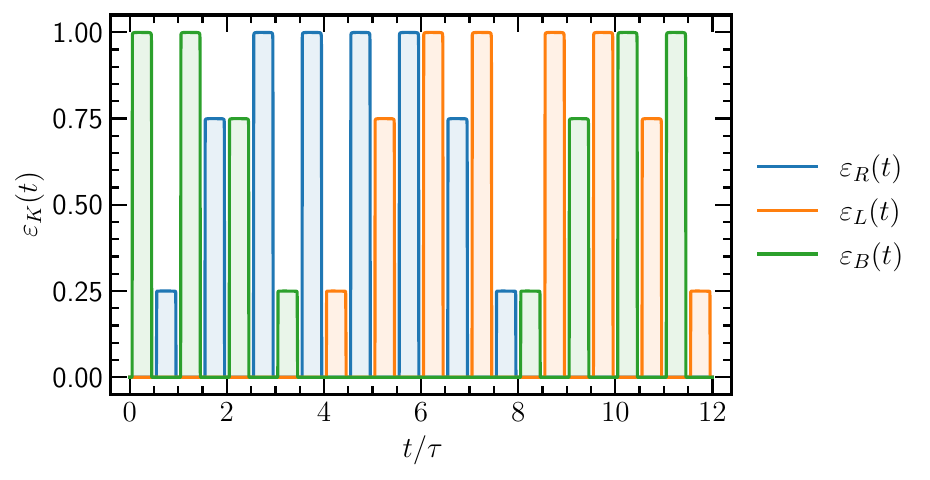}
        \label{fig:pulses}
    \end{subfigure}
    \caption{\justifying 
    \textbf{Coupling parameters as functions of time for the different protocols.} \textbf{a},  Continuous braiding protocol~\eqref{eq:protocol}. Adiabaticity applies for $\tau\gg 1$. \textbf{b}, The non-adiabatic pulse protocol, equivalent to Trotterization for $N=2$ steps per $\tau$. Pulses end at $t=12\tau$ since each of the $6N$ instants of time applies two gates of duration $\tau/N$.}
\end{extendedfigure*}

\begin{extendedfigure*}[t]
    \Centering
        \begin{subfigure}[t]{0.45\linewidth}
        \caption{}
            \Centering
            \includegraphics[width=\linewidth]{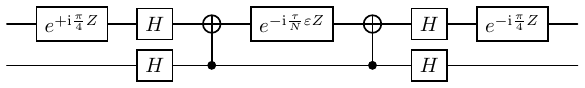}
            \label{fig:rotation_gate_a}
        \end{subfigure}\hspace{0.05\linewidth}
        \begin{subfigure}[t]{0.45\linewidth}
        \caption{}
            \Centering
            \includegraphics[width=\linewidth]{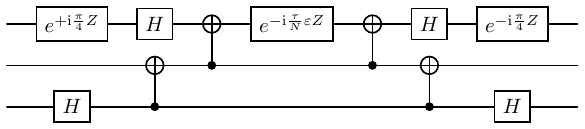}
            \label{fig:rotation_gate_b}
        \end{subfigure}
    \caption{\justifying 
    \textbf{Circuit decompositions of the building blocks of time evolution.} \textbf{a}, Decomposition of gate $e^{-\ii\frac{\tau}{N}\varepsilon Y\otimes X}$.
    \textbf{b}, Decomposition of gate $e^{-\ii\frac{\tau}{N}\varepsilon Y\otimes Z \otimes X}$.}
    \label{fig:circuit_decompositions}
\end{extendedfigure*}

\begin{extendedtable*}[t]
    \centering
\begin{subtable}{0.19\linewidth}
    \centering
    \subcaption{}
    \begin{tabular}{ccc} \hline
        qubit & $T1\ [\mu s]$ & $T2\ [\mu s]$ \\ \hline
        \texttt{q123} & 167.1 & 68.6 \\
        \texttt{q124} & 126.5 & 141.8 \\
        \texttt{q125} & 205.4 & 50.7 \\
        \texttt{q136} & 119.5 & 116.8 \\ \hline
    \end{tabular}
\end{subtable}
\begin{subtable}{0.24\linewidth}
    \centering
    \subcaption{}
    \begin{tabular}{cc} \hline
        qubit & $X\text{-}/\sqrt{X}$-error $[\times10^{-4}]$\\ \hline
        \texttt{q123} & 1.7 \\
        \texttt{q124} & 4.0 \\
        \texttt{q125} & 1.1 \\
        \texttt{q136} & 2.1 \\ \hline
    \end{tabular}
\end{subtable}
\begin{subtable}{0.25\linewidth}
    \centering
    \subcaption{}
    \begin{tabular}{cc} \hline
        qubit pair & $CZ$-error $[\times10^{-4}]$ \\ \hline
        (\texttt{q136},\texttt{q123}) & 27.8 \\
        (\texttt{q123},\texttt{q124}) & 18.0 \\
        (\texttt{q124},\texttt{q125}) & 16.2 \\
         & \\ \hline
    \end{tabular}
\end{subtable}
\begin{subtable}{0.24\linewidth}
    \centering
    \subcaption{}
    \begin{tabular}{cc} \hline
        qubit & readout error $[\times10^{-4}]$ \\ \hline
        \texttt{q123} & 68.4 \\
        \texttt{q124} & 47.6 \\
        \texttt{q125} & 159.9 \\
        \texttt{q136} & 64.7 \\ \hline
    \end{tabular}
\end{subtable}
    \caption{\justifying \textbf{Calibration data of \texttt{q123}, \texttt{q124}, \texttt{q125}, \texttt{q136} at the time of the experiment.} \textbf{a}, Relaxation time $T1$ and coherence time $T2$. \textbf{b}, Calibration of single-qubit gates. The single-qubit gates $X,\sqrt{X}$ are performed in $24~\mathrm{ns}$. \textbf{c}, Calibration data of two-qubit gates. All two-qubit gates are performed in $68~\mathrm{ns}$. \textbf{d}, Readout errors. Readout of a qubit takes $1560~\mathrm{ns}$.}
    \label{tab:calibration}
\end{extendedtable*}

\clearpage



\clearpage

\renewcommand{\appendixname}{}
\section*{Supplementary Information}
\appendix
\counterwithout{equation}{section}
\renewcommand{\theequation}{S\arabic{equation}}
\setcounter{equation}{0}

\section{Majorana Algebra}\label{app:majorana}

Majorana particles are formally a physical realization of a basis set of operators $\lb\gamma_1,\dots,\gamma_{2n}\rb$ that generates the real Clifford algebra $\Cl_{2n}(\bbR)$, defined by the anticommutation relations ${\lb \gamma_i, \gamma_j\rb = 2 \delta_{ij}}$, where $\{\cdot,\cdot\}$ denotes the anticommutator.
A mathematical introduction to this algebraic structure can be found in many textbooks; we refer to ref.~\citenum{gallier_2020}.
The physical exchange of the Majorana particles $\gamma_i$ and $\gamma_j$ is represented by a rotation~\cite{ivanov_2001} of the Majorana basis and acts as
\begin{equation}\label{eq:braidrotation}
    \begin{pmatrix}
        \gamma_i\\ \gamma_j
    \end{pmatrix}\mapsto
    \begin{pmatrix}
        0 & -1\\
        1 & \phantom{-}0
    \end{pmatrix}\begin{pmatrix}
        \gamma_i\\ \gamma_j
    \end{pmatrix}=\begin{pmatrix}
        -\gamma_j\\ \phantom{-}\gamma_i
    \end{pmatrix}.
\end{equation}
Note the minus sign in this definition.
Physical braiding is a continuous process that starts at the identity and can only end in a rotation of the basis, i.e., an element of $\SO(2n)$.
Any such special orthogonal rotation lifts to two elements of the spin group ${\Spin(2n)\subset \Cl_{2n}(\bbR)}$~\cite{gallier_2020}.
More precisely, $\Spin(2n)$ is a double cover of $\SO(2n)$ with isomorphism ${\Spin(2n)/\{1,-1\}\simeq\SO(2n)}$.
For a single braid, the action of 
\begin{equation}\label{eq:clifford_braid}
    B_{ij} = \frac{1}{\sqrt{2}} \left( 1 + \gamma_i \gamma_j \right) = e^{\frac{\pi}{4}\gamma_i\gamma_j} \in \Spin(2n)
\end{equation}
is a lift of the rotation~\eqref{eq:braidrotation} to the spin group in its adjoint representation on the Clifford algebra, i.e., ${B_{ij}^\pd \gamma_i B_{ij}^{-1}=-\gamma_j}$ and ${B_{ij}^\pd \gamma_j B_{ij}^{-1}=\gamma_i}$.

Complexification ${\Cl_{2n}(\bbC) \equiv \Cl_{2n}(\bbR) \otimes \bbC}$ enables the construction of a complex fermionic basis $\lb c_1^\pd,\dots,c_n^\pd,c_1^\dagger,\dots,c_n^\dagger\rb$ by defining
\begin{equation}\label{eq:complex_fermions}
\begin{aligned}
    &c_i=\frac{1}{2}\left(\gamma_{2i-1}+\ii\gamma_{2i}\right),\\
    &c_i^\dagger=\frac{1}{2}\left(\gamma_{2i-1}-\ii\gamma_{2i}\right),
\end{aligned}
\end{equation}
which obey the canonical anticommutation relations ${\lb c_i, c_j\rb=\lb c_i^\dagger, c_j^\dagger\rb=0}$ and ${\lb c_i^\dagger, c_j\rb=\delta_{ij}}$.
Choosing a vacuum state $\ket{\Omega}$ by requiring ${c_i\ket{\Omega}=0}$ for all ${i=1,\dots,n}$, one obtains a Fock space of fermionic quantum states
\begin{equation}\label{eq:fock}
    \calF=\vspan_\bbC\left\lb (c_1^\dagger)^{k_1}\dots(c_n^\dagger)^{k_n}\ket{\Omega} \eval \ k_1,\dots,k_n\in\lb0,1\rb \right\rb.
\end{equation}
It is common to introduce the bit string state notation ${\ket{k_1,...,k_n}\equiv(c_1^\dagger)^{k_1}\dots(c_n^\dagger)^{k_n}\ket{\Omega}}$.
A Majorana braid acts naturally on Fock space through its spinor representation, Eq.~\eqref{eq:clifford_braid}. 

We now define some important operators on the Fock space in the Clifford representation and review their role in the Majorana context.
The observable ${n_i=c_i^\dagger c_i}$ defines the occupation number of fermion $i$, i.e., ${n_i\ket{k_1,\dots,k_n}=k_i\ket{k_1,\dots,k_n}}$.
The corresponding local parity ${\calP_i=(-1)^{n_i}}$ acts as ${\calP_i\ket{k_1,\dots,k_n}=(-1)^{k_i}\ket{k_1,\dots,k_n}}$ and is best represented in Majorana operators: ${\calP_i=\id-2n_i=-\ii\gamma_{2i-1}\gamma_{2i}}$.
The energy of the two parity states of MZMs splits if the modes are coupled and their wave functions overlap~\cite{cheng_2009}.
In the architecture, this occurs upon application of couplings and is called \textit{hybridization}.
Hence, the effective Hamiltonian~\eqref{eq:hamiltonian} is built from local parity operators.

Global parity is defined as the product of all local parity operators: ${\calP=\prod_{i=1}^n \calP_i=(-\ii)^{n}\gamma_1\dots\gamma_{2n}}$.
Note that it commutes with all local parities and with the braid gate $B_{ij}$.
It follows that global parity is conserved in the Majorana system.
Consequently, the Fock space $\calF$ cannot store the information of ${n=\log_2(\dim(\calF))}$ qubits, as Eq.~\eqref{eq:fock} might suggest.
In fact, due to the conservation of global parity, the maximum number of logical qubits encoded in $2n$ Majoranas is ${n-1}$.

The Jordan-Wigner transformation~\cite{jordan_wigner_1928} represents the Majorana algebra as Pauli string operators on a qubit system.
One possible convention defines the transformation of operators with even and odd indices as
\begin{equation}
\begin{aligned}
    \gamma_{2i-1}^\pd &\mapsto Z_1\cdots Z_{i-1}X_i,\\
    \gamma_{2i}^\pd &\mapsto Z_1\cdots Z_{i-1}Y_i,
\end{aligned}
\end{equation}
where ${X_i,Y_i,Z_i}$ act on qubit ${i=1,\dots,n}$.
The mapping itself depends on the ordering of the physical Majoranas in the system.
Defining complex fermionic operators according to Eq.~\eqref{eq:complex_fermions}, these are mapped to
\begin{equation}
\begin{aligned}
    &c_i^\pd\mapsto Z_1\cdots Z_{i-1}\frac{X_i+\ii Y_i}{2},\\
    &c_i^\dagger\mapsto Z_1\cdots Z_{i-1}\frac{X_i-\ii Y_i}{2}.
\end{aligned}
\end{equation}
Note that ${\frac{1}{2}(X+\ii Y)=\ket{0}\bra{1}}$ and ${\frac{1}{2}(X-\ii Y)=\ket{1}\bra{0}}$ hold, so the bit string basis of the qubit space is in one-to-one correspondence with the occupation-number basis of the complex fermions.
The local parities $\calP_i$ are represented by the Pauli gates $Z_i$, which form a string in the fermion mapping.


\section{$p+ip$ Ring Architecture}\label{app:condmat}

\begin{suppfigure}[t!]
    \centering
\includegraphics[width=1.\columnwidth]{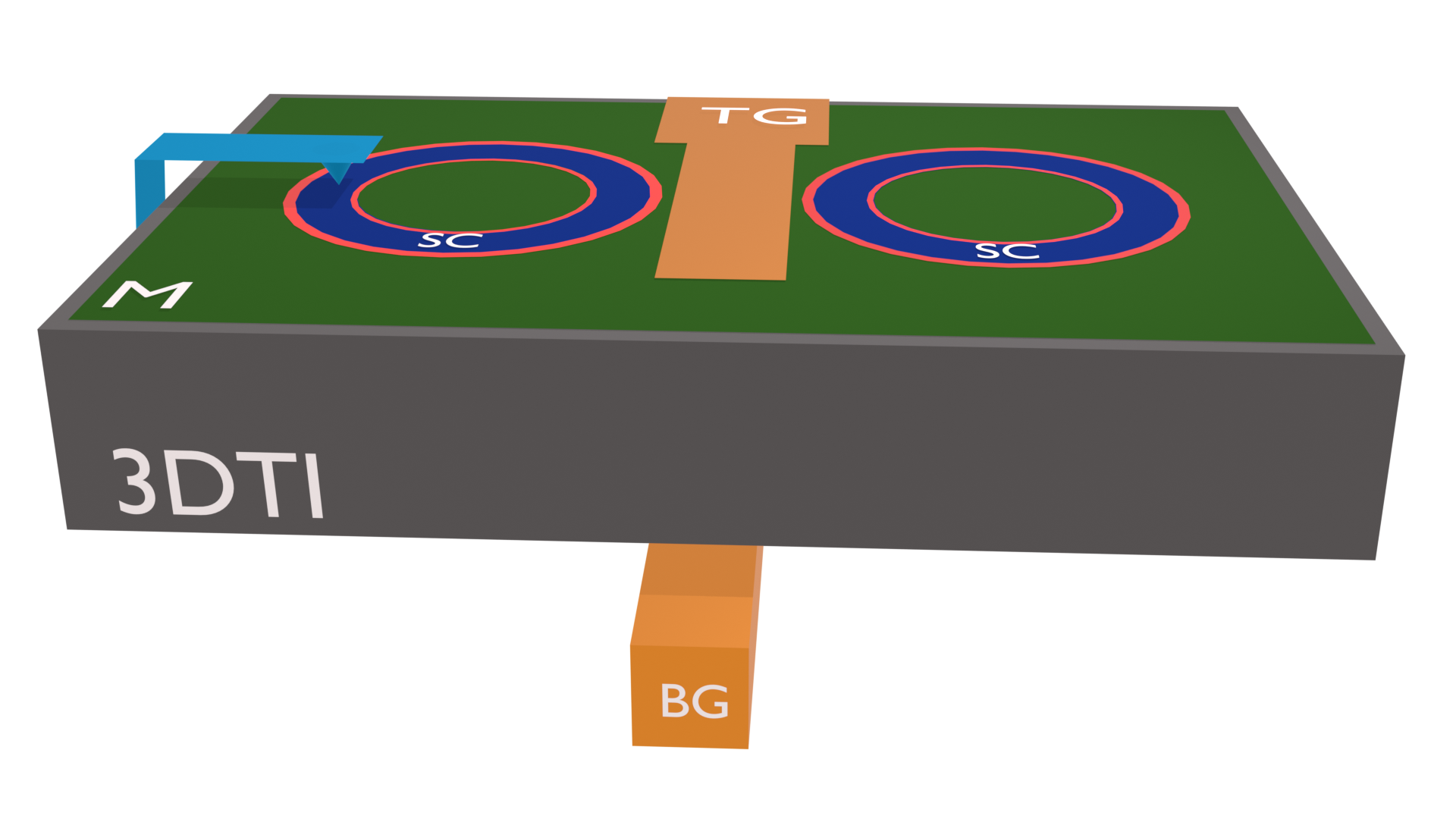}
    \caption{\justifying 
    \textbf{Experimental layout.} 
    Arrangement of two two-dimensional ring-shaped superconducting regions (SC) on the surface of a 3DTI, with the remaining surface coated by a thin ferromagnetic film (M). 
    A back gate (BG) beneath the 3DTI and a top gate (TG) provide global and local tuning of the chemical potential $\mu_{\rm top}$. A device for tunnel spectroscopy is placed at the left SC ring.}
    \label{fig:architecture}
\end{suppfigure}
Majorana edge modes emerge in effective two-dimensional heterostructures~\cite{fu_kane_2008,fu_kane_2009}, often termed \textit{topological superconductors}~\cite{sato_2017}.
Our setup consists of four thin s-wave superconducting rings on the surface of a three-dimensional topological insulator (3DTI), forming a T-junction (Fig.~\ref{fig:TjunctionBraidingProtocol}, ref.~\citenum{schoen_2018}).
Supplementary Fig.~\ref{fig:architecture} illustrates a potential experimental realization.
Cooper pairs tunnel into the 3DTI surface states, where strong spin-orbit coupling is present, and induce superconductivity via the proximity effect~\cite{chung_2011}.
Breaking time-reversal symmetry through ferromagnetic doping or an applied magnetic field lifts the Kramers degeneracy, yielding an effective $p+\ii p$ superconductor with Majorana edge modes~\cite{moore_read_1991,read_green_2000,ivanov_2001,fu_2010,cheng_2009}.

If a flux quantum $\Phi_Q=hc/2e$ threads the central hole of the superconducting rings, zero-energy states appear in the inner and outer Majorana edge modes~\cite{alicea_2012}.
Together, these two Majorana zero modes form one complex fermion.
For a Majorana-based qubit platform, generating Majorana modes alone is insufficient: the surface chemical potential must be tunable, inter-ring coupling must allow fusion of the outer Majorana zero modes, and the total fermion parity must be conserved and measurable. 
These requirements can be met by tuning $\mu_{\rm top}$ via a back gate beneath the 3DTI into the magnetic gap opened at the surface, ensuring ${\abs{M}>\abs{\mu_{\rm top}}}$, and by implementing inter-ring coupling through surface gates that locally control $\mu_{\rm top}$.

After braiding, the parity of the left ring is measured, for instance via (statistical) tunnel spectroscopy~\cite{akzyanov_2014, ziesen_altland_2023}. 
A successful braiding yields an even or odd outcome with 50\% probability.


\section{Geometric Phase}\label{app:berryphase}

In this section, we prove that the adiabatic cycle from Eq.~(\ref{eq:protocol}) in the main text carries a non-Abelian Berry phase~\cite{berry_1984,simon_1983,wilczek_1984} that implements a braid gate exchanging the Majoranas $\gamma_L^\pd$ and $\gamma_R^\pd$ on the ground state space.
We rewrite the Hamiltonian from Eq.~\eqref{eq:hamiltonian} as
\begin{equation}
    \calH(t)=\ii \gamma_{C}^\pd \sum_{ i=1 }^3 \varepsilon^i(t) \Gamma_i,
\end{equation}
where ${\boldsymbol{\varepsilon}=(\varepsilon_R^\pd,-\varepsilon_L^\pd,\varepsilon_B^\pd)}$ is the vector of the three parameters and ${\boldsymbol{\Gamma}=(\gamma_{R}^\pd,\gamma_{L}^\pd,\gamma_{B}^\pd)}$ is the operator vector of the coupling Majoranas.

We separate the parameter vector into its amplitude $\abs{\boldsymbol{\varepsilon}}$ and its direction ${\rmn\equiv\boldsymbol{\varepsilon}/\abs{\boldsymbol{\varepsilon}}}$, and describe the time evolution of the direction as a rotation ${R(t)\in\SO(3)}$ of the initial configuration ${\rmn(0) = \rme_3}$, such that ${\rmn(t) = R(t)\rme_3}$.
The unit vector follows the sequence ${\rmn(0)=\rme_3\overset{2\tau}{\longrightarrow}\rme_1\overset{2\tau}{\longrightarrow}-\rme_2\overset{2\tau}{\longrightarrow}\rme_3=\rmn(6\tau)}$.
This defines a closed curve $\rmx$ on the two-sphere, whose three sections $\rmx_1$, $\rmx_2$, $\rmx_3$ are each traversed in a time $2\tau$.
Since $R(t)$ is fixed by $\rmn(t)$ only up to rotations about $\rmn(t)$, we choose it as a closed loop, ${R(0)=R(6\tau)=1}$. 
An explicit choice in spherical coordinates is given below.
We now lift the rotation to the adjoint action of the spin group, which yields the sequence ${\gamma_B^\pd\overset{2\tau}{\longrightarrow}\gamma_R^\pd\overset{2\tau}{\longrightarrow}-\gamma_L^\pd\overset{2\tau}{\longrightarrow}\gamma_B^\pd}$:
\begin{equation}
    \calH(t)= \ii \gamma_{C}^\pd \abs{\boldsymbol{\varepsilon}} \tilde{S}\gamma_{B}^\pd \tilde{S}^{-1}
    = \abs{\boldsymbol{\varepsilon}} \tilde{S} \calH(0) \tilde{S}^{-1}
\end{equation}
with ${\tilde{S}(t)\in\Spin(3)}$ lifting the rotation $R(t)$ subject to $\tilde{S}(0)=\tilde{S}(6\tau)=1$.
Let $\{\ket{g_n}\}$ be an orthonormal basis of $V_0$.
Then ${ \{\ket{g_n(t)}=\tilde{S}(t)\ket{g_n}\} }$ is an orthonormal basis of the ground state space at all times.
Let the system start at ${t=0}$ in a ground state configuration ${\ket{\psi(0)} = \sum_n c_n(0)\ket{g_n}}$.
For slow tuning, $1\ll \tau\abs{\boldsymbol{\varepsilon}}$, the system remains close to a ground state configuration according to the adiabatic theorem~\cite{kato_1950}.
We therefore adopt the ansatz ${\ket{\psi(t)}=\sum_n c_n(t)\ket{g_n(t)}}$ for the time evolution, restricting it to the instantaneous ground state manifold.
To determine the equation of motion, we insert $\ket{\psi(t)}$ into Schrödinger's equation ${\ii\dv{}{t}\ket{\psi(t)}=\calH(t)\ket{\psi(t)}}$, which yields
${\ii \sum_n \left( \dot{c}_n\tilde{S}\ket{g_n} +  c_n\dv{}{t}\tilde{S}\ket{g_n} \right) = -\abs{\boldsymbol{\varepsilon}}\ket{\psi(t)}}$.
Multiplying from the left by $\bra{g_m(t)}$ and solving for $\dot{c}_m$ gives
\begin{equation}
    \dot{c}_m = \sum_n\left(\ii \abs{\boldsymbol{\varepsilon}}\delta_{mn} - \bra{g_m}\tilde{S}^{-1}\dv{}{t}\tilde{S}\ket{g_n}\right) c_n.
\end{equation}
This differential equation is solved by integration along the path:
\begin{equation}
    \rmc(6\tau) = e^{\ii \int_0^{6\tau}\dd t \abs{\boldsymbol{\varepsilon}}} \calT  \exp( -  \int_\rmx \calA ) \rmc(0),
\end{equation}
where $\calA_{mn}=\bra{g_m}\tilde{S}^{-1}\dd \tilde{S}\ket{g_n}$ is the non-Abelian gauge potential and $\rmc$ denotes the vector of coefficients.
The first exponential generates a global $\rmU(1)$ phase and is not physically relevant, so we focus on the phase effect of the second term.

In spherical coordinates, we choose ${R(\vartheta,\varphi)=R_z(\varphi)R_y(\vartheta)R_z(-\varphi)}$, which is single-valued at the north pole, ${R(0,\varphi)=1}$.
Along $\rmx_1$ we have ${\varphi=0}$ and ${\vartheta:0\to\pi/2}$; along $\rmx_2$, ${\vartheta=\pi/2}$ and ${\varphi:0\to-\pi/2}$; along $\rmx_3$, ${\varphi=-\pi/2}$ and ${\vartheta:\pi/2\to0}$.
The corresponding lift is ${ \tilde{S}(\vartheta,\varphi)=e^{\frac{\varphi}{2}\gamma_L\gamma_R}e^{\frac{\vartheta}{2}\gamma_R\gamma_B}e^{-\frac{\varphi}{2}\gamma_L\gamma_R} }$, which satisfies ${\tilde S(0)=\tilde S(6\tau)=1}$.
Computing the global connection yields
\begin{align}
    \tilde{S}^{-1}\dd \tilde{S}=&\frac{1}{2}e^{\frac{\varphi}{2}\gamma_L\gamma_R}\gamma_R^\pd\gamma_B^\pd e^{-\frac{\varphi}{2}\gamma_L\gamma_R}\dd \vartheta +\notag\\ &+ \frac{1}{2}\gamma_L^\pd\gamma_R^\pd e^{\frac{\varphi}{2}\gamma_L\gamma_R}\left(e^{\vartheta\gamma_R\gamma_B}-1\right)e^{-\frac{\varphi}{2}\gamma_L\gamma_R}\dd\varphi.
\end{align}

We divide the path $\rmx$ into its three sections $\rmx_1$, $\rmx_2$, $\rmx_3$.
Projecting onto $V_0$ gives the connection components along the path with
\begin{equation}
    \begin{aligned}
        &\calA_{nm}\big\vert_{\rmx_1} = 0,\\
        &\calA_{nm}\big\vert_{\rmx_2} = -\frac{1}{2}\bra{g_n}\gamma_L^\pd\gamma_R^\pd\ket{g_m}\dd\varphi,\\
        &\calA_{nm}\big\vert_{\rmx_3} =  0 .
    \end{aligned}
\end{equation}
Here we use that terms containing $\gamma_B^\pd=\ii(a^\dagger-a)$ vanish because those annihilate $\ket{g_n}$ through $a$ and annihilate $\bra{g_m}$ through $a^\dagger$ after commuting the operator with $\gamma_L^\pd$ or $\gamma_R^\pd$ (cf. Sec.~\ref{subsec:groundstate}).
The non-Abelian geometric phase is carried along the path section on the equator and produces
\begin{equation}
    -\int_{\rm x_2}\calA = \int_0^{-\pi/2}\dd\varphi\ \frac{1}{2}\gamma_L^\pd\gamma_R^\pd=\frac{\pi}{4}\gamma_R^\pd\gamma_L^\pd.
\end{equation}
We obtain the final state
\begin{equation}
    \ket{\psi(6\tau)} = e^{\ii\int_0^{6\tau}\dd t\abs{\boldsymbol{\varepsilon}}} S\ket{\psi(0)}
\end{equation}
with the non-trivial braid operator
\begin{equation}
    S = \calT\exp(-\int_{\rm x}\calA)=e^{\frac{\pi}{4} \gamma_{R}^\pd\gamma_{L}^\pd}.
\end{equation}


\section{Derivation of the Ground State Basis}\label{app:qubitGS}

The conversion between the complex fermions $a$ and $b$ introduced in Sec.~\ref{subsec:groundstate} and the complex fermions $c_C^\pd$ and $c_B^\pd$ is given by
\begin{equation}\label{eq:basis_conversion}
    \begin{pmatrix}
        a\\
        b\\
        a^\dagger\\
        b^\dagger
    \end{pmatrix}
    =\frac{1}{2}
    \begin{pmatrix}
        \phantom{-}1 & \phantom{-}\ii & \phantom{-}1 & \phantom{-}\ii\\
        -\ii & \phantom{-}1 & \phantom{-}\ii & -1\\
        \phantom{-}1 & -\ii & \phantom{-}1 & -\ii\\
        -\ii & -1 & \phantom{-}\ii & \phantom{-}1\\
    \end{pmatrix}
    \begin{pmatrix}
        c_C^\pd\\
        c_B^\pd\\
        c_C^\dagger\\
        c_B^\dagger
    \end{pmatrix}.
\end{equation}
We call ${\calI \equiv \lb c_L^\pd,a,c_R^\pd,b,c_L^\dagger,a^\dagger,c_R^\dagger,b^\dagger \rb}$ the \textit{initial basis}.
Since $\calH(0)$ is diagonal in the initial basis, $V_0$ is spanned by
\begin{equation}
\label{eq:basisI}
    V_0=\vspan_\bbC\left\lb \ket{G_{k_L k_R k_b}} \eval \ k_L,k_R,k_b \in \lb 0,1 \rb \right\rb,
\end{equation}
where ${\ket{G_{k_L k_R k_b}} \equiv (c_L^\dagger)^{k_L}(c_R^\dagger)^{k_R}(b^\dagger)^{k_b}\ket{\Omega_\calI}}$.
We now return to the basis $\calM$, which requires expressing the vacuum of basis $\calI$ in terms of the occupation-number states of $\calM$.
Applying the transformation~\eqref{eq:basis_conversion} to the constraints ${a\ket{\Omega_\calI}=0=b\ket{\Omega_\calI}}$ yields
\begin{equation}
    \begin{aligned}
        0 &=\frac{1}{2}\left( c_C^\pd + \ii c_B^\pd + c_C^\dagger + \ii c_B^\dagger \right) \ket{\Omega_\calI}\\
        0 &= \frac{1}{2}\left( -\ii c_C^\pd + c_B^\pd + \ii c_C^\dagger - c_B^\dagger \right) \ket{\Omega_\calI} ,
    \end{aligned}
\end{equation}
which is equivalent to
\begin{equation}
    \begin{aligned}
    0 &=\frac{1}{\sqrt{2}} \left( -\ii c_C^\pd + c_B^\pd \right) \ket{\Omega_\calI}\\ 0 &= \frac{1}{\sqrt{2}} \left( -\ii c_C^\dagger + c_B^\dagger \right) \ket{\Omega_\calI}.
    \end{aligned}
\end{equation}
The solution in basis $\calM$, up to a global phase, is then readily found to be
\begin{align}
    \ket{\Omega_\calI} &= \frac{1}{\sqrt2}(c_B^\dagger-\ii c_C^\dagger)\ket{\Omega_\calM}\notag \\
    &\equiv\frac{1}{\sqrt2}(\ket{0001} - \ii \ket{0100}) .
\end{align}
Expressing the operator $b^\dagger$ in basis $\calM$ via Eq.~\eqref{eq:basis_conversion} and inserting it into the definition of $\ket{G_{k_Lk_Rk_b}}$ yields the representation of the ground states in basis $\calM$,
\begin{eqnarray}
\label{eq:G_basis}\nonumber
    \ket{G_{k_L k_R k_b}} = &\frac{1}{2^{k_b}\sqrt2}(c_L^\dagger)^{k_L}(c_R^\dagger)^{k_R}(\ii c_C^\dagger-\ii c_C^\pd + c_B^\dagger- c_B^\pd)^{k_b}\\
    & \quad \times(c_B^\dagger-\ii c_C^\dagger)\ket{\Omega_\calM}.
\end{eqnarray}
To obtain the qubit representation given in Eq.~\eqref{eq:qubitG_basis}, one multiplies out the parentheses and commutes the operators into normal order.


\section{Analysis on the Gate Fidelity}\label{app:extema}

\setcounter{claim}{0} 
We introduce the following notation for equivalent operators: given two linear operators ${A,B\in\Hom(V,W)}$ between complex vector spaces $V$ and $W$, we write ${A\sim B}$ if ${A=B}$ modulo a global $\rmU(1)$ phase.
\begin{claim}
\label{claim:uniquesOfFidelity1}
    The minimum gate fidelity defined in Eq.~\eqref{eq:minimum_gate_fidelity} attains the value ${F^{\rm min}_{V_0}=1}$ if and only if ${U\eval_{V_0}\sim S\eval_{V_0}}$.
\end{claim}

\begin{proof}
Assume that ${F^{\rm min}_{V_0}=1}$.
As a product of unitaries, $S^\dagger U$ is unitary.
The magnitude of its diagonal entries is bounded by one in any orthonormal basis.
Hence,
\begin{equation}\label{eq:C1}
\begin{aligned}
    F^{\rm min}_{V_0}=1 \ &\Leftrightarrow \ \forall \ket{\psi}\in V_0: \abs{ \bra\psi S^\dagger U \ket{\psi}} = \abs{\bra{\psi}\ket{\psi}}\\
    &\Leftrightarrow \ S^\dagger U\eval_{V_0\rightarrow V_0}\sim\id_{V_0}^\pd.
\end{aligned}
\end{equation}
Expressing the Fock space as a direct sum ${\calF=V_0\oplus V_1}$, the operators $S$ and $U$ decompose into blocks,
\begin{align}
    S=\begin{pmatrix}
        S_{00} & 0 \\
        0 & S_{11}
    \end{pmatrix}
    && \text{and} &&
    U=\begin{pmatrix}
        U_{00} & U_{01} \\
        U_{10} & U_{11}
    \end{pmatrix}.
\end{align}
The off-diagonal blocks of $S$ vanish because ${[S, \calH(0)] = 0}$, which implies that $S$ does not alter the energy of a state.
Inserting the block structure yields ${S^\dagger U\eval_{V_0\rightarrow V_0} = S_{00}^\dagger U_{00}^\pd}$ and therefore ${S_{00}^\dagger U_{00}^\pd \sim \id_{V_0}^\pd}$, which is equivalent to ${U_{00} \sim S_{00}}$.
Since ${S_{00} = S\eval_{V_0}}$ is unitary, $U_{00}$ must also be unitary, and consequently the off-diagonal blocks $U_{01}$ and $U_{10}$ vanish.
This gives ${U\eval_{V_0} = U_{00}}$ and hence ${U\eval_{V_0} \sim S\eval_{V_0}}$.
The converse direction follows analogously.
\end{proof}

\begin{claim}
\label{claim:fidelityEvaluation}
    $F^{\mathrm{min}}_{V_0}$ can be evaluated by scanning the gate fidelities over superpositions of the subspaces $V_0^+$ and $V_0^-$ according to Eq.~\eqref{eq:minimum_evaluation}.
\end{claim}

\begin{proof}
Consider that ${\calB_0=\{\gamma_L^\pd,\gamma_C^\pd,\gamma_R^\pd,\gamma_B^\pd\}}$ and ${\calB_1=\{\gamma_L',\gamma_C',\gamma_R',\gamma_B'\}}$ generate separate Fock spaces $\calF_0$ and $\calF_1$ with ${\dim(\calF_0)=\dim(\calF_1)=4}$, such that ${\calF=\calF_0\otimes\calF_1}$. 
The operators $S$ and $U$ are fully defined in terms of the basis $\calB_0$ and act trivially on $\calF_1$. 
The space $\calF_0$ is spanned by the occupation number states of the fermions $a$ and $d$. 
Projecting onto the ground state manifold imposes that fermion $a$ remains unoccupied. 
Consequently, the only remaining degree of freedom is the occupation number of fermion $d$.
Both $S$ and $U$ preserve the fermionic occupation number parity within $\calF_0$. 
Because $S_{00}$ and $U_{00}$ maintain the unoccupied state of fermion $a$, they cannot alter the occupation number of fermion $d$ and are thus diagonal under the decomposition of $V_0$ into parity sectors ${V_0 = V_0^- \oplus V_0^+}$. 
Let us denote ${S_{00}^\dagger U_{00}^\pd= \lambda^-\id_{V_0^-} + \lambda^+\id_{V_0^+}}$ with ${\lambda^\pm\in\bbC}$ and choose normalized states $\ket{\psi^-}\in V^-_0$ and $\ket{\psi^+}\in V^+_0$.
Then any normalized superposition ${\ket{\psi}=x\ket{\psi^-}+y\ket{\psi^+}}$ with ${\abs{x}^2=1-\abs{y}^2}$ has gate fidelity ${\abs{\bra{\psi}S^\dagger U\ket{\psi}}^2=\abs{\lambda^-\abs{x}^2+\lambda^+\abs{y}^2}^2}$.
It follows that a one-dimensional parameterization such as ${x=\sin(\theta)}$, ${y=\cos(\theta)}$ with ${\theta\in[0,\pi/2]}$ covers all possible gate fidelities.
\end{proof}


\section{Comparison of ZNE and icZNE}\label{app:mitigation}

Digital ZNE manually boosts the circuit noise by applying logically redundant gates, usually by physically inverting and reapplying every two-qubit gate, since their error rates on present superconducting devices are typically at least an order of magnitude larger than those of single-qubit gates~\cite{Temme_2017, Tiron_2020}. 
Repeating this procedure amplifies the base noise level ${\lambda = 1}$ associated with the circuit in increments, such that ${\lambda\in 2\bbN+1}$.
Subsequently, a fitting function is applied to the observable, $O(\lambda)$, and extrapolated to $\lambda = 0$. 

icZNE allows a finer-grained fit by removing the digital (integer) nature of the error estimate. 
At each $\lambda$ level, one executes the application circuit and a secondary benchmark circuit, which appends the inverse of the application circuit and whose outcome should be the original input state. 
Thus, under some simple approximations, the total noise strength $\epsilon$ for $q$ qubits can be estimated as 
\begin{equation}
    \epsilon =\begin{cases}
        \frac{1-\sqrt{P_0-\frac{1-P_0}{2^q}}}{1+\frac{1}{2^q}}\  &P_0> \frac{1}{2^q}\\
        \qquad\frac{1-P_0}{1+P_0}\ &P_0\leq \frac{1}{2^q}
    \end{cases}
\end{equation}
for the measured probability $P_0$ of returning to the input state \cite{koenig_2024}. 
By calculating this finer-grained measure of the noise level in the application circuit for each PT instantiation, one in principle obtains a better fit of $O(\epsilon)$.  

\begin{suppfigure}
    \Centering    
    \includegraphics[width=\linewidth]{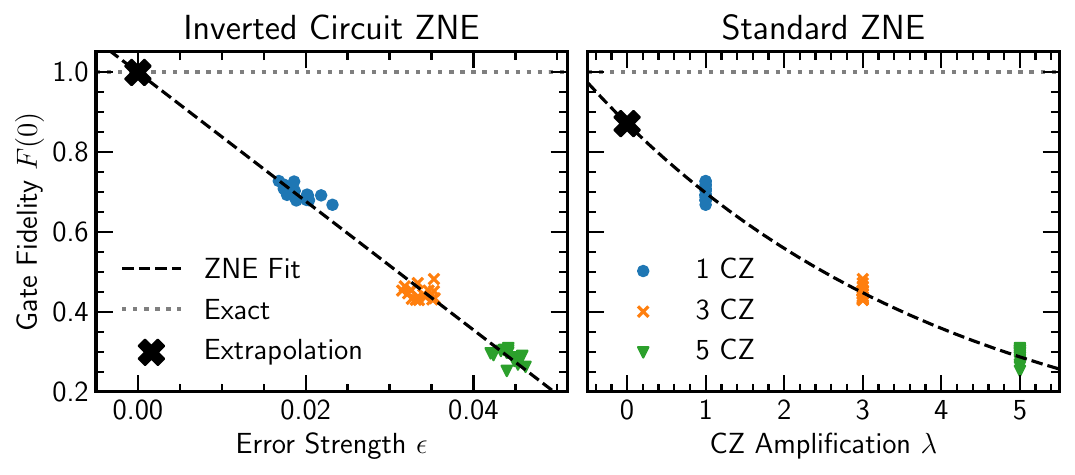}
    \caption{\justifying \textbf{Comparison of ZNE methods.} 
    We show the evaluation of two methods: inverted-circuit ZNE (left) and standard ZNE (right). 
    Data are taken from the experiments at ${\phi=0}$ in Fig.~\ref{fig:F_scan_4q}. 
    Each data point corresponds to a different Pauli-twirled instantiation of the circuit. See text for a detailed discussion.}
    \label{fig:ZNE}
\end{suppfigure}

The ZNE data underlying the extrapolation to the $\ket{\phi=0}$ data point in Fig.~\ref{fig:F_scan_4q} are shown in Supplementary Fig.~\ref{fig:ZNE}. 
On the left, we see a linear fit to the icZNE data and its extrapolated ${\epsilon=0}$ value of ${0.998\pm 0.011}$. 
By comparison, the exponential fit of standard digital ZNE on the right yields a value of ${0.8702\pm 0.0015}$. 
This shows that, at these extremely high noise levels, where the ${\lambda=3,5}$ values have very poor fidelity, icZNE provides a better noise-free estimate. 
As with much else in NISQ applications, however, the efficacy of this method depends strongly on the hardware calibration, as Supplementary Sec.~\ref{app:threequbitsim} shows.


\section{Three-Qubit Simulation}\label{app:threequbitsim}

In this section, we show how the same simulation can be performed on a reduced space of three qubits.
We consider bit string states in basis $\calI$, introduced in Supplementary Sec.~\ref{app:qubitGS}.
Since fermion $b$ commutes with the Hamiltonian at all times, it can be dropped from the simulation. 
We therefore work with only three complex fermions ${\calI' = \lb c_L^\pd,a,c_R^\pd,c_L^\dagger,a^\dagger,c_R^\dagger \rb}$.
We choose a Jordan-Wigner map
\begin{equation}
    \begin{aligned}
    \begin{matrix}
        \gamma_{L}^\pd \mapsto X_1\\
        \gamma_{L}' \mapsto Y_1
    \end{matrix}
    && &&
    \begin{matrix}
        \gamma_{C}^\pd \mapsto Z_1X_2\\
        \gamma_{B}^\pd \mapsto Z_1Y_2
    \end{matrix}
    && &&
    \begin{matrix}
        \gamma_{R}^\pd \mapsto Z_1Z_2X_3\\
        \gamma_{R}' \mapsto Z_1Z_2Y_3
    \end{matrix}
    \end{aligned}
\end{equation}
so that its bit string basis reflects the occupation number basis in $\calI'$.
The Hamiltonian and braid gate take the following form:
\begin{equation}\label{eq:3q-operators}
    \begin{aligned}
        &\calH(t) \mapsto \varepsilon_R^\pd(t) Y_2X_3 + \varepsilon_L^\pd(t) Y_1X_2 - \varepsilon_B^\pd(t) Z_2 \\
        &S \mapsto \exp( \ii\frac{\pi}{4}Y_1Z_2X_3 )
    \end{aligned}
\end{equation}
Note that the three-qubit rotation in Eq.~\eqref{eq:trotter_evolution} will be replaced by a single-qubit rotation, which saves CNOT gates in the circuit decomposition of the Trotterized time evolution $U_{\tau,N}$.
The degrees of freedom in the ground state space are halved, such that ${\dim(V_0)=4}$, and we generate this space from the vacuum by
\begin{equation}
    V_0=\vspan_\bbC \left\lb \ket{G_{k_L k_R}} \eval \ k_L,k_R \in \lb 0,1 \rb \right\rb ,
\end{equation}
with ${\ket{G_{k_L k_R}} \equiv (c_L^\dagger)^{k_L}(c_R^\dagger)^{k_R}\ket{\Omega_{\calI'}}}$.
Since the new Jordan-Wigner map represents the occupation number basis of $\calI'$ in qubits, the ground state basis takes the simple form of bit string states
\begin{equation}
    \ket{G_{k_L k_R}}=\ket{k_L0k_R}
\end{equation}
such that the initialization gate $U_G$ simplifies to the identity.
\begin{suppfigure}[t!]
    \Centering
    \includegraphics[width=0.7\linewidth]{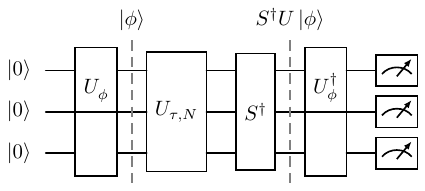}
    \caption{\justifying 
    \textbf{Circuit scheme of the three-qubit experiments.} Similar to Fig.~\ref{fig:experiment_circ}, we prepare state $\ket{\phi}$, apply the Trotterized time evolution $U_{\tau,N}^\pd$ and the inverse braid gate $S^\dagger$, and add inverse state preparation and readout. Circuit $U_G^\pd$ is not needed here because the bit strings represent occupation numbers in basis $\calI'$.}
    \label{fig:3q-experiment_circ}
\end{suppfigure}
To find the minimum gate fidelity for a three-qubit simulation, we must determine the subspaces $V_0^+$ and $V_0^-$ in this representation.
The basis states Eq.~\eqref{eq:extremum_basis} are already in a form where the occupation of fermion $b$ can simply be removed by choosing
\begin{equation}
\begin{aligned}
    &\ket{\psi^\pm_1} = \frac{1}{\sqrt{2}} \left( \ket{G_{00}} \pm \ii\ket{G_{11}} \right),\\
    &\ket{\psi^\pm_2} = \frac{1}{\sqrt{2}} \left( \ket{G_{01}} \pm \ii\ket{G_{10}} \right).
\end{aligned}
\end{equation}
We aim to measure the gate fidelity ${F(\phi)=\abs{\bra{\phi}S^\dagger U\ket{\phi}}^2}$ for the state $\ket{\phi}$ defined in Eq.~\eqref{eq:state_scan}. 
The corresponding circuits are shown in Supplementary Fig.~\ref{fig:3q-experiment_circ}.
We transpile our circuits to qubit numbers \texttt{q123}, \texttt{q124}, \texttt{q125} on the \texttt{ibm\_fez} processor.
The relevant calibration data at the time of the experiment are listed in Supplementary Table~\ref{tab:calibration-3q}.
After transpiling at optimization level 3, the circuits comprise 29-31 $CZ$ gates and 148-171 single-qubit gates, with a combined circuit depth of 112-125.
These circuits are much shorter than those used in Sec.~\ref{subsec:experiment}.
Applying inverted-circuit ZNE again yields extrapolated gate fidelities that agree with the theoretical prediction for most angles, as shown in Supplementary Fig.~\ref{fig:3q-ZNE}.
Supplementary Fig.~\ref{fig:3q-scan} shows the results of all experiments obtained with the icZNE method.
Six out of eight extrapolations hit the theory within the $1\sigma$ deviation.
The extrapolated gate fidelity reaches an average of ${0.989\pm 0.007}$, deviating from the theoretical value by $1\%$.

Shorter circuits are expected to lead to less noise and, hence, better experimental results.
This is the case for our raw data without post-processing:
Comparing the ZNE plots in Supplementary Fig.~\ref{fig:3q-ZNE} and Supplementary Fig.~\ref{fig:ZNE}, the measured gate fidelities for the blue, orange, and green data points are larger for the three-qubit experiment.
However, they also display a larger fluctuation, leading to greater uncertainty in the icZNE fit.
Furthermore, the fluctuation between the executions of different angle circuits results in outliers that push the weighted average of gate fidelities below the result of our four-qubit experiments. Thus, for this experiment, the device properties at the time of circuit execution lead to a less accurate extrapolation.

\begin{supptable*}[t]
    \centering
\begin{subtable}{0.19\linewidth}
    \centering
    \subcaption{}
    \begin{tabular}{ccc} \hline
        qubit & $T1\ [\mu s]$ & $T2\ [\mu s]$ \\ \hline
        \texttt{q123} & 187.0 & 163.6 \\
        \texttt{q124} & 119.1 & 133.5 \\
        \texttt{q125} & 181.6 & 64.8 \\ \hline
    \end{tabular}
\end{subtable}
\begin{subtable}{0.24\linewidth}
    \centering
    \subcaption{}
    \begin{tabular}{cc} \hline
        qubit & $X\text{-}/\sqrt{X}$-error $[\times10^{-4}]$\\ \hline
        \texttt{q123} & 2.3 \\
        \texttt{q124} & 3.1 \\
        \texttt{q125} & 2.6 \\ \hline
    \end{tabular}
\end{subtable}
\begin{subtable}{0.25\linewidth}
    \centering
    \subcaption{}
    \begin{tabular}{cc} \hline
        qubit pair & $CZ$-error $[\times10^{-4}]$ \\ \hline
        (\texttt{q123},\texttt{q124}) & 19.4 \\
        (\texttt{q124},\texttt{q125}) & 17.9 \\
         & \\ \hline
    \end{tabular}
\end{subtable}
\begin{subtable}{0.24\linewidth}
    \centering
    \subcaption{}
    \begin{tabular}{cc} \hline
        qubit & readout error $[\times10^{-4}]$ \\ \hline
        \texttt{q123} & 118.4 \\
        \texttt{q124} & 59.8 \\
        \texttt{q125} & 107.4 \\ \hline
    \end{tabular}
\end{subtable}
    \caption{\justifying \textbf{Calibration data of \texttt{q123}, \texttt{q124}, \texttt{q125} at the time of the three-qubit experiment.} \textbf{a}, Relaxation time $T1$ and coherence time $T2$. \textbf{b}, Calibration of single-qubit gates. The single-qubit gates $X,\sqrt{X}$ are performed in $24~\mathrm{ns}$. \textbf{c}, Calibration data of two-qubit gates. All two-qubit gates are performed in $68~\mathrm{ns}$. \textbf{d}, Readout errors. Readout of a qubit takes $1560~\mathrm{ns}$.}
    \label{tab:calibration-3q}
\end{supptable*}

\begin{suppfigure*}[t]
    \Centering
    \begin{subfigure}[b]{0.35\linewidth}
        \caption{}
        \includegraphics[width=\linewidth]{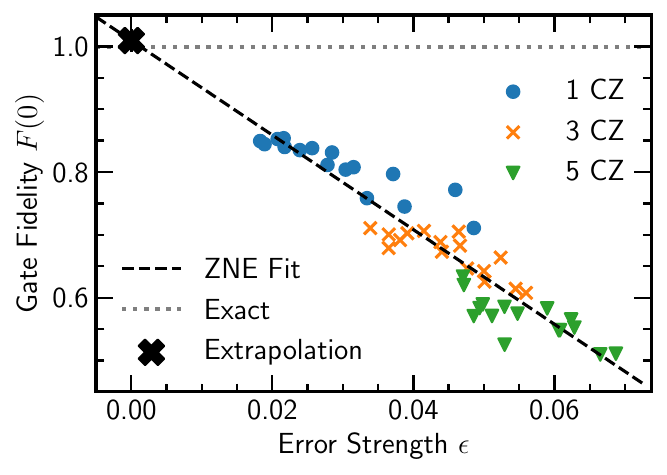}
        \label{fig:3q-ZNE}
    \end{subfigure}\hspace{0.5cm}
    \begin{subfigure}[b]{0.5\linewidth}
        \caption{}
        \includegraphics[width=\linewidth]{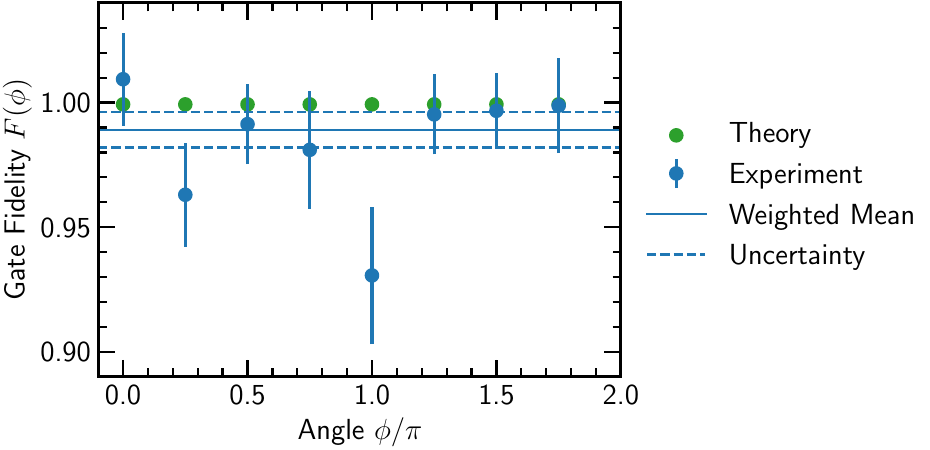}
        \label{fig:3q-scan}
    \end{subfigure}
    \caption{\justifying 
    \textbf{Results of the experiments on three qubits of \texttt{ibm\_fez}}. 
    \textbf{a}, Example icZNE for an experiment on state $\ket{\phi=0}$. 
    Measurements align to the linear fit but show larger fluctuations than in the four-qubit experiment. 
    \textbf{b}, Scan of the gate fidelity on state $\ket{\phi}$. Each data point corresponds to an icZNE extrapolation of measured fidelities and error strengths. 
    Error bars indicate the $1\sigma$ level of uncertainty from the fit. 
    The weighted mean of extrapolations lies at ${0.989\pm 0.007}$.
    \label{fig:3q-experiment}
    } 
\end{suppfigure*}


\section{Majorana–Transmon Architecture}\label{app:top-transmon_details}

In this section, we discuss technical aspects and parameter estimates for the top-transmon proposal shown in Fig.~\ref{fig:top_transmon_design}. These include the parameters of the topological nanowires and of the interconnects in the form of `whiskers', as well as the calibration of the individual flux pulses that serve as the building blocks of the non-adiabatic braiding protocol.

\subsubsection{Topological nanowires}

We propose that proximitized InAs nanowires can be grown on semi-insulating InP wafers as gated superconductor-semiconductor heterostructures, following the technology developed in refs.~\citenum{microsoft_2025, MicrosoftQuantum:2025}. 
Once the nanowires and the surrounding gates are formed, the entire InAs/InAlAs heterostructure outside the Majorana region can be removed by etching, leaving the InP wafer exposed for further NbTiN processing. 
We envision that NbTiN superconducting films, which can withstand parallel magnetic fields of up to a few tesla~\cite{Kroll:2019,Kringhoj:2021}, will replace conventional Al films in the transmon circuitry.

For our proposal, it is important that the two MZMs formed at the ends of each nanowire have minimal hybridization, given by $\delta_M = \Delta_T e^{-L/\xi}$,
where $\Delta_T$ is a topological gap and $\xi$ is a coherence length.
We require $\delta_M \ll \Delta_k$, with $\Delta_k$ being the energy scale of the effective low-energy Hamiltonian~\eqref{eq:H_B_MZMs}.
For the device parameters summarized in the caption of Fig.~\ref{fig:top_transmon_design}, one finds ${\Delta_k/h = 14~{\rm MHz}}$. 
Taking typical Majorana-wire parameters from the experiment~\cite{MicrosoftQuantum:2025}, namely ${\Delta_T \simeq 60~{\rm \mu eV}}$ and $\xi \simeq 1~{\rm \mu m}$, and choosing a wire length of $L \simeq 10~{\rm \mu m}$, one obtains a hybridization energy of ${\delta_M/h \simeq 0.66~{\rm MHz}}$, which comfortably satisfies this constraint. 

Another aspect concerns the choice of the width and thickness of the nanowires. In our tentative layout, each horizontal topological nanowire is joined to a much wider interconnect by a vertical extension (see Fig.~\hyperref[fig:top_transmon_design]{5a}), which by design is narrower than the nanowire itself. 
Also, plunger gates ${\rm WP}_i$ are to be used to deplete the 2DEG formed in the InAs/InAlAs heterostructure and to tune the proximitized nanowires into the single-channel regime. Since the extension is narrower, the same gate voltage should fully deplete the 2DEG beneath the extension, and the one-dimensional nature of the transport channel will not be compromised.

\subsubsection{Interconnects}

The role of the five superconducting `whiskers' (or interconnects), which could be made of NbTiN, is to synchronize the phases $\theta_k$ of the topological nanowires with those of the corresponding transmons.
Below, we estimate the interconnect inductances $L_W$ and show that $L_W \ll L_J$, where $L_J$ is a typical inductance of a transmon Josephson junction (JJ). 
This condition guarantees that the phase drops occur primarily across the JJs, while each nanowire can be regarded as an extension of the corresponding transmon superconducting island and shares its phase.

The inductance $L_W$ has both kinetic and geometric contributions, $L_W = L_k + L_g$. 
For a wire of length $l$ and width $w$, the kinetic inductance, expressed in units of length, is given by $L_k = L_\square\, (l/w)$, where $L_\square$ denotes the inductance per square. 
If $\lambda_L$ is the bulk London penetration depth and $t \ll \lambda_L$ is the wire thickness, then $L_\square = 4\pi\lambda_L^2/t$.
The geometric contribution, estimated with logarithmic accuracy, is $L_g \simeq 2l \ln(2l/w)$.
For comparison, the JJ inductance is given by the simple relation $L_J = (\Phi_Q/2\pi)^2/E_J$, where $\Phi_Q = hc/2e$ is the superconducting flux quantum.

A typical value of the London penetration depth for disordered NbTiN films is $\lambda_L \simeq 400~{\rm nm}$, which for a whisker of thickness $t=100~{\rm nm}$ gives $L_\square \simeq 20~{\rm \mu m}$. 
Taking the remaining interconnect dimensions to be ${l=1~{\rm mm}}$ and ${w=5~{\rm \mu m}}$, we estimate the kinetic and geometric inductances as $L_k \simeq 0.4~{\rm cm}$ and $L_g \simeq  1.2~{\rm cm}$, respectively.
For our choice of the Josephson energy, $E_J/h \simeq 10~{\rm GHz}$, the JJ inductance is $L_J \simeq 16.4~{\rm cm}$, and hence the condition $L_W \ll L_J$ is satisfied.

\subsubsection{Calibration of flux pulses}

Calibrating the flux-pulse shapes that are characterized by the desired sequence of phases required for the gate-based Majorana braiding protocol (see Fig.~\hyperref[fig:top_transmon_design]{5d} and Extended Data Fig.~\ref{fig:pulses}) should follow the methods of optimal control theory, which are widely used to optimize conventional single- and two-qubit gates in transmon architectures. 
Below, we focus on the aspects specific to our chip design. 

As an example, consider how the flux dependence of the matrix element $\Delta_1(\Phi_1)$ can be determined, where $\Phi_1$ is the flux applied to the first transmon. 
To this end, one performs dispersive readout of the parity operators ${\calP_{AB} = -\ii \gamma_A \gamma_B}$ and ${\calP_{CE} = -\ii \gamma_C \gamma_E}$, as described in the~\hyperref[sec:methods]{Methods}. 
In terms of the two complex fermions $c_1 = \frac{1}{2} (\gamma_A + \ii \gamma_B)$ and $c_3 = \frac 12 (\gamma_C + \ii \gamma_E)$, these parity measurements initialize the system in one of the four Fock states $\ket{n_1 n_3} = (c_1^\dagger)^{n_1} (c_3^\dagger)^{n_3} \ket{0 0}$.
A subsequent flux pulse $\Phi_1(t)$ applied to the first transmon generates the fermionic two-particle gate, which in the basis $\{\ket{00}, \ket{01}, \ket{10}, \ket{11}\}$ reads
\begin{equation}
     U_{BE} \equiv  
    e^{-\phi\gamma_B\gamma_E} = 
    \begin{pmatrix}
    \cos\phi & 0 & 0 & -\sin\phi \\
    0 & \cos\phi & \sin\phi & 0 \\
    0 & -\sin\phi & \cos\phi & 0 \\
    \sin\phi & 0 & 0 & \cos\phi
    \end{pmatrix}, \nonumber
\end{equation}
with the phase $\phi = \int_{t_i}^{t_f}\dd t\ \Delta_1\left(\Phi_1(t)\right)/\hbar $.

The matrix structure of $U_{BE}$ implies that a subsequent readout of the parities $\calP_{AB}$ and $\calP_{CE}$ returns their initial values with probability $p_{++} = \cos^2 \phi$, while both parities are flipped with probability $p_{--} = \sin^2 \phi$.
Our braiding protocol requires the specific quantized phases ${\phi_f = f \times \pi/2}$, where the factor $f$ takes the values $1/4$, $3/4$, or $1$. 
Following the methods of optimal control, one can optimize a flux pulse with respect to its strength and duration to find a pulse shape $\Phi_1(t)$ that generates the fast gate $ U_{BE}$ with the desired phase~$\phi_f$.

Finally, with minor modifications, the same procedure can be used to calibrate the gates $ U_{EF}$ and $ U_{EC}$, which are controlled by the fluxes $\Phi_2$ and $\Phi_3$, respectively.



\begin{thebibliography}{64}


\bibitem [{\citenamefont {Nayak}\ \emph {et~al.}(2008)\citenamefont {Nayak}, \citenamefont {Simon}, \citenamefont {Stern}, \citenamefont {Freedman},\ and\ \citenamefont {Das~Sarma}}]{nayak_2008}%
  \BibitemOpen
  \bibfield  {author} {\bibinfo {author} {\bibfnamefont {C.}~\bibnamefont {Nayak}}, \bibinfo {author} {\bibfnamefont {S.~H.}\ \bibnamefont {Simon}}, \bibinfo {author} {\bibfnamefont {A.}~\bibnamefont {Stern}}, \bibinfo {author} {\bibfnamefont {M.}~\bibnamefont {Freedman}},\ and\ \bibinfo {author} {\bibfnamefont {S.}~\bibnamefont {Das~Sarma}},\ }\bibfield  {title} {\bibinfo {title} {{Non-Abelian} anyons and topological quantum computation},\ }\href {https://doi.org/10.1103/RevModPhys.80.1083} {\bibfield  {journal} {\bibinfo  {journal} {Reviews of Modern Physics}\ }\textbf {\bibinfo {volume} {80}},\ \bibinfo {pages} {1083} (\bibinfo {year} {2008})}\BibitemShut {NoStop}%
\bibitem [{\citenamefont {Stern}\ and\ \citenamefont {Lindner}(2013)}]{stern_2013}%
  \BibitemOpen
  \bibfield  {author} {\bibinfo {author} {\bibfnamefont {A.}~\bibnamefont {Stern}}\ and\ \bibinfo {author} {\bibfnamefont {N.~H.}\ \bibnamefont {Lindner}},\ }\bibfield  {title} {\bibinfo {title} {Topological quantum computation — {From} basic concepts to first experiments},\ }\href {https://doi.org/10.1126/science.1231473} {\bibfield  {journal} {\bibinfo  {journal} {Science}\ }\textbf {\bibinfo {volume} {339}},\ \bibinfo {pages} {1179} (\bibinfo {year} {2013})}\BibitemShut {NoStop}%
\bibitem [{\citenamefont {Kitaev}(2003)}]{kitaev_2003}%
  \BibitemOpen
  \bibfield  {author} {\bibinfo {author} {\bibfnamefont {A.~Y.}\ \bibnamefont {Kitaev}},\ }\bibfield  {title} {\bibinfo {title} {Fault-tolerant quantum computation by anyons},\ }\href {https://doi.org/10.1016/S0003-4916(02)00018-0} {\bibfield  {journal} {\bibinfo  {journal} {Annals of Physics}\ }\textbf {\bibinfo {volume} {303}},\ \bibinfo {pages} {2} (\bibinfo {year} {2003})}\BibitemShut {NoStop}%
\bibitem [{\citenamefont {Simon}(2023)}]{simon_2023}%
  \BibitemOpen
  \bibfield  {author} {\bibinfo {author} {\bibfnamefont {S.~H.}\ \bibnamefont {Simon}},\ }\href {https://doi.org/10.1093/oso/9780198886723.001.0001} {\emph {\bibinfo {title} {Topological Quantum}}},\ \bibinfo {edition} {1st}\ ed.\ (\bibinfo  {publisher} {Oxford University Press},\ \bibinfo {address} {Oxford},\ \bibinfo {year} {2023})\BibitemShut {NoStop}%
\bibitem [{\citenamefont {Das~Sarma}\ \emph {et~al.}(2015)\citenamefont {Das~Sarma}, \citenamefont {Freedman},\ and\ \citenamefont {Nayak}}]{sarma_2015}%
  \BibitemOpen
  \bibfield  {author} {\bibinfo {author} {\bibfnamefont {S.}~\bibnamefont {Das~Sarma}}, \bibinfo {author} {\bibfnamefont {M.}~\bibnamefont {Freedman}},\ and\ \bibinfo {author} {\bibfnamefont {C.}~\bibnamefont {Nayak}},\ }\bibfield  {title} {\bibinfo {title} {Majorana zero modes and topological quantum computation},\ }\href {https://doi.org/10.1038/npjqi.2015.1} {\bibfield  {journal} {\bibinfo  {journal} {npj Quantum Information}\ }\textbf {\bibinfo {volume} {1}},\ \bibinfo {pages} {1} (\bibinfo {year} {2015})}\BibitemShut {NoStop}%
\bibitem [{\citenamefont {Beenakker}(2020)}]{beenakker_2020}%
  \BibitemOpen
  \bibfield  {author} {\bibinfo {author} {\bibfnamefont {C.}~\bibnamefont {Beenakker}},\ }\bibfield  {title} {\bibinfo {title} {Search for non-{Abelian} {Majorana} braiding statistics in superconductors},\ }\href {https://doi.org/10.21468/SciPostPhysLectNotes.15} {\bibfield  {journal} {\bibinfo  {journal} {{SciPost Physics Lecture Notes}}\ ,\ \bibinfo {pages} {15}} (\bibinfo {year} {2020})}\BibitemShut {NoStop}%
\bibitem [{\citenamefont {Kitaev}(2001)}]{kitaev_2001}%
  \BibitemOpen
  \bibfield  {author} {\bibinfo {author} {\bibfnamefont {A.~Y.}\ \bibnamefont {Kitaev}},\ }\bibfield  {title} {\bibinfo {title} {Unpaired {Majorana} fermions in quantum wires},\ }\href {https://doi.org/10.1070/1063-7869/44/10S/S29} {\bibfield  {journal} {\bibinfo  {journal} {Physics-Uspekhi}\ }\textbf {\bibinfo {volume} {44}},\ \bibinfo {pages} {131} (\bibinfo {year} {2001})}\BibitemShut {NoStop}%
\bibitem [{\citenamefont {Lutchyn}\ \emph {et~al.}(2010)\citenamefont {Lutchyn}, \citenamefont {Sau},\ and\ \citenamefont {Das~Sarma}}]{lutchyn_2010}%
  \BibitemOpen
  \bibfield  {author} {\bibinfo {author} {\bibfnamefont {R.~M.}\ \bibnamefont {Lutchyn}}, \bibinfo {author} {\bibfnamefont {J.~D.}\ \bibnamefont {Sau}},\ and\ \bibinfo {author} {\bibfnamefont {S.}~\bibnamefont {Das~Sarma}},\ }\bibfield  {title} {\bibinfo {title} {Majorana fermions and a topological phase transition in semiconductor-superconductor heterostructures},\ }\href {https://doi.org/10.1103/PhysRevLett.105.077001} {\bibfield  {journal} {\bibinfo  {journal} {Physical Review Letters}\ }\textbf {\bibinfo {volume} {105}},\ \bibinfo {pages} {077001} (\bibinfo {year} {2010})}\BibitemShut {NoStop}%
\bibitem [{\citenamefont {Oreg}\ \emph {et~al.}(2010)\citenamefont {Oreg}, \citenamefont {Refael},\ and\ \citenamefont {von Oppen}}]{oreg_2010}%
  \BibitemOpen
  \bibfield  {author} {\bibinfo {author} {\bibfnamefont {Y.}~\bibnamefont {Oreg}}, \bibinfo {author} {\bibfnamefont {G.}~\bibnamefont {Refael}},\ and\ \bibinfo {author} {\bibfnamefont {F.}~\bibnamefont {von Oppen}},\ }\bibfield  {title} {\bibinfo {title} {Helical liquids and {Majorana} bound states in quantum wires},\ }\href {https://doi.org/10.1103/PhysRevLett.105.177002} {\bibfield  {journal} {\bibinfo  {journal} {Physical Review Letters}\ }\textbf {\bibinfo {volume} {105}},\ \bibinfo {pages} {177002} (\bibinfo {year} {2010})}\BibitemShut {NoStop}%
\bibitem [{\citenamefont {Ivanov}(2001)}]{ivanov_2001}%
  \BibitemOpen
  \bibfield  {author} {\bibinfo {author} {\bibfnamefont {D.~A.}\ \bibnamefont {Ivanov}},\ }\bibfield  {title} {\bibinfo {title} {Non-{Abelian} statistics of half-quantum vortices in p-wave superconductors},\ }\href {https://doi.org/10.1103/PhysRevLett.86.268} {\bibfield  {journal} {\bibinfo  {journal} {Physical Review Letters}\ }\textbf {\bibinfo {volume} {86}},\ \bibinfo {pages} {268} (\bibinfo {year} {2001})}\BibitemShut {NoStop}%
\bibitem [{\citenamefont {Fu}\ and\ \citenamefont {Kane}(2008)}]{fu_kane_2008}%
  \BibitemOpen
  \bibfield  {author} {\bibinfo {author} {\bibfnamefont {L.}~\bibnamefont {Fu}}\ and\ \bibinfo {author} {\bibfnamefont {C.~L.}\ \bibnamefont {Kane}},\ }\bibfield  {title} {\bibinfo {title} {Superconducting proximity effect and {Majorana} fermions at the surface of a topological insulator},\ }\href {https://doi.org/10.1103/PhysRevLett.100.096407} {\bibfield  {journal} {\bibinfo  {journal} {Physical Review Letters}\ }\textbf {\bibinfo {volume} {100}},\ \bibinfo {pages} {096407} (\bibinfo {year} {2008})}\BibitemShut {NoStop}%
\bibitem [{\citenamefont {Fu}\ and\ \citenamefont {Kane}(2009)}]{fu_kane_2009}%
  \BibitemOpen
  \bibfield  {author} {\bibinfo {author} {\bibfnamefont {L.}~\bibnamefont {Fu}}\ and\ \bibinfo {author} {\bibfnamefont {C.~L.}\ \bibnamefont {Kane}},\ }\bibfield  {title} {\bibinfo {title} {Probing neutral {Majorana} fermion edge modes with charge transport},\ }\href {https://doi.org/10.1103/PhysRevLett.102.216403} {\bibfield  {journal} {\bibinfo  {journal} {Physical Review Letters}\ }\textbf {\bibinfo {volume} {102}},\ \bibinfo {pages} {216403} (\bibinfo {year} {2009})}\BibitemShut {NoStop}%
\bibitem [{\citenamefont {Hyart}\ \emph {et~al.}(2013)\citenamefont {Hyart}, \citenamefont {van Heck}, \citenamefont {Fulga}, \citenamefont {Burrello}, \citenamefont {Akhmerov},\ and\ \citenamefont {Beenakker}}]{hyart_2013}%
  \BibitemOpen
  \bibfield  {author} {\bibinfo {author} {\bibfnamefont {T.}~\bibnamefont {Hyart}}, \bibinfo {author} {\bibfnamefont {B.}~\bibnamefont {van Heck}}, \bibinfo {author} {\bibfnamefont {I.~C.}\ \bibnamefont {Fulga}}, \bibinfo {author} {\bibfnamefont {M.}~\bibnamefont {Burrello}}, \bibinfo {author} {\bibfnamefont {A.~R.}\ \bibnamefont {Akhmerov}},\ and\ \bibinfo {author} {\bibfnamefont {C.~W.~J.}\ \bibnamefont {Beenakker}},\ }\bibfield  {title} {\bibinfo {title} {Flux-controlled quantum computation with {Majorana} fermions},\ }\href {https://doi.org/10.1103/PhysRevB.88.035121} {\bibfield  {journal} {\bibinfo  {journal} {Physical Review B}\ }\textbf {\bibinfo {volume} {88}},\ \bibinfo {pages} {035121} (\bibinfo {year} {2013})}\BibitemShut {NoStop}%
\bibitem [{\citenamefont {Karzig}\ \emph {et~al.}(2017)\citenamefont {Karzig}, \citenamefont {Knapp}, \citenamefont {Lutchyn}, \citenamefont {Bonderson}, \citenamefont {Hastings}, \citenamefont {Nayak}, \citenamefont {Alicea}, \citenamefont {Flensberg}, \citenamefont {Plugge}, \citenamefont {Oreg}, \citenamefont {Marcus},\ and\ \citenamefont {Freedman}}]{karzig_2017}%
  \BibitemOpen
  \bibfield  {author} {\bibinfo {author} {\bibfnamefont {T.}~\bibnamefont {Karzig}}, \bibinfo {author} {\bibfnamefont {C.}~\bibnamefont {Knapp}}, \bibinfo {author} {\bibfnamefont {R.~M.}\ \bibnamefont {Lutchyn}}, \bibinfo {author} {\bibfnamefont {P.}~\bibnamefont {Bonderson}}, \bibinfo {author} {\bibfnamefont {M.~B.}\ \bibnamefont {Hastings}}, \bibinfo {author} {\bibfnamefont {C.}~\bibnamefont {Nayak}}, \bibinfo {author} {\bibfnamefont {J.}~\bibnamefont {Alicea}}, \bibinfo {author} {\bibfnamefont {K.}~\bibnamefont {Flensberg}}, \bibinfo {author} {\bibfnamefont {S.}~\bibnamefont {Plugge}}, \bibinfo {author} {\bibfnamefont {Y.}~\bibnamefont {Oreg}}, \bibinfo {author} {\bibfnamefont {C.~M.}\ \bibnamefont {Marcus}},\ and\ \bibinfo {author} {\bibfnamefont {M.~H.}\ \bibnamefont {Freedman}},\ }\bibfield  {title} {\bibinfo {title} {Scalable designs for quasiparticle-poisoning-protected topological quantum computation with {Majorana} zero modes},\ }\href {https://doi.org/10.1103/PhysRevB.95.235305} {\bibfield
  {journal} {\bibinfo  {journal} {Physical Review B}\ }\textbf {\bibinfo {volume} {95}},\ \bibinfo {pages} {235305} (\bibinfo {year} {2017})}\BibitemShut {NoStop}%
\bibitem [{\citenamefont {{Microsoft {Azure} {Quantum}}}(2025)}]{microsoft_2025}%
  \BibitemOpen
  \bibfield  {author} {\bibinfo {author} {\bibnamefont {{Microsoft {Azure} {Quantum}}}},\ }\bibfield  {title} {\bibinfo {title} {Interferometric single-shot parity measurement in {InAs}–{Al} hybrid devices},\ }\href {https://doi.org/10.1038/s41586-024-08445-2} {\bibfield  {journal} {\bibinfo  {journal} {Nature}\ }\textbf {\bibinfo {volume} {638}},\ \bibinfo {pages} {651} (\bibinfo {year} {2025})}\BibitemShut {NoStop}%
\bibitem [{\citenamefont {{Microsoft Azure Quantum}}(2025)}]{MicrosoftQuantum:2025}%
  \BibitemOpen
  \bibfield  {author} {\bibinfo {author} {\bibnamefont {{Microsoft Azure Quantum}}},\ } {} {\bibinfo {title} {{Distinct Lifetimes for $X$ and $Z$ Loop Measurements in a Majorana Tetron Device}}},\ \bibinfo {howpublished} {Preprint at \url{https://arxiv.org/abs/2507.08795}} (\bibinfo {year} {2025})\BibitemShut {NoStop}%
\bibitem [{\citenamefont {Bonderson}\ \emph {et~al.}(2008)\citenamefont {Bonderson}, \citenamefont {Freedman},\ and\ \citenamefont {Nayak}}]{bonderson_2008}%
  \BibitemOpen
  \bibfield  {author} {\bibinfo {author} {\bibfnamefont {P.}~\bibnamefont {Bonderson}}, \bibinfo {author} {\bibfnamefont {M.}~\bibnamefont {Freedman}},\ and\ \bibinfo {author} {\bibfnamefont {C.}~\bibnamefont {Nayak}},\ }\bibfield  {title} {\bibinfo {title} {Measurement-only topological quantum computation},\ }\href {https://doi.org/10.1103/PhysRevLett.101.010501} {\bibfield  {journal} {\bibinfo  {journal} {Physical Review Letters}\ }\textbf {\bibinfo {volume} {101}},\ \bibinfo {pages} {010501} (\bibinfo {year} {2008})}\BibitemShut {NoStop}%
\bibitem [{\citenamefont {Alicea}\ \emph {et~al.}(2011)\citenamefont {Alicea}, \citenamefont {Oreg}, \citenamefont {Refael}, \citenamefont {von Oppen},\ and\ \citenamefont {Fisher}}]{alicea_2011}%
  \BibitemOpen
  \bibfield  {author} {\bibinfo {author} {\bibfnamefont {J.}~\bibnamefont {Alicea}}, \bibinfo {author} {\bibfnamefont {Y.}~\bibnamefont {Oreg}}, \bibinfo {author} {\bibfnamefont {G.}~\bibnamefont {Refael}}, \bibinfo {author} {\bibfnamefont {F.}~\bibnamefont {von Oppen}},\ and\ \bibinfo {author} {\bibfnamefont {M.~P.~A.}\ \bibnamefont {Fisher}},\ }\bibfield  {title} {\bibinfo {title} {{Non-Abelian} statistics and topological quantum information processing in 1d wire networks},\ }\href {https://doi.org/10.1038/nphys1915} {\bibfield  {journal} {\bibinfo  {journal} {Nature Physics}\ }\textbf {\bibinfo {volume} {7}},\ \bibinfo {pages} {412} (\bibinfo {year} {2011})}\BibitemShut {NoStop}%
\bibitem [{\citenamefont {Sau}\ \emph {et~al.}(2011)\citenamefont {Sau}, \citenamefont {Clarke},\ and\ \citenamefont {Tewari}}]{sau_2011}%
  \BibitemOpen
  \bibfield  {author} {\bibinfo {author} {\bibfnamefont {J.~D.}\ \bibnamefont {Sau}}, \bibinfo {author} {\bibfnamefont {D.~J.}\ \bibnamefont {Clarke}},\ and\ \bibinfo {author} {\bibfnamefont {S.}~\bibnamefont {Tewari}},\ }\bibfield  {title} {\bibinfo {title} {Controlling non-{Abelian} statistics of {Majorana} fermions in semiconductor nanowires},\ }\href {https://doi.org/10.1103/PhysRevB.84.094505} {\bibfield  {journal} {\bibinfo  {journal} {Physical Review B}\ }\textbf {\bibinfo {volume} {84}},\ \bibinfo {pages} {094505} (\bibinfo {year} {2011})}\BibitemShut {NoStop}%
\bibitem [{\citenamefont {van Heck}\ \emph {et~al.}(2012)\citenamefont {van Heck}, \citenamefont {Akhmerov}, \citenamefont {Hassler}, \citenamefont {Burrello},\ and\ \citenamefont {Beenakker}}]{van_heck_2012}%
  \BibitemOpen
  \bibfield  {author} {\bibinfo {author} {\bibfnamefont {B.}~\bibnamefont {van Heck}}, \bibinfo {author} {\bibfnamefont {A.~R.}\ \bibnamefont {Akhmerov}}, \bibinfo {author} {\bibfnamefont {F.}~\bibnamefont {Hassler}}, \bibinfo {author} {\bibfnamefont {M.}~\bibnamefont {Burrello}},\ and\ \bibinfo {author} {\bibfnamefont {C.~W.~J.}\ \bibnamefont {Beenakker}},\ }\bibfield  {title} {\bibinfo {title} {Coulomb-assisted braiding of {Majorana} fermions in a {Josephson} junction array},\ }\href {https://doi.org/10.1088/1367-2630/14/3/035019} {\bibfield  {journal} {\bibinfo  {journal} {New Journal of Physics}\ }\textbf {\bibinfo {volume} {14}},\ \bibinfo {pages} {035019} (\bibinfo {year} {2012})}\BibitemShut {NoStop}%
\bibitem [{\citenamefont {Burrello}\ \emph {et~al.}(2013)\citenamefont {Burrello}, \citenamefont {van Heck},\ and\ \citenamefont {Akhmerov}}]{burrello_2013}%
  \BibitemOpen
  \bibfield  {author} {\bibinfo {author} {\bibfnamefont {M.}~\bibnamefont {Burrello}}, \bibinfo {author} {\bibfnamefont {B.}~\bibnamefont {van Heck}},\ and\ \bibinfo {author} {\bibfnamefont {A.~R.}\ \bibnamefont {Akhmerov}},\ }\bibfield  {title} {\bibinfo {title} {Braiding of non-{Abelian} anyons using pairwise interactions},\ }\href {https://doi.org/10.1103/PhysRevA.87.022343} {\bibfield  {journal} {\bibinfo  {journal} {Physical Review A}\ }\textbf {\bibinfo {volume} {87}},\ \bibinfo {pages} {022343} (\bibinfo {year} {2013})}\BibitemShut {NoStop}%
\bibitem [{\citenamefont {Backens}\ \emph {et~al.}(2017)\citenamefont {Backens}, \citenamefont {Shnirman}, \citenamefont {Makhlin}, \citenamefont {Gefen}, \citenamefont {Mooij},\ and\ \citenamefont {Schön}}]{backens_2017}%
  \BibitemOpen
  \bibfield  {author} {\bibinfo {author} {\bibfnamefont {S.}~\bibnamefont {Backens}}, \bibinfo {author} {\bibfnamefont {A.}~\bibnamefont {Shnirman}}, \bibinfo {author} {\bibfnamefont {Y.}~\bibnamefont {Makhlin}}, \bibinfo {author} {\bibfnamefont {Y.}~\bibnamefont {Gefen}}, \bibinfo {author} {\bibfnamefont {J.~E.}\ \bibnamefont {Mooij}},\ and\ \bibinfo {author} {\bibfnamefont {G.}~\bibnamefont {Schön}},\ }\bibfield  {title} {\bibinfo {title} {Emulating {Majorana} fermions and their braiding by {Ising} spin chains},\ }\href {https://doi.org/10.1103/PhysRevB.96.195402} {\bibfield  {journal} {\bibinfo  {journal} {Physical Review B}\ }\textbf {\bibinfo {volume} {96}},\ \bibinfo {pages} {195402} (\bibinfo {year} {2017})}\BibitemShut {NoStop}%
\bibitem [{\citenamefont {Stenger}\ \emph {et~al.}(2021)\citenamefont {Stenger}, \citenamefont {Bronn}, \citenamefont {Egger},\ and\ \citenamefont {Pekker}}]{stenger_2021}%
  \BibitemOpen
  \bibfield  {author} {\bibinfo {author} {\bibfnamefont {J.~P.~T.}\ \bibnamefont {Stenger}}, \bibinfo {author} {\bibfnamefont {N.~T.}\ \bibnamefont {Bronn}}, \bibinfo {author} {\bibfnamefont {D.~J.}\ \bibnamefont {Egger}},\ and\ \bibinfo {author} {\bibfnamefont {D.}~\bibnamefont {Pekker}},\ }\bibfield  {title} {\bibinfo {title} {Simulating the dynamics of braiding of {Majorana} zero modes using an {IBM} quantum computer},\ }\href {https://doi.org/10.1103/PhysRevResearch.3.033171} {\bibfield  {journal} {\bibinfo  {journal} {Physical Review Research}\ }\textbf {\bibinfo {volume} {3}},\ \bibinfo {pages} {033171} (\bibinfo {year} {2021})}\BibitemShut {NoStop}%
\bibitem [{\citenamefont {Harle}\ \emph {et~al.}(2023)\citenamefont {Harle}, \citenamefont {Shtanko},\ and\ \citenamefont {Movassagh}}]{harle_2023}%
  \BibitemOpen
  \bibfield  {author} {\bibinfo {author} {\bibfnamefont {N.}~\bibnamefont {Harle}}, \bibinfo {author} {\bibfnamefont {O.}~\bibnamefont {Shtanko}},\ and\ \bibinfo {author} {\bibfnamefont {R.}~\bibnamefont {Movassagh}},\ }\bibfield  {title} {\bibinfo {title} {Observing and braiding topological {Majorana} modes on programmable quantum simulators},\ }\href {https://doi.org/10.1038/s41467-023-37725-0} {\bibfield  {journal} {\bibinfo  {journal} {Nature Communications}\ }\textbf {\bibinfo {volume} {14}},\ \bibinfo {pages} {2286} (\bibinfo {year} {2023})}\BibitemShut {NoStop}%
\bibitem [{\citenamefont {{Google {Quantum} {AI} and {Collaborators}}}(2023)}]{google_2023}%
  \BibitemOpen
  \bibfield  {author} {\bibinfo {author} {\bibnamefont {{Google {Quantum} {AI} and {Collaborators}}}},\ }\bibfield  {title} {\bibinfo {title} {{Non-Abelian} braiding of graph vertices in a superconducting processor},\ }\href {https://doi.org/10.1038/s41586-023-05954-4} {\bibfield  {journal} {\bibinfo  {journal} {Nature}\ }\textbf {\bibinfo {volume} {618}},\ \bibinfo {pages} {264} (\bibinfo {year} {2023})}\BibitemShut {NoStop}%
\bibitem [{\citenamefont {Iqbal}\ \emph {et~al.}(2024)\citenamefont {Iqbal}, \citenamefont {Tantivasadakarn}, \citenamefont {Verresen}, \citenamefont {Campbell}, \citenamefont {Dreiling}, \citenamefont {Figgatt}, \citenamefont {Gaebler}, \citenamefont {Johansen}, \citenamefont {Mills}, \citenamefont {Moses}, \citenamefont {Pino}, \citenamefont {Ransford}, \citenamefont {Rowe}, \citenamefont {Siegfried}, \citenamefont {Stutz}, \citenamefont {Foss-Feig}, \citenamefont {Vishwanath},\ and\ \citenamefont {Dreyer}}]{iqbal_2024}%
  \BibitemOpen
  \bibfield  {author} {\bibinfo {author} {\bibfnamefont {M.}~\bibnamefont {Iqbal}}, \bibinfo {author} {\bibfnamefont {N.}~\bibnamefont {Tantivasadakarn}}, \bibinfo {author} {\bibfnamefont {R.}~\bibnamefont {Verresen}}, \bibinfo {author} {\bibfnamefont {S.~L.}\ \bibnamefont {Campbell}}, \bibinfo {author} {\bibfnamefont {J.~M.}\ \bibnamefont {Dreiling}}, \bibinfo {author} {\bibfnamefont {C.}~\bibnamefont {Figgatt}}, \bibinfo {author} {\bibfnamefont {J.~P.}\ \bibnamefont {Gaebler}}, \bibinfo {author} {\bibfnamefont {J.}~\bibnamefont {Johansen}}, \bibinfo {author} {\bibfnamefont {M.}~\bibnamefont {Mills}}, \bibinfo {author} {\bibfnamefont {S.~A.}\ \bibnamefont {Moses}}, \bibinfo {author} {\bibfnamefont {J.~M.}\ \bibnamefont {Pino}}, \bibinfo {author} {\bibfnamefont {A.}~\bibnamefont {Ransford}}, \bibinfo {author} {\bibfnamefont {M.}~\bibnamefont {Rowe}}, \bibinfo {author} {\bibfnamefont {P.}~\bibnamefont {Siegfried}}, \bibinfo {author} {\bibfnamefont {R.~P.}\ \bibnamefont {Stutz}}, \bibinfo {author}
  {\bibfnamefont {M.}~\bibnamefont {Foss-Feig}}, \bibinfo {author} {\bibfnamefont {A.}~\bibnamefont {Vishwanath}},\ and\ \bibinfo {author} {\bibfnamefont {H.}~\bibnamefont {Dreyer}},\ }\bibfield  {title} {\bibinfo {title} {{Non-Abelian} topological order and anyons on a trapped-ion processor},\ }\href {https://doi.org/10.1038/s41586-023-06934-4} {\bibfield  {journal} {\bibinfo  {journal} {Nature}\ }\textbf {\bibinfo {volume} {626}},\ \bibinfo {pages} {505} (\bibinfo {year} {2024})}\BibitemShut {NoStop}%
\bibitem [{\citenamefont {Xu}\ \emph {et~al.}(2024)\citenamefont {Xu}, \citenamefont {Sun}, \citenamefont {Wang}, \citenamefont {Li}, \citenamefont {Zhu}, \citenamefont {Dong}, \citenamefont {Deng}, \citenamefont {Zhang}, \citenamefont {Chen}, \citenamefont {Wu}, \citenamefont {Zhang}, \citenamefont {Jin}, \citenamefont {Zhu}, \citenamefont {Gao}, \citenamefont {Zhang}, \citenamefont {Wang}, \citenamefont {Zou}, \citenamefont {Tan}, \citenamefont {Shen}, \citenamefont {Zhong}, \citenamefont {Bao}, \citenamefont {Li}, \citenamefont {Jiang}, \citenamefont {Yu}, \citenamefont {Song}, \citenamefont {Zhang}, \citenamefont {Xiang}, \citenamefont {Guo}, \citenamefont {Wang}, \citenamefont {Song}, \citenamefont {Wang},\ and\ \citenamefont {Deng}}]{Xu_2024}%
  \BibitemOpen
  \bibfield  {author} {\bibinfo {author} {\bibfnamefont {S.}~\bibnamefont {Xu}}, \bibinfo {author} {\bibfnamefont {Z.-Z.}\ \bibnamefont {Sun}}, \bibinfo {author} {\bibfnamefont {K.}~\bibnamefont {Wang}}, \bibinfo {author} {\bibfnamefont {H.}~\bibnamefont {Li}}, \bibinfo {author} {\bibfnamefont {Z.}~\bibnamefont {Zhu}}, \bibinfo {author} {\bibfnamefont {H.}~\bibnamefont {Dong}}, \bibinfo {author} {\bibfnamefont {J.}~\bibnamefont {Deng}}, \bibinfo {author} {\bibfnamefont {X.}~\bibnamefont {Zhang}}, \bibinfo {author} {\bibfnamefont {J.}~\bibnamefont {Chen}}, \bibinfo {author} {\bibfnamefont {Y.}~\bibnamefont {Wu}}, \bibinfo {author} {\bibfnamefont {C.}~\bibnamefont {Zhang}}, \bibinfo {author} {\bibfnamefont {F.}~\bibnamefont {Jin}}, \bibinfo {author} {\bibfnamefont {X.}~\bibnamefont {Zhu}}, \bibinfo {author} {\bibfnamefont {Y.}~\bibnamefont {Gao}}, \bibinfo {author} {\bibfnamefont {A.}~\bibnamefont {Zhang}}, \bibinfo {author} {\bibfnamefont {N.}~\bibnamefont {Wang}}, \bibinfo {author} {\bibfnamefont
  {Y.}~\bibnamefont {Zou}}, \bibinfo {author} {\bibfnamefont {Z.}~\bibnamefont {Tan}}, \bibinfo {author} {\bibfnamefont {F.}~\bibnamefont {Shen}}, \bibinfo {author} {\bibfnamefont {J.}~\bibnamefont {Zhong}}, \bibinfo {author} {\bibfnamefont {Z.}~\bibnamefont {Bao}}, \bibinfo {author} {\bibfnamefont {W.}~\bibnamefont {Li}}, \bibinfo {author} {\bibfnamefont {W.}~\bibnamefont {Jiang}}, \bibinfo {author} {\bibfnamefont {L.-W.}\ \bibnamefont {Yu}}, \bibinfo {author} {\bibfnamefont {Z.}~\bibnamefont {Song}}, \bibinfo {author} {\bibfnamefont {P.}~\bibnamefont {Zhang}}, \bibinfo {author} {\bibfnamefont {L.}~\bibnamefont {Xiang}}, \bibinfo {author} {\bibfnamefont {Q.}~\bibnamefont {Guo}}, \bibinfo {author} {\bibfnamefont {Z.}~\bibnamefont {Wang}}, \bibinfo {author} {\bibfnamefont {C.}~\bibnamefont {Song}}, \bibinfo {author} {\bibfnamefont {H.}~\bibnamefont {Wang}},\ and\ \bibinfo {author} {\bibfnamefont {D.-L.}\ \bibnamefont {Deng}},\ }\bibfield  {title} {\bibinfo {title} {Non-{Abelian} braiding of {Fibonacci} anyons
  with a superconducting processor},\ }\href {https://doi.org/10.1038/s41567-024-02529-6} {\bibfield  {journal} {\bibinfo  {journal} {Nature Physics}\ }\textbf {\bibinfo {volume} {20}},\ \bibinfo {pages} {1469} (\bibinfo {year} {2024})}\BibitemShut {NoStop}%
\bibitem [{\citenamefont {Minev}\ \emph {et~al.}(2025)\citenamefont {Minev}, \citenamefont {Najafi}, \citenamefont {Majumder}, \citenamefont {Wang}, \citenamefont {Stern}, \citenamefont {Kim}, \citenamefont {Jian},\ and\ \citenamefont {Zhu}}]{Minev2025}%
  \BibitemOpen
  \bibfield  {author} {\bibinfo {author} {\bibfnamefont {Z.~K.}\ \bibnamefont {Minev}}, \bibinfo {author} {\bibfnamefont {K.}~\bibnamefont {Najafi}}, \bibinfo {author} {\bibfnamefont {S.}~\bibnamefont {Majumder}}, \bibinfo {author} {\bibfnamefont {J.}~\bibnamefont {Wang}}, \bibinfo {author} {\bibfnamefont {A.}~\bibnamefont {Stern}}, \bibinfo {author} {\bibfnamefont {E.-A.}\ \bibnamefont {Kim}}, \bibinfo {author} {\bibfnamefont {C.-M.}\ \bibnamefont {Jian}},\ and\ \bibinfo {author} {\bibfnamefont {G.}~\bibnamefont {Zhu}},\ }\bibfield  {title} {\bibinfo {title} {Realizing string-net condensation: {Fibonacci} anyon braiding for universal gates and sampling chromatic polynomials},\ }\href {https://doi.org/10.1038/s41467-025-61493-8} {\bibfield  {journal} {\bibinfo  {journal} {Nature Communications}\ }\textbf {\bibinfo {volume} {16}},\ \bibinfo {pages} {6225} (\bibinfo {year} {2025})}\BibitemShut {NoStop}%
\bibitem [{\citenamefont {Karzig}\ \emph {et~al.}(2015)\citenamefont {Karzig}, \citenamefont {Pientka}, \citenamefont {Refael},\ and\ \citenamefont {von Oppen}}]{karzig_2015}%
  \BibitemOpen
  \bibfield  {author} {\bibinfo {author} {\bibfnamefont {T.}~\bibnamefont {Karzig}}, \bibinfo {author} {\bibfnamefont {F.}~\bibnamefont {Pientka}}, \bibinfo {author} {\bibfnamefont {G.}~\bibnamefont {Refael}},\ and\ \bibinfo {author} {\bibfnamefont {F.}~\bibnamefont {von Oppen}},\ }\bibfield  {title} {\bibinfo {title} {Shortcuts to {non-Abelian} braiding},\ }\href {https://doi.org/10.1103/PhysRevB.91.201102} {\bibfield  {journal} {\bibinfo  {journal} {Physical Review B}\ }\textbf {\bibinfo {volume} {91}},\ \bibinfo {pages} {201102} (\bibinfo {year} {2015})}\BibitemShut {NoStop}%
\bibitem [{\citenamefont {Alicea}(2012)}]{alicea_2012}%
  \BibitemOpen
  \bibfield  {author} {\bibinfo {author} {\bibfnamefont {J.}~\bibnamefont {Alicea}},\ }\bibfield  {title} {\bibinfo {title} {New directions in the pursuit of {Majorana} fermions in solid state systems},\ }\href {https://doi.org/10.1088/0034-4885/75/7/076501} {\bibfield  {journal} {\bibinfo  {journal} {Reports on Progress in Physics}\ }\textbf {\bibinfo {volume} {75}},\ \bibinfo {pages} {076501} (\bibinfo {year} {2012})}\BibitemShut {NoStop}%
\bibitem [{\citenamefont {Kato}(1950)}]{kato_1950}%
  \BibitemOpen
  \bibfield  {author} {\bibinfo {author} {\bibfnamefont {T.}~\bibnamefont {Kato}},\ }\bibfield  {title} {\bibinfo {title} {{On the Adiabatic Theorem of Quantum Mechanics}},\ }\href {https://doi.org/10.1143/JPSJ.5.435} {\bibfield  {journal} {\bibinfo  {journal} {{Journal of the Physical Society of Japan}}\ }\textbf {\bibinfo {volume} {5}},\ \bibinfo {pages} {435} (\bibinfo {year} {1950})}\BibitemShut {NoStop}%
\bibitem [{\citenamefont {Wilczek}\ and\ \citenamefont {Zee}(1984)}]{wilczek_1984}%
  \BibitemOpen
  \bibfield  {author} {\bibinfo {author} {\bibfnamefont {F.}~\bibnamefont {Wilczek}}\ and\ \bibinfo {author} {\bibfnamefont {A.}~\bibnamefont {Zee}},\ }\bibfield  {title} {\bibinfo {title} {Appearance of gauge structure in simple dynamical systems},\ }\href {https://doi.org/10.1103/PhysRevLett.52.2111} {\bibfield  {journal} {\bibinfo  {journal} {Physical Review Letters}\ }\textbf {\bibinfo {volume} {52}},\ \bibinfo {pages} {2111} (\bibinfo {year} {1984})}\BibitemShut {NoStop}%
\bibitem [{\citenamefont {Koenig}\ \emph {et~al.}(2024)\citenamefont {Koenig}, \citenamefont {Reinecke}, \citenamefont {Hahn},\ and\ \citenamefont {Wellens}}]{koenig_2024}%
  \BibitemOpen
  \bibfield  {author} {\bibinfo {author} {\bibfnamefont {K.~F.}\ \bibnamefont {Koenig}}, \bibinfo {author} {\bibfnamefont {F.}~\bibnamefont {Reinecke}}, \bibinfo {author} {\bibfnamefont {W.}~\bibnamefont {Hahn}},\ and\ \bibinfo {author} {\bibfnamefont {T.}~\bibnamefont {Wellens}},\ }\bibfield  {title} {\bibinfo {title} {Inverted-circuit zero-noise extrapolation for quantum-gate error mitigation},\ }\href {https://doi.org/10.1103/PhysRevA.110.042625} {\bibfield  {journal} {\bibinfo  {journal} {Physical Review A}\ }\textbf {\bibinfo {volume} {110}},\ \bibinfo {pages} {042625} (\bibinfo {year} {2024})}\BibitemShut {NoStop}%
\bibitem [{\citenamefont {Kroll}\ \emph {et~al.}(2019)\citenamefont {Kroll}, \citenamefont {Borsoi}, \citenamefont {van~der Enden}, \citenamefont {Uilhoorn}, \citenamefont {de~Jong}, \citenamefont {Quintero-P\'erez}, \citenamefont {van Woerkom}, \citenamefont {Bruno}, \citenamefont {Plissard}, \citenamefont {Car}, \citenamefont {Bakkers}, \citenamefont {Cassidy},\ and\ \citenamefont {Kouwenhoven}}]{Kroll:2019}%
  \BibitemOpen
  \bibfield  {author} {\bibinfo {author} {\bibfnamefont {J.}~\bibnamefont {Kroll}}, \bibinfo {author} {\bibfnamefont {F.}~\bibnamefont {Borsoi}}, \bibinfo {author} {\bibfnamefont {K.}~\bibnamefont {van~der Enden}}, \bibinfo {author} {\bibfnamefont {W.}~\bibnamefont {Uilhoorn}}, \bibinfo {author} {\bibfnamefont {D.}~\bibnamefont {de~Jong}}, \bibinfo {author} {\bibfnamefont {M.}~\bibnamefont {Quintero-P\'erez}}, \bibinfo {author} {\bibfnamefont {D.}~\bibnamefont {van Woerkom}}, \bibinfo {author} {\bibfnamefont {A.}~\bibnamefont {Bruno}}, \bibinfo {author} {\bibfnamefont {S.}~\bibnamefont {Plissard}}, \bibinfo {author} {\bibfnamefont {D.}~\bibnamefont {Car}}, \bibinfo {author} {\bibfnamefont {E.}~\bibnamefont {Bakkers}}, \bibinfo {author} {\bibfnamefont {M.}~\bibnamefont {Cassidy}},\ and\ \bibinfo {author} {\bibfnamefont {L.}~\bibnamefont {Kouwenhoven}},\ }\bibfield  {title} {\bibinfo {title} {Magnetic-field-resilient superconducting coplanar-waveguide resonators for hybrid circuit quantum electrodynamics
  experiments},\ }\href {https://doi.org/10.1103/PhysRevApplied.11.064053} {\bibfield  {journal} {\bibinfo  {journal} {Physical Review Applied}\ }\textbf {\bibinfo {volume} {11}},\ \bibinfo {pages} {064053} (\bibinfo {year} {2019})}\BibitemShut {NoStop}%
\bibitem [{\citenamefont {Kringh\o{}j}\ \emph {et~al.}(2021)\citenamefont {Kringh\o{}j}, \citenamefont {Larsen}, \citenamefont {Erlandsson}, \citenamefont {Uilhoorn}, \citenamefont {Kroll}, \citenamefont {Hesselberg}, \citenamefont {McNeil}, \citenamefont {Krogstrup}, \citenamefont {Casparis}, \citenamefont {Marcus},\ and\ \citenamefont {Petersson}}]{Kringhoj:2021}%
  \BibitemOpen
  \bibfield  {author} {\bibinfo {author} {\bibfnamefont {A.}~\bibnamefont {Kringh\o{}j}}, \bibinfo {author} {\bibfnamefont {T.~W.}\ \bibnamefont {Larsen}}, \bibinfo {author} {\bibfnamefont {O.}~\bibnamefont {Erlandsson}}, \bibinfo {author} {\bibfnamefont {W.}~\bibnamefont {Uilhoorn}}, \bibinfo {author} {\bibfnamefont {J.}~\bibnamefont {Kroll}}, \bibinfo {author} {\bibfnamefont {M.}~\bibnamefont {Hesselberg}}, \bibinfo {author} {\bibfnamefont {R.}~\bibnamefont {McNeil}}, \bibinfo {author} {\bibfnamefont {P.}~\bibnamefont {Krogstrup}}, \bibinfo {author} {\bibfnamefont {L.}~\bibnamefont {Casparis}}, \bibinfo {author} {\bibfnamefont {C.}~\bibnamefont {Marcus}},\ and\ \bibinfo {author} {\bibfnamefont {K.}~\bibnamefont {Petersson}},\ }\bibfield  {title} {\bibinfo {title} {Magnetic-field-compatible superconducting transmon qubit},\ }\href {https://doi.org/10.1103/PhysRevApplied.15.054001} {\bibfield  {journal} {\bibinfo  {journal} {Physical Review Applied}\ }\textbf {\bibinfo {volume} {15}},\ \bibinfo {pages}
  {054001} (\bibinfo {year} {2021})}\BibitemShut {NoStop}%
\bibitem [{\citenamefont {Krause}\ \emph {et~al.}(2024)\citenamefont {Krause}, \citenamefont {Marchegiani}, \citenamefont {Janssen}, \citenamefont {Catelani}, \citenamefont {Ando},\ and\ \citenamefont {Dickel}}]{Krause:2024}%
  \BibitemOpen
  \bibfield  {author} {\bibinfo {author} {\bibfnamefont {J.}~\bibnamefont {Krause}}, \bibinfo {author} {\bibfnamefont {G.}~\bibnamefont {Marchegiani}}, \bibinfo {author} {\bibfnamefont {L.}~\bibnamefont {Janssen}}, \bibinfo {author} {\bibfnamefont {G.}~\bibnamefont {Catelani}}, \bibinfo {author} {\bibfnamefont {Y.}~\bibnamefont {Ando}},\ and\ \bibinfo {author} {\bibfnamefont {C.}~\bibnamefont {Dickel}},\ }\bibfield  {title} {\bibinfo {title} {Quasiparticle effects in magnetic-field-resilient three-dimensional transmons},\ }\href {https://doi.org/10.1103/PhysRevApplied.22.044063} {\bibfield  {journal} {\bibinfo  {journal} {Physical Review Applied}\ }\textbf {\bibinfo {volume} {22}},\ \bibinfo {pages} {044063} (\bibinfo {year} {2024})}\BibitemShut {NoStop}%
\bibitem [{\citenamefont {Jordan}\ and\ \citenamefont {Wigner}(1928)}]{jordan_wigner_1928}%
  \BibitemOpen
  \bibfield  {author} {\bibinfo {author} {\bibfnamefont {P.}~\bibnamefont {Jordan}}\ and\ \bibinfo {author} {\bibfnamefont {E.}~\bibnamefont {Wigner}},\ }\bibfield  {title} {\bibinfo {title} {Über das {Paulische} {Äquivalenzverbot}},\ }\href {https://doi.org/10.1007/BF01331938} {\bibfield  {journal} {\bibinfo  {journal} {Zeitschrift für Physik}\ }\textbf {\bibinfo {volume} {47}},\ \bibinfo {pages} {631} (\bibinfo {year} {1928})}\BibitemShut {NoStop}%
\bibitem [{\citenamefont {Bravyi}\ and\ \citenamefont {Kitaev}(2002)}]{bravyi_kitaev_2002}%
  \BibitemOpen
  \bibfield  {author} {\bibinfo {author} {\bibfnamefont {S.~B.}\ \bibnamefont {Bravyi}}\ and\ \bibinfo {author} {\bibfnamefont {A.~Y.}\ \bibnamefont {Kitaev}},\ }\bibfield  {title} {\bibinfo {title} {Fermionic quantum computation},\ }\href {https://doi.org/10.1006/aphy.2002.6254} {\bibfield  {journal} {\bibinfo  {journal} {Annals of Physics}\ }\textbf {\bibinfo {volume} {298}},\ \bibinfo {pages} {210} (\bibinfo {year} {2002})}\BibitemShut {NoStop}%
\bibitem [{\citenamefont {Jiang}\ \emph {et~al.}(2020)\citenamefont {Jiang}, \citenamefont {Kalev}, \citenamefont {Mruczkiewicz},\ and\ \citenamefont {Neven}}]{jiang_2020}%
  \BibitemOpen
  \bibfield  {author} {\bibinfo {author} {\bibfnamefont {Z.}~\bibnamefont {Jiang}}, \bibinfo {author} {\bibfnamefont {A.}~\bibnamefont {Kalev}}, \bibinfo {author} {\bibfnamefont {W.}~\bibnamefont {Mruczkiewicz}},\ and\ \bibinfo {author} {\bibfnamefont {H.}~\bibnamefont {Neven}},\ }\bibfield  {title} {\bibinfo {title} {Optimal fermion-to-qubit mapping via ternary trees with applications to reduced quantum states learning},\ }\href {https://doi.org/10.22331/q-2020-06-04-276} {\bibfield  {journal} {\bibinfo  {journal} {Quantum}\ }\textbf {\bibinfo {volume} {4}},\ \bibinfo {pages} {276} (\bibinfo {year} {2020})}\BibitemShut {NoStop}%
\bibitem [{\citenamefont {Trotter}(1959)}]{trotter_1959}%
  \BibitemOpen
  \bibfield  {author} {\bibinfo {author} {\bibfnamefont {H.~F.}\ \bibnamefont {Trotter}},\ }\bibfield  {title} {\bibinfo {title} {On the product of semi-groups of operators},\ }\href {https://doi.org/10.2307/2033649} {\bibfield  {journal} {\bibinfo  {journal} {Proceedings of the American Mathematical Society}\ }\textbf {\bibinfo {volume} {10}},\ \bibinfo {pages} {545} (\bibinfo {year} {1959})}\BibitemShut {NoStop}%
\bibitem [{\citenamefont {Lloyd}(1996)}]{lloyd_1996}%
  \BibitemOpen
  \bibfield  {author} {\bibinfo {author} {\bibfnamefont {S.}~\bibnamefont {Lloyd}},\ }\bibfield  {title} {\bibinfo {title} {Universal quantum simulators},\ }\href {https://doi.org/10.1126/science.273.5278.1073} {\bibfield  {journal} {\bibinfo  {journal} {Science}\ }\textbf {\bibinfo {volume} {273}},\ \bibinfo {pages} {1073} (\bibinfo {year} {1996})}\BibitemShut {NoStop}%
\bibitem [{\citenamefont {Javadi-Abhari}\ \emph {et~al.}(2024)\citenamefont {Javadi-Abhari}, \citenamefont {Treinish}, \citenamefont {Krsulich}, \citenamefont {Wood}, \citenamefont {Lishman}, \citenamefont {Gacon}, \citenamefont {Martiel}, \citenamefont {Nation}, \citenamefont {Bishop}, \citenamefont {Cross}, \citenamefont {Johnson},\ and\ \citenamefont {Gambetta}}]{qiskit_2024}%
  \BibitemOpen
  \bibfield  {author} {\bibinfo {author} {\bibfnamefont {A.}~\bibnamefont {Javadi-Abhari}}, \bibinfo {author} {\bibfnamefont {M.}~\bibnamefont {Treinish}}, \bibinfo {author} {\bibfnamefont {K.}~\bibnamefont {Krsulich}}, \bibinfo {author} {\bibfnamefont {C.~J.}\ \bibnamefont {Wood}}, \bibinfo {author} {\bibfnamefont {J.}~\bibnamefont {Lishman}}, \bibinfo {author} {\bibfnamefont {J.}~\bibnamefont {Gacon}}, \bibinfo {author} {\bibfnamefont {S.}~\bibnamefont {Martiel}}, \bibinfo {author} {\bibfnamefont {P.~D.}\ \bibnamefont {Nation}}, \bibinfo {author} {\bibfnamefont {L.~S.}\ \bibnamefont {Bishop}}, \bibinfo {author} {\bibfnamefont {A.~W.}\ \bibnamefont {Cross}}, \bibinfo {author} {\bibfnamefont {B.~R.}\ \bibnamefont {Johnson}},\ and\ \bibinfo {author} {\bibfnamefont {J.~M.}\ \bibnamefont {Gambetta}},\ } {} {\bibinfo {title} {Quantum computing with {Qiskit}}},\ \bibinfo {howpublished} {Preprint at \url{https://arxiv.org/abs/2405.08810}} (\bibinfo {year} {2024})\BibitemShut {NoStop}%
\bibitem [{\citenamefont {Lidar}(2014)}]{Lidar_2014}%
  \BibitemOpen
  \bibfield  {author} {\bibinfo {author} {\bibfnamefont {D.~A.}\ \bibnamefont {Lidar}},\ }\bibfield  {title} {\bibinfo {title} {Review of decoherence‐free subspaces, noiseless subsystems, and dynamical decoupling},\ }in\ \href {https://doi.org/10.1002/9781118742631.ch11} {\emph {\bibinfo {booktitle} {Advances in {Chemical} {Physics}}}},\ Vol.\ \bibinfo {volume} {154}\ (\bibinfo  {publisher} {John Wiley \& Sons},\ \bibinfo {year} {2014})\ pp.\ \bibinfo {pages} {295--354}\BibitemShut {NoStop}%
\bibitem [{\citenamefont {Ezzell}\ \emph {et~al.}(2023)\citenamefont {Ezzell}, \citenamefont {Pokharel}, \citenamefont {Tewala}, \citenamefont {Quiroz},\ and\ \citenamefont {Lidar}}]{Ezzell2023}%
  \BibitemOpen
  \bibfield  {author} {\bibinfo {author} {\bibfnamefont {N.}~\bibnamefont {Ezzell}}, \bibinfo {author} {\bibfnamefont {B.}~\bibnamefont {Pokharel}}, \bibinfo {author} {\bibfnamefont {L.}~\bibnamefont {Tewala}}, \bibinfo {author} {\bibfnamefont {G.}~\bibnamefont {Quiroz}},\ and\ \bibinfo {author} {\bibfnamefont {D.~A.}\ \bibnamefont {Lidar}},\ }\bibfield  {title} {\bibinfo {title} {Dynamical decoupling for superconducting qubits: A performance survey},\ }\href {https://doi.org/10.1103/PhysRevApplied.20.064027} {\bibfield  {journal} {\bibinfo  {journal} {Physical Review Applied}\ }\textbf {\bibinfo {volume} {20}},\ \bibinfo {pages} {064027} (\bibinfo {year} {2023})}\BibitemShut {NoStop}%
\bibitem [{\citenamefont {Wallman}\ and\ \citenamefont {Emerson}(2016)}]{Wallman_2016}%
  \BibitemOpen
  \bibfield  {author} {\bibinfo {author} {\bibfnamefont {J.~J.}\ \bibnamefont {Wallman}}\ and\ \bibinfo {author} {\bibfnamefont {J.}~\bibnamefont {Emerson}},\ }\bibfield  {title} {\bibinfo {title} {Noise tailoring for scalable quantum computation via randomized compiling},\ }\href {https://doi.org/10.1103/PhysRevA.94.052325} {\bibfield  {journal} {\bibinfo  {journal} {Physical Review A}\ }\textbf {\bibinfo {volume} {94}},\ \bibinfo {pages} {052325} (\bibinfo {year} {2016})}\BibitemShut {NoStop}%
\bibitem [{\citenamefont {Ware}\ \emph {et~al.}(2021)\citenamefont {Ware}, \citenamefont {Ribeill}, \citenamefont {Ristè}, \citenamefont {Ryan}, \citenamefont {Johnson},\ and\ \citenamefont {da~Silva}}]{Ware_2021}%
  \BibitemOpen
  \bibfield  {author} {\bibinfo {author} {\bibfnamefont {M.}~\bibnamefont {Ware}}, \bibinfo {author} {\bibfnamefont {G.}~\bibnamefont {Ribeill}}, \bibinfo {author} {\bibfnamefont {D.}~\bibnamefont {Ristè}}, \bibinfo {author} {\bibfnamefont {C.~A.}\ \bibnamefont {Ryan}}, \bibinfo {author} {\bibfnamefont {B.}~\bibnamefont {Johnson}},\ and\ \bibinfo {author} {\bibfnamefont {M.~P.}\ \bibnamefont {da~Silva}},\ }\bibfield  {title} {\bibinfo {title} {Experimental {Pauli-frame} randomization on a superconducting qubit},\ }\href {https://doi.org/10.1103/PhysRevA.103.042604} {\bibfield  {journal} {\bibinfo  {journal} {Physical Review A}\ }\textbf {\bibinfo {volume} {103}},\ \bibinfo {pages} {042604} (\bibinfo {year} {2021})}\BibitemShut {NoStop}%
\bibitem [{\citenamefont {Krantz}\ \emph {et~al.}(2019)\citenamefont {Krantz}, \citenamefont {Kjaergaard}, \citenamefont {Yan}, \citenamefont {Orlando}, \citenamefont {Gustavsson},\ and\ \citenamefont {Oliver}}]{Krantz:2019}%
  \BibitemOpen
  \bibfield  {author} {\bibinfo {author} {\bibfnamefont {P.}~\bibnamefont {Krantz}}, \bibinfo {author} {\bibfnamefont {M.}~\bibnamefont {Kjaergaard}}, \bibinfo {author} {\bibfnamefont {F.}~\bibnamefont {Yan}}, \bibinfo {author} {\bibfnamefont {T.~P.}\ \bibnamefont {Orlando}}, \bibinfo {author} {\bibfnamefont {S.}~\bibnamefont {Gustavsson}},\ and\ \bibinfo {author} {\bibfnamefont {W.~D.}\ \bibnamefont {Oliver}},\ }\bibfield  {title} {\bibinfo {title} {A quantum engineer's guide to superconducting qubits},\ }\href {https://doi.org/10.1063/1.5089550} {\bibfield  {journal} {\bibinfo  {journal} {Applied Physics Reviews}\ }\textbf {\bibinfo {volume} {6}},\ \bibinfo {pages} {021318} (\bibinfo {year} {2019})}\BibitemShut {NoStop}%
\bibitem [{\citenamefont {Kim}\ \emph {et~al.}(2023)\citenamefont {Kim}, \citenamefont {Eddins}, \citenamefont {Anand}, \citenamefont {Wei}, \citenamefont {van~den Berg}, \citenamefont {Rosenblatt}, \citenamefont {Nayfeh}, \citenamefont {Wu}, \citenamefont {Zaletel}, \citenamefont {Temme},\ and\ \citenamefont {Kandala}}]{Kim_2023}%
  \BibitemOpen
  \bibfield  {author} {\bibinfo {author} {\bibfnamefont {Y.}~\bibnamefont {Kim}}, \bibinfo {author} {\bibfnamefont {A.}~\bibnamefont {Eddins}}, \bibinfo {author} {\bibfnamefont {S.}~\bibnamefont {Anand}}, \bibinfo {author} {\bibfnamefont {K.~X.}\ \bibnamefont {Wei}}, \bibinfo {author} {\bibfnamefont {E.}~\bibnamefont {van~den Berg}}, \bibinfo {author} {\bibfnamefont {S.}~\bibnamefont {Rosenblatt}}, \bibinfo {author} {\bibfnamefont {H.}~\bibnamefont {Nayfeh}}, \bibinfo {author} {\bibfnamefont {Y.}~\bibnamefont {Wu}}, \bibinfo {author} {\bibfnamefont {M.}~\bibnamefont {Zaletel}}, \bibinfo {author} {\bibfnamefont {K.}~\bibnamefont {Temme}},\ and\ \bibinfo {author} {\bibfnamefont {A.}~\bibnamefont {Kandala}},\ }\bibfield  {title} {\bibinfo {title} {Evidence for the utility of quantum computing before fault tolerance},\ }\href {https://doi.org/10.1038/s41586-023-06096-3} {\bibfield  {journal} {\bibinfo  {journal} {Nature}\ }\textbf {\bibinfo {volume} {618}},\ \bibinfo {pages} {500} (\bibinfo {year}
  {2023})}\BibitemShut {NoStop}%
\bibitem [{\citenamefont {van~den Berg}\ \emph {et~al.}(2023)\citenamefont {van~den Berg}, \citenamefont {Minev}, \citenamefont {Kandala},\ and\ \citenamefont {Temme}}]{vanDenBerg_2023}%
  \BibitemOpen
  \bibfield  {author} {\bibinfo {author} {\bibfnamefont {E.}~\bibnamefont {van~den Berg}}, \bibinfo {author} {\bibfnamefont {Z.~K.}\ \bibnamefont {Minev}}, \bibinfo {author} {\bibfnamefont {A.}~\bibnamefont {Kandala}},\ and\ \bibinfo {author} {\bibfnamefont {K.}~\bibnamefont {Temme}},\ }\bibfield  {title} {\bibinfo {title} {Probabilistic error cancellation with sparse {Pauli–Lindblad} models on noisy quantum processors},\ }\href {https://doi.org/10.1038/s41567-023-02042-2} {\bibfield  {journal} {\bibinfo  {journal} {Nature Physics}\ }\textbf {\bibinfo {volume} {19}},\ \bibinfo {pages} {1116} (\bibinfo {year} {2023})}\BibitemShut {NoStop}%
\bibitem [{\citenamefont {Blais}\ \emph {et~al.}(2021)\citenamefont {Blais}, \citenamefont {Grimsmo}, \citenamefont {Girvin},\ and\ \citenamefont {Wallraff}}]{Blais:2021}%
  \BibitemOpen
  \bibfield  {author} {\bibinfo {author} {\bibfnamefont {A.}~\bibnamefont {Blais}}, \bibinfo {author} {\bibfnamefont {A.~L.}\ \bibnamefont {Grimsmo}}, \bibinfo {author} {\bibfnamefont {S.~M.}\ \bibnamefont {Girvin}},\ and\ \bibinfo {author} {\bibfnamefont {A.}~\bibnamefont {Wallraff}},\ }\bibfield  {title} {\bibinfo {title} {Circuit quantum electrodynamics},\ }\href {https://doi.org/10.1103/RevModPhys.93.025005} {\bibfield  {journal} {\bibinfo  {journal} {Reviews of Modern Physics}\ }\textbf {\bibinfo {volume} {93}},\ \bibinfo {pages} {025005} (\bibinfo {year} {2021})}\BibitemShut {NoStop}%
  
\end{thebibliography}

\begin{thebibliography}{64}
\makeatletter
\setcounter{NAT@ctr}{50}
\makeatother
\bibitem [{\citenamefont {Gallier}\ and\ \citenamefont {Quaintance}(2020)}]{gallier_2020}%
  \BibitemOpen
  \bibfield  {author} {\bibinfo {author} {\bibfnamefont {J.}~\bibnamefont {Gallier}}\ and\ \bibinfo {author} {\bibfnamefont {J.}~\bibnamefont {Quaintance}},\ }\bibinfo {title} {Clifford algebras, {Clifford} groups, and the groups {Pin(n)} and {Spin(n)}},\ in\ \href {https://doi.org/10.1007/978-3-030-46047-1_11} {\emph {\bibinfo {booktitle} {Differential Geometry and Lie Groups}}},\ Vol.~\bibinfo {volume} {13}\ (\bibinfo  {publisher} {Springer},\ \bibinfo {address} {Cham},\ \bibinfo {year} {2020})\ pp.\ \bibinfo {pages} {531--600}\BibitemShut {NoStop}%
\bibitem [{\citenamefont {Cheng}\ \emph {et~al.}(2009)\citenamefont {Cheng}, \citenamefont {Lutchyn}, \citenamefont {Galitski},\ and\ \citenamefont {Das~Sarma}}]{cheng_2009}%
  \BibitemOpen
  \bibfield  {author} {\bibinfo {author} {\bibfnamefont {M.}~\bibnamefont {Cheng}}, \bibinfo {author} {\bibfnamefont {R.~M.}\ \bibnamefont {Lutchyn}}, \bibinfo {author} {\bibfnamefont {V.}~\bibnamefont {Galitski}},\ and\ \bibinfo {author} {\bibfnamefont {S.}~\bibnamefont {Das~Sarma}},\ }\bibfield  {title} {\bibinfo {title} {Splitting of {Majorana}-fermion modes due to intervortex tunneling in a $p_x + \ii p_y$ superconductor},\ }\href {https://doi.org/10.1103/PhysRevLett.103.107001} {\bibfield  {journal} {\bibinfo  {journal} {Physical Review Letters}\ }\textbf {\bibinfo {volume} {103}},\ \bibinfo {pages} {107001} (\bibinfo {year} {2009})}\BibitemShut {NoStop}%
\bibitem [{\citenamefont {Sato}\ and\ \citenamefont {Ando}(2017)}]{sato_2017}%
  \BibitemOpen
  \bibfield  {author} {\bibinfo {author} {\bibfnamefont {M.}~\bibnamefont {Sato}}\ and\ \bibinfo {author} {\bibfnamefont {Y.}~\bibnamefont {Ando}},\ }\bibfield  {title} {\bibinfo {title} {Topological superconductors: a review},\ }\href {https://doi.org/10.1088/1361-6633/aa6ac7} {\bibfield  {journal} {\bibinfo  {journal} {Reports on Progress in Physics}\ }\textbf {\bibinfo {volume} {80}},\ \bibinfo {pages} {076501} (\bibinfo {year} {2017})}\BibitemShut {NoStop}%
\bibitem [{\citenamefont {Schön}(2018)}]{schoen_2018}%
  \BibitemOpen
  \bibfield  {author} {\bibinfo {author} {\bibfnamefont {M.}~\bibnamefont {Schön}},\ }\emph {\bibinfo {title} {Physical properties of entangled {Majorana} fermion states on textured surfaces of topological insulators}},\  {} {\bibinfo {type} {Master thesis}},\ \bibinfo  {school} {University of Cologne} (\bibinfo {year} {2018})\BibitemShut {NoStop}%
\bibitem [{\citenamefont {Chung}\ \emph {et~al.}(2011)\citenamefont {Chung}, \citenamefont {Qi}, \citenamefont {Maciejko},\ and\ \citenamefont {Zhang}}]{chung_2011}%
  \BibitemOpen
  \bibfield  {author} {\bibinfo {author} {\bibfnamefont {S.~B.}\ \bibnamefont {Chung}}, \bibinfo {author} {\bibfnamefont {X.-L.}\ \bibnamefont {Qi}}, \bibinfo {author} {\bibfnamefont {J.}~\bibnamefont {Maciejko}},\ and\ \bibinfo {author} {\bibfnamefont {S.-C.}\ \bibnamefont {Zhang}},\ }\bibfield  {title} {\bibinfo {title} {Conductance and noise signatures of {Majorana} backscattering},\ }\href {https://doi.org/10.1103/PhysRevB.83.100512} {\bibfield  {journal} {\bibinfo  {journal} {Physical Review B}\ }\textbf {\bibinfo {volume} {83}},\ \bibinfo {pages} {100512} (\bibinfo {year} {2011})}\BibitemShut {NoStop}%
\bibitem [{\citenamefont {Moore}\ and\ \citenamefont {Read}(1991)}]{moore_read_1991}%
  \BibitemOpen
  \bibfield  {author} {\bibinfo {author} {\bibfnamefont {G.}~\bibnamefont {Moore}}\ and\ \bibinfo {author} {\bibfnamefont {N.}~\bibnamefont {Read}},\ }\bibfield  {title} {\bibinfo {title} {Nonabelions in the fractional quantum {Hall} effect},\ }\href {https://doi.org/10.1016/0550-3213(91)90407-O} {\bibfield  {journal} {\bibinfo  {journal} {Nuclear Physics B}\ }\textbf {\bibinfo {volume} {360}},\ \bibinfo {pages} {362} (\bibinfo {year} {1991})}\BibitemShut {NoStop}%
\bibitem [{\citenamefont {Read}\ and\ \citenamefont {Green}(2000)}]{read_green_2000}%
  \BibitemOpen
  \bibfield  {author} {\bibinfo {author} {\bibfnamefont {N.}~\bibnamefont {Read}}\ and\ \bibinfo {author} {\bibfnamefont {D.}~\bibnamefont {Green}},\ }\bibfield  {title} {\bibinfo {title} {Paired states of fermions in two dimensions with breaking of parity and time-reversal symmetries and the fractional quantum {Hall} effect},\ }\href {https://doi.org/10.1103/PhysRevB.61.10267} {\bibfield  {journal} {\bibinfo  {journal} {Physical Review B}\ }\textbf {\bibinfo {volume} {61}},\ \bibinfo {pages} {10267} (\bibinfo {year} {2000})}\BibitemShut {NoStop}%
\bibitem [{\citenamefont {Fu}(2010)}]{fu_2010}%
  \BibitemOpen
  \bibfield  {author} {\bibinfo {author} {\bibfnamefont {L.}~\bibnamefont {Fu}},\ }\bibfield  {title} {\bibinfo {title} {Electron teleportation via {Majorana} bound states in a mesoscopic superconductor},\ }\href {https://doi.org/10.1103/PhysRevLett.104.056402} {\bibfield  {journal} {\bibinfo  {journal} {Physical Review Letters}\ }\textbf {\bibinfo {volume} {104}},\ \bibinfo {pages} {056402} (\bibinfo {year} {2010})}\BibitemShut {NoStop}%
\bibitem [{\citenamefont {Akzyanov}\ \emph {et~al.}(2014)\citenamefont {Akzyanov}, \citenamefont {Rozhkov}, \citenamefont {Rakhmanov},\ and\ \citenamefont {Nori}}]{akzyanov_2014}%
  \BibitemOpen
  \bibfield  {author} {\bibinfo {author} {\bibfnamefont {R.~S.}\ \bibnamefont {Akzyanov}}, \bibinfo {author} {\bibfnamefont {A.~V.}\ \bibnamefont {Rozhkov}}, \bibinfo {author} {\bibfnamefont {A.~L.}\ \bibnamefont {Rakhmanov}},\ and\ \bibinfo {author} {\bibfnamefont {F.}~\bibnamefont {Nori}},\ }\bibfield  {title} {\bibinfo {title} {Tunneling spectrum of a pinned vortex with a robust {Majorana} state},\ }\href {https://doi.org/10.1103/PhysRevB.89.085409} {\bibfield  {journal} {\bibinfo  {journal} {Physical Review B}\ }\textbf {\bibinfo {volume} {89}},\ \bibinfo {pages} {085409} (\bibinfo {year} {2014})}\BibitemShut {NoStop}%
\bibitem [{\citenamefont {Ziesen}\ \emph {et~al.}(2023)\citenamefont {Ziesen}, \citenamefont {Altland}, \citenamefont {Egger},\ and\ \citenamefont {Hassler}}]{ziesen_altland_2023}%
  \BibitemOpen
  \bibfield  {author} {\bibinfo {author} {\bibfnamefont {A.}~\bibnamefont {Ziesen}}, \bibinfo {author} {\bibfnamefont {A.}~\bibnamefont {Altland}}, \bibinfo {author} {\bibfnamefont {R.}~\bibnamefont {Egger}},\ and\ \bibinfo {author} {\bibfnamefont {F.}~\bibnamefont {Hassler}},\ }\bibfield  {title} {\bibinfo {title} {{Statistical Majorana Bound State Spectroscopy}},\ }\href {https://doi.org/10.1103/PhysRevLett.130.106001} {\bibfield  {journal} {\bibinfo  {journal} {Physical Review Letters}\ }\textbf {\bibinfo {volume} {130}},\ \bibinfo {pages} {106001} (\bibinfo {year} {2023})}\BibitemShut {NoStop}%
\bibitem [{\citenamefont {Berry}(1984)}]{berry_1984}%
  \BibitemOpen
  \bibfield  {author} {\bibinfo {author} {\bibfnamefont {M.~V.}\ \bibnamefont {Berry}},\ }\bibfield  {title} {\bibinfo {title} {Quantal phase factors accompanying adiabatic changes},\ }\href {https://doi.org/10.1098/rspa.1984.0023} {\bibfield  {journal} {\bibinfo  {journal} {Proceedings of the Royal Society of London. A. Mathematical and Physical Sciences}\ }\textbf {\bibinfo {volume} {392}},\ \bibinfo {pages} {45} (\bibinfo {year} {1984})}\BibitemShut {NoStop}%
\bibitem [{\citenamefont {Simon}(1983)}]{simon_1983}%
  \BibitemOpen
  \bibfield  {author} {\bibinfo {author} {\bibfnamefont {B.}~\bibnamefont {Simon}},\ }\bibfield  {title} {\bibinfo {title} {Holonomy, the quantum adiabatic theorem, and {Berry}'s phase},\ }\href {https://doi.org/10.1103/PhysRevLett.51.2167} {\bibfield  {journal} {\bibinfo  {journal} {Physical Review Letters}\ }\textbf {\bibinfo {volume} {51}},\ \bibinfo {pages} {2167} (\bibinfo {year} {1983})}\BibitemShut {NoStop}%
\bibitem [{\citenamefont {Temme}\ \emph {et~al.}(2017)\citenamefont {Temme}, \citenamefont {Bravyi},\ and\ \citenamefont {Gambetta}}]{Temme_2017}%
  \BibitemOpen
  \bibfield  {author} {\bibinfo {author} {\bibfnamefont {K.}~\bibnamefont {Temme}}, \bibinfo {author} {\bibfnamefont {S.}~\bibnamefont {Bravyi}},\ and\ \bibinfo {author} {\bibfnamefont {J.~M.}\ \bibnamefont {Gambetta}},\ }\bibfield  {title} {\bibinfo {title} {Error mitigation for short-depth quantum circuits},\ }\href {https://doi.org/10.1103/PhysRevLett.119.180509} {\bibfield  {journal} {\bibinfo  {journal} {Physical Review Letters}\ }\textbf {\bibinfo {volume} {119}},\ \bibinfo {pages} {180509} (\bibinfo {year} {2017})}\BibitemShut {NoStop}%
\bibitem [{\citenamefont {Giurgica-Tiron}\ \emph {et~al.}(2020)\citenamefont {Giurgica-Tiron}, \citenamefont {Hindy}, \citenamefont {LaRose}, \citenamefont {Mari},\ and\ \citenamefont {Zeng}}]{Tiron_2020}%
  \BibitemOpen
  \bibfield  {author} {\bibinfo {author} {\bibfnamefont {T.}~\bibnamefont {Giurgica-Tiron}}, \bibinfo {author} {\bibfnamefont {Y.}~\bibnamefont {Hindy}}, \bibinfo {author} {\bibfnamefont {R.}~\bibnamefont {LaRose}}, \bibinfo {author} {\bibfnamefont {A.}~\bibnamefont {Mari}},\ and\ \bibinfo {author} {\bibfnamefont {W.~J.}\ \bibnamefont {Zeng}},\ }\bibfield  {title} {\bibinfo {title} {Digital zero noise extrapolation for quantum error mitigation},\ }in\ \href {https://doi.org/10.1109/QCE49297.2020.00045} {\emph {\bibinfo {booktitle} {2020 {IEEE} {International} {Conference} on {Quantum} {Computing} and {Engineering} ({QCE})}}}\ (\bibinfo  {publisher} {IEEE},\ \bibinfo {address} {Denver},\ \bibinfo {year} {2020})\ pp.\ \bibinfo {pages} {306--316}\BibitemShut {NoStop}%

\end{thebibliography}
\end{document}